\documentclass{article}
\usepackage{authblk}

\usepackage[utf8]{inputenc}
\usepackage[english]{babel}

\usepackage{amsmath}
\usepackage{amsfonts}
\usepackage{bbm}
\usepackage{dsserif}
\usepackage{mathtools}
\usepackage{amsthm}
\usepackage{stmaryrd}
\usepackage{thm-restate}

\usepackage[export]{adjustbox}
\usepackage{subcaption}

\usepackage{todonotes}

\usepackage[usestackEOL]{stackengine}
\stackMath
\usepackage{graphicx}
\usepackage{placeins}

\usepackage{colortbl}
\usepackage{diagbox}
\usepackage{xspace}
\usepackage{booktabs}

\usepackage{soul}

\usepackage[noend]{algpseudocode}
\usepackage{algorithm}

\usepackage{enumitem}

\usepackage{tikz}
\usetikzlibrary{hobby}
\usetikzlibrary{arrows.meta}

\usepackage{nicematrix}
\usetikzlibrary{patterns,shadings}

\sethlcolor{white}
\newcommand{\bgW}[1]{\begingroup \hl{#1} \endgroup}

\newtheorem{definition}{Definition}
\newtheorem{theorem}{Theorem}
\newtheorem{lemma}{Lemma}

\newtheorem{corollary}{Corollary}

\newtheorem*{remark}{Remark}
\newtheorem{problem}{Problem}

\newcommand{\degsuccs}[2][]{d_{\ifthenelse{\equal{#1}{}}{}{#1,}#2}^+}
\newcommand{\degpreds}[2][]{d_{\ifthenelse{\equal{#1}{}}{}{#1,}#2}^-}
\newcommand{\degree}[2][]{d_{\ifthenelse{\equal{#1}{}}{}{#1,}#2}}
\newcommand{\preds}[2][]{\Gamma_{\ifthenelse{\equal{#1}{}}{}{#1,}#2}^-}
\newcommand{\succs}[2][]{\Gamma_{\ifthenelse{\equal{#1}{}}{}{#1,}#2}^+}
\newcommand{\neigh}[2][]{\Gamma_{\ifthenelse{\equal{#1}{}}{}{#1,}#2}}
\newcommand{\antineigh}[2][]{\Gamma_{\ifthenelse{\equal{#1}{}}{}{#1,}#2}^0}
\newcommand{\predsarcs}[2][]{\gamma_{\ifthenelse{\equal{#1}{}}{}{#1,}#2}^-}
\newcommand{\succsarcs}[2][]{\gamma_{\ifthenelse{\equal{#1}{}}{}{#1,}#2}^+}

\newcommand{\ProblemNameCompletion}{Completion\_\allowbreak in\_\allowbreak line-digraph\xspace}
\newcommand{\ProblemNameDeletion}{Deletion\_\allowbreak in\_\allowbreak line-digraph\xspace}
\newcommand{\ProblemNameEdition}{Editing\_\allowbreak in\_\allowbreak line-digraph\xspace}
\newcommand{\ProblemNameThreeSAT}{3SAT\xspace}
\newcommand{\ProblemNameSource}{Restricted\_\allowbreak Maximum\_\allowbreak Independent\_\allowbreak Set\xspace}
\newcommand{\ProblemNameZlockEd}{Blocked\_\allowbreak Editing\_\allowbreak in\_\allowbreak line-digraph\xspace}
\newcommand{\ProblemNameZlockDe}{Blocked\_\allowbreak Deletion\_\allowbreak in\_\allowbreak line-digraph\xspace}

\newcommand\widthBlock{12}
\newcommand\widthBlockmotif{8}
\newcommand\widthBlockBlanc{9}

\begin{document}

\title{Complexity of editing in line-digraphs}
\author[1]{Quentin Japhet}
\author[2,3]{Dimitri Watel}
\author[1]{Dominique Barth}
\author[4]{Marc-Antoine Weisser}

\affil[1]{DAVID, University of Versailles-St Quentin, Paris-Saclay University, 45 avenue des États-Unis, 78035, Versailles, France}
\affil[2]{ENSIIE, 1 square de la Résistance, 91000, Evry, France}
\affil[3]{CEDRIC Laboratory, 292 rue Saint-Martin, 75003, Paris, France}
\affil[4]{LISN, CentraleSupelec, Paris-Saclay University, 1 Rue Raimond Castaing, 91190, Gif-sur-Yvette, France}

\date{quentin.japhet@uvsq.fr (Corresponding author), dimitri.watel@ensiie.fr, dominique.barth@uvsq.fr, marc-antoine.weisser@centralesupelec.fr}

\maketitle

\begin{abstract}
    A line-digraph $L(G) = (A, E)$ is the digraph constructed from the digraph $G = (V, A)$ such that there is an arc $(a,b)$ in $L(G)$ if the terminal node of $a$ in $G$ is the initial node of $b$. This article investigates the computational complexity of transforming an arbitrary digraph into a line-digraph through three fundamental operations: completion, deletion, and editing. We demonstrate that while the completion problem belongs to the class $P$, the deletion and editing problems are $NP$-complete, even under significant structural restrictions such as $\{E, S, Z^f\}$-free or $\{D, E, S\}$-free inputs (with $E$, $S$, $D$ and $Z$ some specific digraphs). Our analysis reveals that the inherent difficulty of these problems arises not from the presence of $E$, $S$, or $D$ patterns, but from the management of an arbitrarily large number of $Z$-type sub-digraphs. To address this complexity, we explore the parameterized dimension of the problem. By employing the number of $Z$ as a parameter $k$, we prove that both deletion and editing problems are Fixed-Parameter Tractable (FPT).
\end{abstract}


\section{Introduction}

The study of graph modification problems involves transforming a given graph into a member of a target class $\mathcal{P}$ through various operations and is a classic theme in algorithmic graph theory \cite{Crespelle2020surveyparameterizedalgorithmscomplexity, Guo2007}. Even when the target class $\mathcal{P}$ is hereditary and characterized by a finite set of forbidden subgraphs, these problems often exhibit significant computational complexity. A landmark result by Cai \cite{Cai1996} demonstrated that for any such property, the problem of constructing a modified graph by deleting at most $i$ vertices, removing at most $j$ edges, and adding at most $k$ edges is Fixed-Parameter Tractable (FPT) with respect to the number of allowed operations, provided the property is recognizable in polynomial time.

In this paper, we focus our investigation on the class of line-digraphs. This class is characterized by structural properties and a characterization via forbidden sub-digraphs \cite{Beineke1968derived, Dalfo2017note, Heuchenne1964}. While the undirected version (line-graphs) has been extensively studied \cite{Barth2025correcting}, the directed setting introduces distinct structural constraints that significantly alter the complexity of modification problems.

Specifically, we analyze three fundamental modification problems toward the class of line-digraphs: \textit{completion}, \textit{deletion}, and \textit{editing}. We show that while the completion problem is solvable in polynomial time, both the deletion and editing problems are $NP$-complete. Beyond the complexity classification of these three modification problems, we investigate the structural properties underlying their computational difficulty. In particular, we prove that deletion and editing remain $NP$-complete even when several forbidden sub-digraphs are excluded. We further establish that both problems are fixed-parameter tractable when parameterized by the number of Z sub-digraphs in the input digraph.

\subsection{Characterization}
\label{sec:def_line-digraph}

The theoretical foundation of this article rests on the line-digraph transformation. Studied by O. Heuchenne \cite{Heuchenne1964}, C. Dalfó and M. A. Fiol \cite{DDalfo2017note}, as well as L. W. Beineke \cite{Beineke1968derived}, this transformation extends the notion of a line-graph to the directed setting.

\begin{figure}[ht!]
    \centering
    \hfill
    \begin{subfigure}[b]{0.30\textwidth}
        \centering
            \stackinset{c}{0\textwidth}{t}{0.02\textwidth}{\text{\bgW{$a$}}}{
            \stackinset{l}{0.05\textwidth}{c}{0\textwidth}{\text{\bgW{$b$}}}{
            \stackinset{c}{0\textwidth}{c}{0.01\textwidth}{\text{\bgW{$c$}}}{
            \stackinset{r}{0.03\textwidth}{c}{0\textwidth}{\text{\bgW{$d$}}}{
            \stackinset{c}{0\textwidth}{b}{0.02\textwidth}{\text{\bgW{$e$}}}{
                \includegraphics[width=0.7\textwidth]{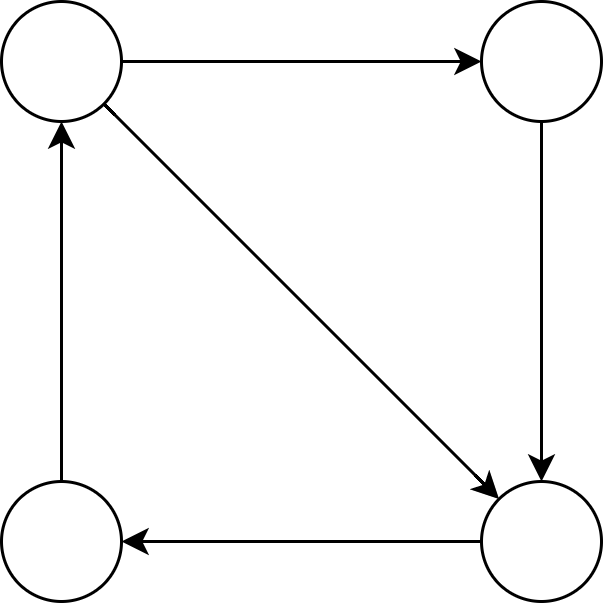}
            }}}}}
        \caption{root-digraph}
        \label{fig:root-digraph_exemple}
    \end{subfigure}
    \hfill
    \begin{subfigure}[b]{0.30\textwidth}
        \centering
            \stackinset{c}{0\textwidth}{t}{0.06\textwidth}{\text{$a$}}{
            \stackinset{l}{0.05\textwidth}{c}{0\textwidth}{\text{$b$}}{
            \stackinset{c}{0\textwidth}{c}{0\textwidth}{\text{$c$}}{
            \stackinset{r}{0.05\textwidth}{c}{0\textwidth}{\text{$d$}}{
            \stackinset{c}{0\textwidth}{b}{0.05\textwidth}{\text{$e$}}{
                \includegraphics[width=0.7\textwidth]{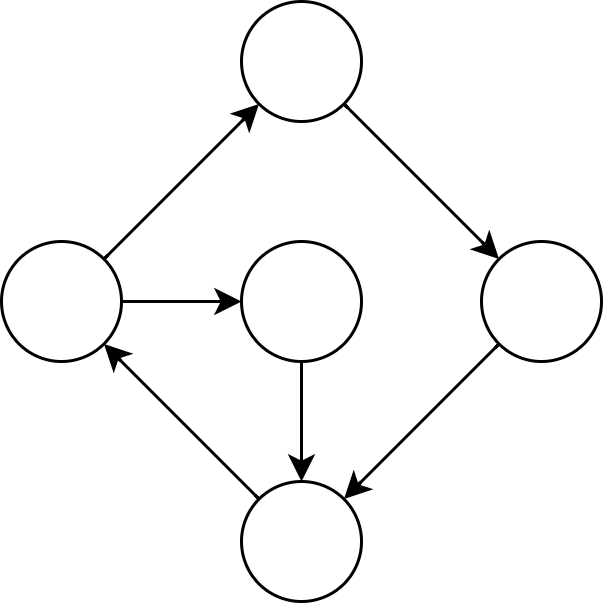}
             }}}}}
        \caption{line-digraph}
        \label{fig:line-digraph_exemple}
    \end{subfigure}
    \hfill
    \captionsetup{justification=centering}
    \caption{Line-digraph transformation}
    \label{fig:line-digraph_transformation}
\end{figure}

Let $G=(V,A)$ be a simple digraph. The associated line-digraph, denoted $L(G) = (A, E)$, is the digraph whose vertices correspond to the arcs of $G$. An arc $(a,b)$ exists in the line-digraph $L(G)$ if and only if the terminal vertex of arc $a$ in $G$ is the initial vertex of arc $b$. In this case, $G$ is said to be a \emph{root-digraph} of $L(G)$. This transformation is illustrated in Figure~\ref{fig:line-digraph_transformation}.

Line-digraphs possess a characterization \cite{Beineke1968derived} based on forbidden sub-digraphs (Theorem~\ref{the:cara_interdit}).

\begin{figure}[ht!]
    \centering
    \hfill
    \begin{subfigure}[b]{0.24\textwidth}
        \centering
            \stackinset{l}{0.05\textwidth}{b}{0.05\textwidth}{\text{\scriptsize $b$}}{
            \stackinset{c}{0\textwidth}{c}{0\textwidth}{\text{\scriptsize $a$}}{
            \stackinset{r}{0.03\textwidth}{t}{0.04\textwidth}{\text{\scriptsize $b^{\prime}$}}{
                \includegraphics[width=0.7\textwidth]{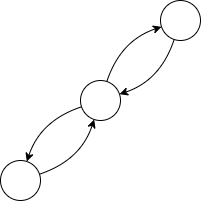}
            }}}
        \caption{Eight}
        \label{fig:huit}
    \end{subfigure}
    \hfill
    \begin{subfigure}[b]{0.24\textwidth}
        \centering
            \stackinset{l}{0.05\textwidth}{t}{0.06\textwidth}{\text{\scriptsize $a$}}{
            \stackinset{l}{0.05\textwidth}{b}{0.05\textwidth}{\text{\scriptsize $b$}}{
            \stackinset{r}{0.03\textwidth}{t}{0.04\textwidth}{\text{\scriptsize $b^{\prime}$}}{
            \stackinset{r}{0.05\textwidth}{b}{0.05\textwidth}{\text{\scriptsize $c$}}{
                \includegraphics[width=0.7\textwidth]{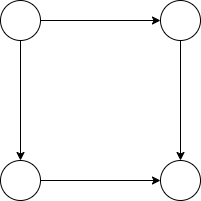}
             }}}}
        \caption{Deviation}
        \label{fig:deviation}
    \end{subfigure}
    \hfill
    \begin{subfigure}[b]{0.24\textwidth}
        \centering
            \stackinset{l}{0.05\textwidth}{b}{0.05\textwidth}{\text{\scriptsize $a$}}{
            \stackinset{l}{0.05\textwidth}{t}{0.04\textwidth}{\text{\scriptsize $b$}}{
            \stackinset{r}{0.05\textwidth}{t}{0.06\textwidth}{\text{\scriptsize $c$}}{
                \includegraphics[width=0.7\textwidth]{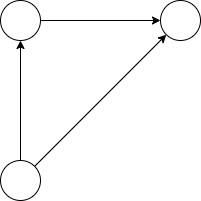}
            }}}
        \caption{Shortcut}
        \label{fig:raccourci}
    \end{subfigure}
    \hfill
    \begin{subfigure}[b]{0.24\textwidth}
        \centering
            \stackinset{l}{0.05\textwidth}{t}{0.06\textwidth}{\text{\scriptsize $a$}}{
            \stackinset{r}{0.05\textwidth}{t}{0.04\textwidth}{\text{\scriptsize $b$}}{
            \stackinset{l}{0.05\textwidth}{b}{0.05\textwidth}{\text{\scriptsize $c$}}{
            \stackinset{r}{0.05\textwidth}{b}{0.05\textwidth}{\text{\scriptsize $d$}}{
                \includegraphics[width=0.7\textwidth]{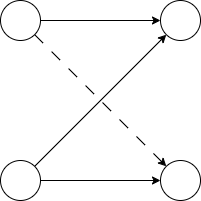}
            }}}}
        \caption{Z}
        \label{fig:Z}
    \end{subfigure}    \hfill
    \captionsetup{justification=centering}
    \caption{Forbidden sub-digraphs for line-digraphs. The sub-digraph $Z$ is allowed if the dashed arc is present, thus forming a $K_{2,2}$.}
    \label{fig:caracterization}
\end{figure}

\begin{theorem}[\cite{Beineke1968derived}, Theorem~7]
\label{the:cara_interdit}
    A digraph $G$ is a line-digraph if and only if the following two conditions are satisfied:
    \begin{itemize}
        \item none of the digraphs \emph{Eight} (Figure~\ref{fig:huit}), \emph{Deviation} (Figure~\ref{fig:deviation}), and \emph{Shortcut} (Figure~\ref{fig:raccourci}) is a sub-digraph of $G$,
        \item each digraph \emph{$Z$} (Figure~\ref{fig:Z}) belongs to a $K_{2,2}$.
    \end{itemize}
\end{theorem}

\subsection{The Modification Problems}

To analyze the complexity of transforming an arbitrary digraph into a line-digraph, we consider three decision versions of the modification problem. The Hamming distance between two digraphs $G$ and $G'$ sharing the same vertex set is the Hamming distance between their adjacency matrices, that is, the number of elements in which the two matrices differ. Equivalently, this distance corresponds to the minimum number of arc insertions and deletions required to transform $G$ into $G'$. Hereafter, the term “Hamming” may be omitted.

\begin{problem}[\ProblemNameEdition]
Given a digraph $G = (V,E)$ and an integer $k \ge 0$, does there exist a line-digraph $G' = (V,E')$ such that the Hamming distance between $G$ and $G'$ is at most $k$?
\end{problem}

\begin{problem}[\ProblemNameCompletion]
Given a digraph $G = (V,E)$ and an integer $k \ge 0$, does there exist a line-digraph $G' = (V,E')$ such that $E \subseteq E'$ and the Hamming distance between $G$ and $G'$ is at most $k$?
\end{problem}

\begin{problem}[\ProblemNameDeletion]
Given a digraph $G = (V,E)$ and an integer $k \ge 0$, does there exist a line-digraph $G' = (V,E')$ such that $E' \subseteq E$ and the Hamming distance between $G$ and $G'$ is at most $k$?
\end{problem}

\subsection{Notation and Patterns}
\label{sec:notation}

In this work, it is crucial to distinguish between three types of structural relations: sub-digraphs (or partial sub-digraphs), sub-digraphs with forbidden arcs, and induced sub-digraphs. In addition to determining the complexity of the problems, the proofs presented here make it possible to identify the forbidden subgraphs that make these problems hard.

It should be noted that the fact that line-digraphs can be characterized by forbidden sub-digraphs enables the construction of direct FPT algorithms using a bounded search tree approach when the parameter considered is the edit distance between the input digraph and the class of line-digraphs.

\begin{corollary}
    There exists an $O^*(4^d)$ FPT algorithm, where $d$ is the distance between digraph $G$ and the class of line-digraphs, because each pattern can be corrected in at most four ways.
\end{corollary}

We formally define some notation used throughout this article.

The term \emph{pattern} refers to the Eight, Deviation, or Shortcut digraphs. A $Z$ that is \emph{present} (a digraph $A$ is present in a digraph $B$ if $A$ is a sub-digraph of $B$) in a digraph $G$ is called a \emph{forbidden} $Z$ if the arc $(a, d)$ (named according to Figure~\ref{fig:caracterization}) is not present in $G$.

The four forbidden sub-digraphs from Figure~\ref{fig:caracterization} are referred to by their initials (Eight: $E$, Deviation: $D$, Shortcut: $S$). In cases where the $Z$ is known to be forbidden (absence of the arc $(a,d)$ in $G$), it is specified as $Z^f$.

Given digraphs $G$ and $H$, we say that $G$ is \emph{$H$-free} if $H$ does not appear as a sub-digraph.

The digraph corresponding to the $Z$ in Figure~\ref{fig:caracterization} is denoted $Z[a, b, c, d]$ ($a,b,c,d$ being the vertices according to Figure~\ref{fig:caracterization}). The same applies to $E[a, b, b^{\prime}]$, $D[a, b, b^{\prime}, c]$, and $S[a, b, c]$. Thus, given four vertices $u, v, w, x$ of a digraph $G$, if they form a $Z$ where the vertices are respectively identified with $a, b, c,$ and $d$, this sub-digraph of $G$ is denoted $Z[u, v, w, x]$, and the presence of this pattern in $G$ is written as $G$ \emph{contains} $Z[u, v, w, x]$.

\begin{definition}
Given a digraph $G$, any digraph $H$ having the same vertices as $G$ is a \emph{correction}.
A correction is a \emph{feasible correction} if $H$ is also a line-digraph.

To specify in which case (completion, deletion, or editing) the correction occurs, we state that $H$ is a feasible correction with respect to the line-digraph completion, deletion, or editing problem.
\end{definition}

\subsection{Paper Organization}

The results of this article are summarized in Table~\ref{tab:results}. Section~\ref{sec:addition:P} first demonstrates that \ProblemNameCompletion is polynomial. The $NP$-completeness of \ProblemNameDeletion and \ProblemNameEdition is then proven in Section~\ref{sec:deletion:edition:zffree:npc} for an input digraph that is $\{E, S, Z^f\}$-free (containing an arbitrarily large number of $D$ and $Z$). $NP$-completeness is also established in Section~\ref{sec:deletion:edition:desfree:npc} for an input digraph that is $\{D, E, S\}$-free (containing an arbitrarily large number of $Z$ and $Z^f$).

These results highlight that the complexity of both problems is due to an arbitrarily large number of $Z$ in the input digraph. This hypothesis is confirmed in Section~\ref{sec:edition:deletion:fptZ}, where it is proven that both problems are FPT with respect to the number of $Z$.

\begin{table}[ht!]
    \centering
    \resizebox{\textwidth}{!}{%
    \begin{tabular}{c|ccccc|cc}
         \toprule
         Problem & \multicolumn{5}{c|}{Sub-digraph} & Result &   \\
         & $D$ & $E$ & $S$ & $Z$ & $Z^f$ & &  \\
         \midrule
         \midrule
         \ProblemNameCompletion & & & & & & P & Theorem~\ref{the:addition:P}\\
         \midrule
         Line-digraph deletion/editing & & 0 & 0 & & 0 & $NP$-complete & Theorem~\ref{the:deletion:edition:zffree:npc}\\
         \midrule
         Line-digraph deletion/editing & 0 & 0 & 0 & & & $NP$-complete & Theorem~\ref{the:deletion:desfree:npc}\\
         \midrule
         Line-digraph deletion/editing & & & & $k$ & & FPT in $k$ & Theorem~\ref{thm:edition:deletion:fptZ}\\
         \bottomrule
    \end{tabular}
    }
    \caption{For each row, the one or more problems considered are provided; information regarding the count of each sub-digraph involved in Theorem~\ref{the:cara_interdit} is given, with a 0 signifying that the input digraph does not contain the sub-digraph and $k$ signifying that the number is used as a problem parameter; the complexity class of the problem (or the associated decision version) and the theorem in which the result is proven.}
    \label{tab:results}
\end{table}


\section{Correction by minimal arc addition}
\label{sec:addition:P}
This study is first restricted to the completion case, where only arc addition is allowed. It is shown that this problem belongs to the class $P$, in contrasts to the similar problem in the undirected case, which is $NP$-complete \cite{Ehounou2020minimizing}. This is primarily due to the characterization of a line-digraph using forbidden partial sub-digraphs, whereas for line-graphs, the forbidden subgraphs are induced.

\begin{theorem}
    \label{the:addition:P}
    \ProblemNameCompletion is solvable in polynomial time.
\end{theorem}

\begin{proof}
Let $G$ be an instance of \ProblemNameCompletion. 
The Deviation, Eight, and Shortcut sub-digraphs cannot be corrected by adding an arc. Consequently, if any of these sub-digraphs is present in $G$, the digraph cannot be transformed into a line-digraph via addition. If a $Z$ is a sub-digraph of $G$, it can only be corrected by adding an arc to form a $K_{2,2}$. 

Thus, to find an optimal solution, searching for one of the four forbidden sub-digraphs can be performed in $O(n^4)$. If no such subgraph exists, the current digraph is returned as the optimal correction. In the case of a $Z$, adding the missing arc allows the algorithm to proceed recursively. Otherwise, the process terminates, reporting that no feasible correction exists. This algorithm performs at most $n^2$ iterations and is therefore polynomial.
\end{proof}

 \section{Correction by minimal arc removal or editing}
 The cases of deletion, where only arc removal is permitted, and editing, where both addition and removal are allowed, are addressed here. It is shown that the \ProblemNameDeletion and \ProblemNameEdition problems are $NP$-complete.


\subsection{Complexity for the class of $\{E, S, Z^f\}$-free digraphs}
\label{sec:deletion:edition:zffree:npc}

The NP-completeness of the \ProblemNameEdition and \ProblemNameDeletion problems is demonstrated even for instances that are $\{E, S, Z^f\}$-free digraphs. A reduction is presented for both problems from a variant of the Maximum Independent Set problem.

In what follows, the \emph{4-subdivision} of a graph $G$ is the graph obtained by replacing each edge of $G$ with a path of length 5 (i.e., each edge $(u, v)$ is replaced by a path $(u, a, b, c, d, v)$).

\begin{problem}[\ProblemNameSource]
Given an undirected cubic graph $S$ and an integer $l \in \mathbb{N}$, does there exist an independent set of size $l$ in the 4-subdivision of $S$?
\end{problem}

\begin{figure}[ht!]
    \centering
    \begin{subfigure}[b]{0.45\textwidth}
        \centering
        \stackinset{l}{0.07\textwidth}{c}{0\textwidth}{1}{
        \stackinset{l}{0.22\textwidth}{c}{0\textwidth}{1.1}{
        \stackinset{c}{-0.08\textwidth}{c}{0\textwidth}{1.2}{
        \stackinset{c}{0.085\textwidth}{c}{0\textwidth}{1.3}{
        \stackinset{r}{0.22\textwidth}{c}{0\textwidth}{1.4}{
        \stackinset{r}{0.07\textwidth}{c}{0\textwidth}{2}{
            \includegraphics[width=\textwidth]{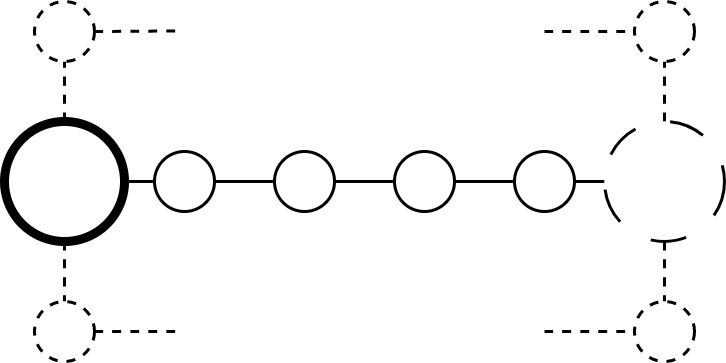}
        }}}}}}
        \caption{Part of $S^4$.}
        \label{fig:Construction_chemin_1}
    \end{subfigure}
    \hfill
    \begin{subfigure}[b]{0.45\textwidth}
        \centering
        \includegraphics[width=\textwidth]{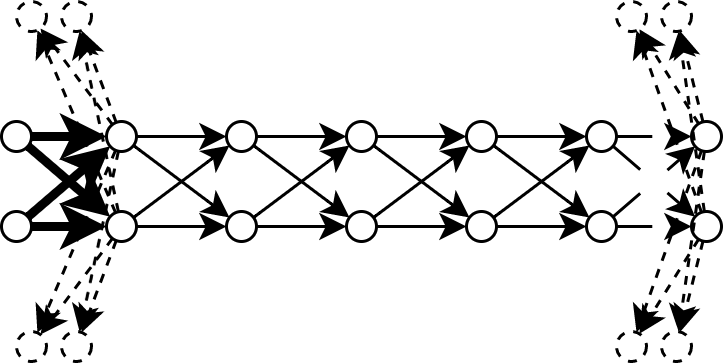}
        \caption{Instance constructed from the part of $S^4$.}
        \label{fig:Construction_chemin_2}
    \end{subfigure}
    \caption{Construction from an edge of $ \text{S}$ replaced by a path of length 5.}
    \label{fig:Construction_chemin}
\end{figure}

This variant of the Maximum Independent Set problem is $NP$-complete \cite{IndependentSet}. From an instance of \ProblemNameSource $(S, l)$, an instance $(G = (V, E), K)$ of the decision version of \ProblemNameEdition or \ProblemNameDeletion is constructed as follows:

\begin{itemize}
    \item Let $S^4 = (N,F)$ be the 4-subdivision of $S$. Since $S$ is cubic, the graph $S^4$ consists of vertices of degree 3 connected by paths of length 5.
    \item Each vertex $u \in N$ is assigned a distinct value $\alpha_u$, such that each path of length 5 in $S^4$ corresponding to an edge in $S$ has monotonic numbering (Figure~\ref{fig:Construction_chemin_1}).
    \item For each vertex $v \in N$, an oriented $K_{2,2}$ called $M_v$ is added to $G$. The digraph $M_v$ is referred to as a \emph{hinge}. The vertices at which the arcs of the hinge start (or end) are called \emph{source vertices} (resp. \emph{target vertices}). It should be noted that other $K_{2,2}$ structures may appear during construction, but only those corresponding to vertices of $S^4$ are called hinges.
    \item For every edge $(u, v) \in F$ where $\alpha_u < \alpha_v$, the two target vertices of $M_u$ are merged with the two source vertices of $M_v$ (Figure~\ref{fig:Construction_chemin_2}).
    \item The value $K = 2 \cdot (n-l)$ is fixed, where $n$ is the order of $S^4$.
\end{itemize}

\begin{figure}[ht!]
    \centering
    \begin{subfigure}[b]{0.45\textwidth}
        \centering
        \stackinset{c}{0\textwidth}{t}{0.025\textwidth}{1}{
        \stackinset{l}{0.03\textwidth}{c}{0\textwidth}{2}{
        \stackinset{r}{0.035\textwidth}{c}{0\textwidth}{3}{
        \stackinset{c}{0\textwidth}{b}{0.03\textwidth}{4}{
            \includegraphics[width=\textwidth]{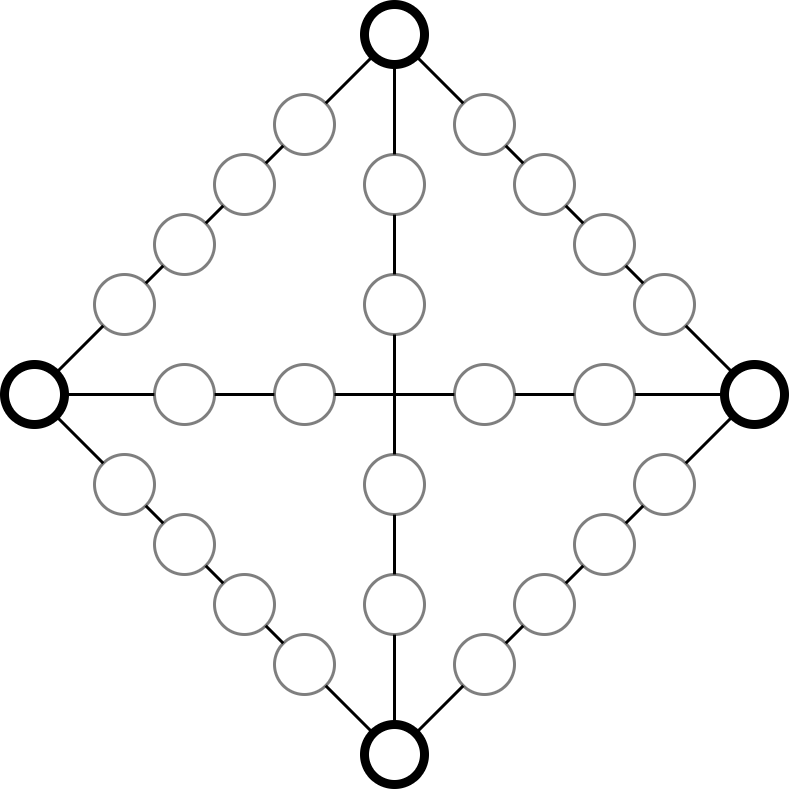}
        }}}}
        \caption{$S^4$}
        \label{fig:Construction_K22_1}
    \end{subfigure}
    \hfill
    \begin{subfigure}[b]{0.45\textwidth}
        \centering
        \includegraphics[width=\textwidth]{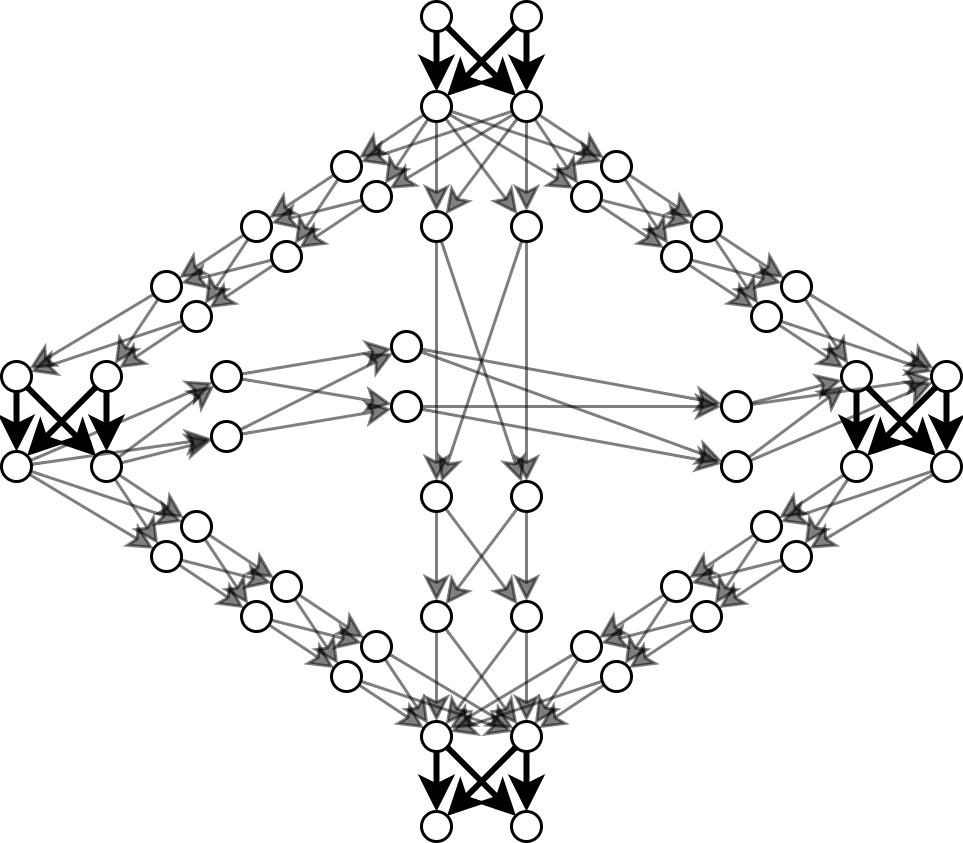}
        \caption{Instance constructed from $S^4$.}
        \label{fig:Construction_K22_2}
    \end{subfigure}
    \caption{The four possible configurations of adjacent hinges.}
    \label{fig:Construction_K22}
\end{figure}

When $(u, v)$ is an edge in $S^4$ with $\alpha_u < \alpha_v$, the term \emph{"precedes"} applies to $M_u$ with respect to $M_v$ because the arcs of the first hinge point towards the source vertices of the second, as illustrated in Figure~\ref{fig:Construction_chemin}, where each hinge precedes the one directly to its right. Similarly, the term \emph{"follows"} is used for the inverse relation ($M_v$ follows $M_u$). If $M_u$ precedes or follows $M_v$, the two hinges are said to be \emph{consecutive}. If $M_u$ and $M_v$ both follow or precede the same hinge, these two hinges are called \emph{adjacent}. This only occurs with degree-3 vertices in $S^4$, where at least two neighbors result in adjacent hinges. It should be noted that two hinges sharing a common vertex are either consecutive or adjacent. Figure~\ref{fig:Construction_K22} shows the four possible configurations for degree-3 vertices in $S^4$.


\begin{lemma}
\label{lem:structure}
    The digraph $G$ obtained by the reduction contains no Eight, Shortcut, or forbidden $Z$ as sub-digraphs. Every $Z$ is a sub-digraph of either a single hinge or two adjacent hinges. Every Deviation is a sub-digraph of two consecutive hinges.
\end{lemma}
\begin{proof}
    There are no Eight patterns because there are no 2-cycles in the digraph $G$, as by construction, no hinge is both a predecessor and a successor of the same hinge.
    
    Now, suppose that $G$ contains a Shortcut $S[x, y, z]$ as a sub-digraph. A single hinge does not contain a Shortcut. If the Shortcut is contained within two hinges, then two arcs are in the same hinge. Since a hinge does not contain a path of length two, these two arcs must share the same source or target vertex. It should be noted that, according to the construction above, there are no arcs in $G$ between two source vertices (or two target vertices) of the same hinge. Thus, the arcs $(x, y)$, $(x, z)$, and $(y, z)$ belong to three different hinges, respectively $M_u, M_v,$ and $M_w$. We observe that $M_{u}$ and $M_{v}$ follow the same hinge $M_{v'}$ because $(x, y)$ and $(x, z)$ have a common origin. Similarly, $M_{v}$ and $M_{w}$ precede the same hinge $M_{w'}$. Since $v' \neq w'$ (as $M_u$ cannot be both a predecessor and a successor of the same hinge) and since $v'$ and $w'$ are of degree 3, a path of size 2, $(v', v, w')$, exists in $S^4$ between these two degree-3 vertices, which is excluded by the hypothesis on $S^4$.
    
    Let $Z^f[x, y, z, t]$ be a forbidden $Z$ in $G$. Since a hinge is a $K_{2, 2}$ and adjacent hinges form a complete bipartite graph, the three arcs of $Z^f$ are not contained solely within adjacent hinges. Thus, $Z^f$ is present in at least two consecutive hinges, $M_u$ and $M_v$, such that $M_u$ precedes $M_v$. If $(x, y) \in M_u$, then $y$ is a source vertex of $M_v$. For this reason, $(z, y) \not\in M_v$ and therefore $(z, t) \in M_v$, however, in this case, $z$ is also a source vertex of $M_v$, and since there are no arcs between the two source vertices of $M_v$, a contradiction arises. The same contradiction occurs if $(z, t) \in M_u$. Finally, if $(z, y) \in M_u$, then because $M_v$ follows $M_u$, the arcs $(x, y)$ and $(z, t)$ cannot both belong to $M_v$, which is also a contradiction.
    
    Let $D[x, y, y', z]$ be a Deviation in $G$ not contained within two consecutive hinges. A Deviation cannot belong to a single hinge. Similarly, since adjacent hinges form a complete bipartite graph, a Deviation cannot be solely contained within multiple adjacent hinges. Since this Deviation is not contained within two consecutive hinges, the four arcs of $D[x, y, y', z]$ must belong to either three or four hinges.
    
    In the first case, two arcs belong to the same hinge $M_u$. If $\{(x, y), (x, y')\} \in M_u$, then $y$ and $y'$ are target vertices of the same hinge, and both arcs $(y, z)$ and $(y', z)$ belong to the same hinge following $M_u$. This is a contradiction. If $\{(x, y), (y', z)\} \in M_u$, there would be an arc $(x, y')$ between the two source vertices of $M_u$, which is also a contradiction.
    
    Otherwise, at least four hinges $M_u, M_v, M_w,$ and $M_t$ contain the four arcs $(x, y)$, $(x, y')$, $(y, z)$, and $(y', z)$ respectively. Thus, $M_u$ and $M_v$ follow the same hinge, and $M_w$ and $M_t$ precede the same hinge. It follows that $u$ is adjacent to a degree-3 vertex $u'$, and similarly, $w$ is a neighbor of a degree-3 vertex $w'$. Since $u' \neq w'$ and $M_u$ precedes $M_w$, $u$ and $w$ are neighbors. Consequently, $u'$ and $w'$ would be connected by a path of size 3, which is excluded by the hypothesis on $S^4$.
\end{proof}

The following lemma proves that for this particular instance, \ProblemNameEdition and \ProblemNameDeletion are equivalent problems because no arc addition is required to correct $G$. 

\begin{lemma}
\label{lem:sans_retrait}
    Let $G' = (V, E')$ be a feasible correction of $G = (
V,E)$. Let $G'' = (V, E '')$ with $E'' = E' \cap E$, then $G''$ is also a feasible correction of $G$.
\end{lemma}
\begin{proof}
    Since arc removal cannot create an Eight, a Shortcut, or a Deviation, $G''$ is $\{D, E, S\}$-free. If $G''$ contains a forbidden $Z$, $Z^f[x, y, z, t]$, then the three arcs $(x, y), (z, y)$ and $(z, t)$ belong to $E' \cap E$. According to Lemma~\ref{lem:structure}, every $Z$ in $G$ is contained within a $K_{2, 2}$, therefore $(x, t) \in E$. Having $(x, t) \not\in E''$, then $(x, t) \not\in E'$ and $G'$ contains the same $Z^f$ and is therefore not a line-digraph, which contradicts the lemma's hypothesis.
\end{proof}

In the following proof, a "feasible correction" refers to the \ProblemNameDeletion problem, where such a correction only involves removing arcs from $G$.

\begin{lemma}
\label{lem:maillon_consecutif_correction}
    Let $G'$ be a feasible correction of $G$ and let $M_u$ and $M_v$ be two consecutive hinges. Then either there exist two arcs in $M_u$ that are not in $G'$, or there exist two arcs in $M_v$ that are not in $G'$.
\end{lemma}
\begin{proof}
    The two hinges $M_u$ and $M_v$ contain Deviations, as illustrated in Figure~\ref{fig:maillon_1}. Since $G'$ is a feasible correction of $G$, at least one arc of $M_u \cup M_v$ is not in $G'$. Without loss of generality, we assume that one arc of $M_u$ is missing. Figure~\ref{fig:maillon_2} shows that this leads to a $Z^f$ in $M_u$ and thus a second arc must be removed.
    \begin{figure}[ht!]
        \centering
        \hfill
    \begin{subfigure}[b]{0.25\textwidth}
        \centering
        \includegraphics[height=\textwidth]{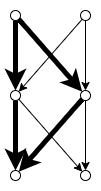}
        \caption{Deviation}
        \label{fig:maillon_1}
    \end{subfigure}
    \hfill
    \begin{subfigure}[b]{0.25\textwidth}
        \centering
        \includegraphics[height=\textwidth]{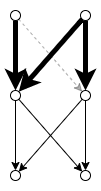}
        \caption{Z}
        \label{fig:maillon_2}
    \end{subfigure}
    \hfill
    \begin{subfigure}[b]{0.25\textwidth}
        \centering
        \includegraphics[height=\textwidth]{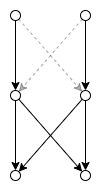}
        \caption{Line-digraph}
        \label{fig:maillon_3}
    \end{subfigure}
        \hfill
        \captionsetup{justification=centering}
        \caption{In bold: forbidden arc sets; in dashed grey: removed arcs.}
        \label{fig:maillon}
    \end{figure}
\end{proof}

In what follows, given a feasible correction $G'$ of $G$, a hinge is said to be \emph{complete} if none of its arcs from $G$ is removed in~$G'$.

\begin{lemma}
\label{lem:maillon_correction}
    Given a feasible correction $G'$ of $G$, there exists a feasible correction $G''$ containing all the arcs of $G'$ that consists only of complete hinges and hinges where exactly two arcs have been removed.
\end{lemma}

\begin{figure}[ht!]
    \centering
    \hfill
    \begin{subfigure}[b]{0.32\textwidth}
        \centering
        \includegraphics[height=\textwidth]{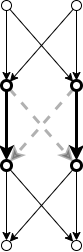}
        \caption{Case 1}
        \label{fig:maillon_min_1}
    \end{subfigure}
    \hfill
    \begin{subfigure}[b]{0.32\textwidth}
        \centering
        \includegraphics[height=\textwidth]{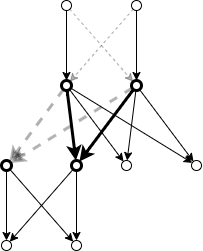}
        \caption{Case 2}
        \label{fig:maillon_min_2}
    \end{subfigure}
    \hfill
    \begin{subfigure}[b]{0.32\textwidth}
        \centering
        \includegraphics[height=\textwidth]{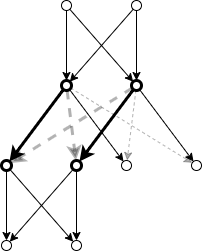}
        \caption{Case 3}
        \label{fig:maillon_min_3}
    \end{subfigure}
    \hfill
    \captionsetup{justification=centering}
    \caption{Bold: arcs of hinge $M$ that are preserved; thick dashed grey: removed arcs. Thin dashed grey: arcs that cannot be present on the preceding or following hinges.}
    \label{fig:maillon_min}
\end{figure}

\begin{proof}
    In $G'$, the absence of an arc in a hinge implies the absence of another arc, otherwise there would be a forbidden $Z$ with the other three arcs of the hinge. Therefore, $G'$ consists only of complete hinges and hinges from which at least two arcs have been removed.
    
    The method for transforming hinges from which at least three arcs have been removed in $G'$ into hinges with exactly two removed arcs is described below. Let $H = G'$. Throughout this process, $H$ remains a feasible correction.
    
    Consider an arbitrary non-complete hinge $M_u$ with at least three removed arcs. We assume that $M_u$ has no adjacent hinge or that all its adjacent hinges follow the same hinge $M_w$ (the case where they precede the same hinge is symmetric, considering arcs in the opposite direction, which does not affect the presence of Deviation or $Z^f$). Two scenarios are considered: either there exists a complete adjacent hinge to $M_u$, or none of the adjacent hinges of $M_u$ are complete.
    \begin{itemize}
        \item In the first case, let $M_v$ be a complete adjacent hinge to $M_u$. Since $H$ is a feasible correction, $M_u$ cannot contain only one arc, as such an arc would form a $Z^f$ with the arcs of $M_v$. Thus, $M_u$ is empty. According to Lemma~\ref{lem:maillon_consecutif_correction}, at least two arcs of $M_w$ are removed in $H$. The digraph $H$ is then modified by adding two arcs to $M_u$ having the same target vertex. It can be noted that the remaining arcs of $M_w$ do not form a Deviation with the arcs of $M_v$, and therefore do not form one with the added arcs either. Furthermore, these two arcs form a $K_{2,2}$ with the arcs of an adjacent hinge and therefore do not create any forbidden sub-digraph with any following hinge.
        
        \item In the second case, there is no complete hinge adjacent to $M_u$ or $M_u$ has no adjacent hinge. Three sub-cases are considered, as illustrated in Figure~\ref{fig:maillon_min}:
        
        \begin{itemize}
            \item Firstly, if $M_u$ has no adjacent hinge, then $M_u$ can be replaced by a matching. This does not create any Deviation with preceding or following hinges, and there is no adjacent hinge with which it could form a $Z^f$.
            
            \item Secondly, if there exists a hinge adjacent to $M_u$ containing two arcs with the same target vertex, then, as in the first case (the complete adjacent hinge case), it is possible to (re)add two arcs to $M_u$ such that they have the same target vertex.
            
            \item Finally, if $M_u$ has adjacent hinges, but none are complete and none contain two arcs with the same target vertex, adding arcs to $M_u$ so that it contains two arcs forming a matching does not create any Deviation with preceding or following hinges. Furthermore, since no adjacent hinge contains two arcs with the same target vertex, no forbidden $Z$ can be formed.
        \end{itemize}
    \end{itemize}
    
    In both cases, each iteration of the process adds arcs to hinges having at least three removed arcs while preserving the feasible correction property of $H$. Repeating this process until each hinge is complete or has exactly two arcs removed yields the desired correction $G'' = H$.
\end{proof}

\begin{lemma}
\label{lem:reduction_retour}
    If there exists a feasible correction $G'$ of $G$ at a distance of at most $K$ from $G$, then there exists an independent set (stable) of $S^4$ with at least $l$ vertices.
\end{lemma}
\begin{proof}
    If $G'$ is a feasible correction with respect to \ProblemNameEdition, according to Lemma~\ref{lem:sans_retrait}, it can be assumed without loss of generality that $G'$ contains no added arcs, which also makes it a correction with respect to \ProblemNameDeletion. There then exists a correction $G''$ containing $G'$ consisting solely of complete hinges and hinges with exactly two removed arcs, according to Lemma~\ref{lem:maillon_correction}.
    
    Since $G''$ contains $G'$, the Hamming distance between $G$ and $G''$ is less than the distance between $G$ and $G'$, and thus less than $K = 2 \cdot (n - l)$. The distance between $G$ and $G''$ is exactly $2 \cdot (n - h)$, where $h$ is the number of complete hinges in $G''$. Let $I$ be the set of vertices corresponding to the complete hinges in $G''$.
    
    Since two complete hinges in $G''$ cannot follow each other according to Lemma~\ref{lem:maillon_consecutif_correction}, and since $M_u$ follows $M_v$ in $G$ if and only if $u$ and $v$ are neighbors in $S^4$, it follows that $I$ is an independent set of $S^4$ of size $h \geq l$.
\end{proof}

\begin{lemma}
\label{lem:reduction_aller}
    If $S^4$ contains an independent set with $l$ vertices, then there exists a feasible correction $G'$ of $G$ with respect to \ProblemNameDeletion at a distance of at most $K$.
\end{lemma}
\begin{proof}
    Let $G'$ be the digraph obtained by removing all arcs from each hinge that does not correspond to a vertex in $I$. We observe that $G'$ is a feasible correction of $G$ with respect to \ProblemNameDeletion at a distance of $4 \cdot (n - l)$.
    
    According to Lemma~\ref{lem:maillon_correction}, it is possible to construct a feasible correction $G''$ of $G$ at a distance of at most $2 \cdot (n - l)$ where all empty hinges are replaced by complete hinges or hinges containing 2 arcs.
\end{proof}

The combination of these two reduction directions thus establishes the complexity of the problem and yields the following theorem:
\begin{theorem}
    \label{the:deletion:edition:zffree:npc}
    The decision versions of the \ProblemNameDeletion and \ProblemNameEdition problems are $NP$-complete, even for bounded-degree, acyclic, $\{E, S, Z^f\}$-free digraphs.
\end{theorem}
\begin{proof}
    Determining whether a digraph is a line-digraph (and thus whether a correction is feasible with respect to \ProblemNameDeletion or \ProblemNameEdition) can be done in polynomial time. Therefore, the problem belongs to $NP$.
    
    Since the described reduction can be performed in polynomial time, the theorem follows from Lemmas~\ref{lem:reduction_retour} and \ref{lem:reduction_aller}.
\end{proof}

\begin{remark}
A similar reduction also proves that an oriented variant of the matching problem (given a digraph $G$, seeks to find a maximum-size sub-digraph $G'$ containing no directed path of length two) is $NP$-hard. This can be achieved by replacing each hinge with a simple edge in the reduction. The complete hinges then correspond to the remaining arcs of $G'$.
\end{remark}


\subsection{Complexity for the class of $\{D, E, S\}$-free digraphs}
\label{sec:deletion:edition:desfree:npc}

It is shown that the \ProblemNameEdition and \ProblemNameDeletion problems are $NP$-complete even if the input digraph is $\{D, E, S\}$-free, using a polynomial reduction from \ProblemNameThreeSAT.

\begin{problem}[\ProblemNameThreeSAT]
Given a formula of $m$ disjunctive clauses $F = \wedge_{i=1}^{m} C_{i}$ over $n$ variables $X = \{x_1, x_2, \dots, x_n\}$ where each clause contains 3 distinct literals, does there exist an assignment of the variables such that $F$ is satisfied?
\end{problem}

Without loss of generality, it is assumed that no clause contains a literal and its negation.

\subsubsection{Problem Reduction}

\begin{figure}[ht!]
    \centering
     \stackinset{c}{0\textwidth}{t}{0.02\textwidth}{\text{\scriptsize $x_{i}$}}{
     \stackinset{l}{0.06\textwidth}{t}{0.06\textwidth}{\text{\scriptsize $x_{ik}^0$}}{
     \stackinset{l}{0.15\textwidth}{t}{0.06\textwidth}{\text{\scriptsize $x_{ik}^1$}}{
     \stackinset{l}{0.245\textwidth}{t}{0.06\textwidth}{\text{\scriptsize $x_{ik}^2$}}{
     \stackinset{c}{0\textwidth}{t}{0.06\textwidth}{\text{\scriptsize $x_{ik}^3$}}{
     \stackinset{r}{0.245\textwidth}{t}{0.06\textwidth}{\text{\scriptsize $x_{ik}^4$}}{
     \stackinset{r}{0.15\textwidth}{t}{0.06\textwidth}{\text{\scriptsize $x_{ik}^5$}}{
     \stackinset{r}{0.06\textwidth}{t}{0.06\textwidth}{\text{\scriptsize $x_{ik}^6$}}{
     \stackinset{c}{0\textwidth}{c}{0\textwidth}{\text{\text{\scriptsize $c_{k}$}}}{
     \stackinset{l}{0.06\textwidth}{b}{0.06\textwidth}{\text{\scriptsize $x_{jk}^0$}}{
     \stackinset{l}{0.15\textwidth}{b}{0.06\textwidth}{\text{\scriptsize $x_{jk}^1$}}{
     \stackinset{l}{0.245\textwidth}{b}{0.06\textwidth}{\text{\scriptsize $x_{jk}^2$}}{
     \stackinset{c}{0\textwidth}{b}{0.06\textwidth}{\text{\scriptsize $x_{jk}^3$}}{
     \stackinset{r}{0.245\textwidth}{b}{0.06\textwidth}{\text{\scriptsize $x_{jk}^4$}}{
     \stackinset{r}{0.15\textwidth}{b}{0.06\textwidth}{\text{\scriptsize $x_{jk}^5$}}{
     \stackinset{r}{0.06\textwidth}{b}{0.06\textwidth}{\text{\scriptsize $x_{jk}^6$}}{
     \stackinset{c}{0\textwidth}{b}{0.02\textwidth}{\text{\scriptsize $x_{j}$}}{
     \includegraphics[width=0.7\textwidth]{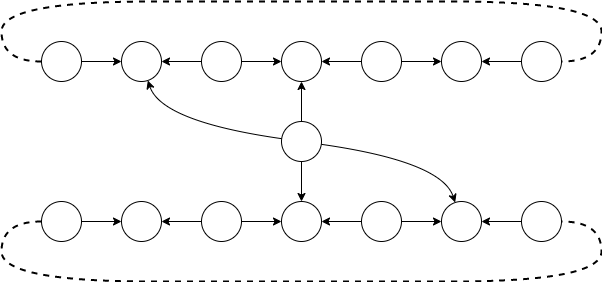}
     }}}}}}}}}}}}}}}}}
    \caption{Illustration of the reduction to \ProblemNameDeletion and \ProblemNameEdition from \ProblemNameThreeSAT with a clause $C_k = (x_i \lor \bar{x_j} \lor \_)$}
    \label{fig:deletion:edition:desfree:npc:reductionto3sat:example}
\end{figure}

The transformation takes as input an instance $(F, C, X)$ of \ProblemNameThreeSAT and produces an instance $(G, K)$ of the decision version of \ProblemNameEdition or \ProblemNameDeletion as follows and as illustrated in Figure~\ref{fig:deletion:edition:desfree:npc:reductionto3sat:example}:
\begin{itemize}
    \item For each variable $x_i \in X$, a cycle with $6m$ vertices and arcs is constructed, hereafter called the \emph{variable-cycle} of $x_i$. The directions of the arcs alternate throughout the cycle, such that three successive arcs form a $Z^f$.
    
    Each variable-cycle is divided into \emph{segments}. Each segment contains $6$ arcs and $7$ vertices forming a chain. For each $j \in \llbracket 1; m \rrbracket$, the $j$-th segment is associated with the clause $C_j$. The $p$-th vertex of this segment is denoted $x_{ij}^p$, for $p \in \llbracket 0; 6 \rrbracket$, with the relation $x_{ij}^6 = x_{i(j+1)}^0$ ($x_{im}^6 = x_{i1}^0$), so that some vertices belong to two segments. By convention, the first arc of each segment goes from $x_{ij}^0$ to $x_{ij}^1$.
    \item For each clause $C_j \in C$, a vertex $c_j$ is added to $G$ and connected to the three variable-cycles of its literals:
    \begin{itemize}
    \item If $x_i$ is a literal of $C_j$, the arcs $(c_j, x_{ij}^1)$ and $(c_j, x_{ij}^3)$ are added.
    \item If $\bar{x_i}$ is a literal of $C_j$, the arcs $(c_j, x_{ij}^3)$ and $(c_j, x_{ij}^5)$ are added.
    \end{itemize}
\end{itemize}

Finally, the value $K = (2n + 4) \cdot m$ is set. It should be noted that $G$ contains no Deviation, Eight, or Shortcut patterns.

\subsubsection{Forward Direction}

It is first shown that if $F$ is satisfiable, then $(G, K)$ constitutes a positive instance.

\begin{lemma}
\label{lem:deletion:edition:desfree:npc:direct}
If $F$ is satisfiable, there exists a feasible correction $H$ of $G$ with respect to \ProblemNameDeletion and \ProblemNameEdition at a distance~$K$.
\end{lemma}
\begin{proof}
Assuming that $(F, C, X)$ admits a satisfying truth assignment, a correction $H$ of $G$ at distance $K$ is constructed as follows:
\begin{itemize}
    \item For each variable $x_i \in X$, and for each $j \in \llbracket 1; m \rrbracket$, the arcs $(x_{ij}^0, x_{ij}^1)$ and $(x_{ij}^4, x_{ij}^3)$ of the $j$-th segment of the variable-cycle of $x_i$ are removed if $x_i$ is true, while the arcs $(x_{ij}^2, x_{ij}^3)$ and $(x_{ij}^6, x_{ij}^5)$ are removed otherwise.
    \item For each clause $C_j \in C$, one true literal of $C_j$ is chosen and the four arcs connecting $c_j$ to the variable-cycles of the other two literals are removed ($(c_k,x_{ik}^1), (c_k,x_{ik}^3), (c_k,x_{jk}^3), (c_k,x_{jk}^5)$ in Figure~\ref{fig:deletion:edition:desfree:npc:reductionto3sat:example}). Such a true literal exists because $F$ is satisfied.
\end{itemize}

Let $H$ be the resulting correction. The digraph $H$ is at distance exactly $K$ from $G$. Since $H$ is a sub-digraph of $G$, it contains no Deviation, Eight, or Shortcut patterns. In each variable-cycle, one out of every three arcs is removed. Consequently, these variable-cycles cannot contain any $Z^f$. Finally, for each clause $C_j \in C$, the vertex $c_j$ is incident in $H$ to the two arcs connecting it to a true literal. If this literal is $x_i$, then, first, $x_i$ is true and the arcs $(x_{ij}^0, x_{ij}^1)$ and $(x_{ij}^4, x_{ij}^3)$ are removed, and second, $c_j$ is incident to the arcs $(c_j, x_{ij}^1)$ and $(c_j, x_{ij}^3)$. Thus, the connected component of $H$ containing $c_j$ is a $K_{2,2}$ and contains no $Z^f$. The case where the literal is $\bar{x_i}$ is symmetric. It follows that $H$ is a feasible correction.
\end{proof}

\subsubsection{Reverse Direction}

\paragraph{Canonical Case}

A correction of the variable-cycle of $x_i$ is said to be \emph{normal} if and only if one out of three arcs of the variable-cycle is removed. The correction is said to be :
\begin{itemize}
    \item positive if $(x_{ij}^0, x_{ij}^1)$ and $(x_{ij}^4, x_{ij}^3)$ are removed for each segment, 
    \item negative if $(x_{ij}^6, x_{ij}^5)$ and $(x_{ij}^2, x_{ij}^3)$ are removed for each segment, 
    \item undefined if $(x_{ij}^2, x_{ij}^1)$ and $(x_{ij}^4, x_{ij}^5)$ are removed for each segment.
\end{itemize}

It is first shown that a feasible correction with respect to \ProblemNameDeletion at distance $K$ implies that $F$ is satisfiable, assuming that at least 4 arcs incident to $c_j$ are removed for each clause $C_j$.

\begin{lemma}
\label{lem:deletion:edition:desfree:npc:clausecorrection_valide}
If there exists a feasible correction $H$ of $G$ with respect to \ProblemNameDeletion where, for each clause $C_j$, at least 4 arcs incident to $c_j$ are removed and such that the distance between $G$ and $H$ is at most $K$, then each variable-cycle has a normal correction. 
\end{lemma}
\begin{proof}
Since $K = 2nm + 4m$, if, for each of the $m$ clause vertices, 4 incident arcs are removed, there remain at most $2nm$ removals distributed over the $n$ variable-cycles. However, in order to correct the four $Z^f$ of a segment, at least 2 removals are necessary. There are then exactly $2m$ removals per variable-cycle. In other words, one third of the arcs of the variable-cycles are removed. Given that the presence of three successive arcs in a variable-cycle constitutes a $Z^f$ pattern, $H$ is feasible if and only if the correction of each variable-cycle is normal.
\end{proof}

\begin{lemma}
\label{lem:deletion:edition:desfree:npc:clausecorrection_invalide}
Let $H$ be a feasible correction of $G$ with respect to \ProblemNameDeletion where each variable-cycle is corrected by a normal correction. Let $C_j$ be a clause of $F$. If, in $H$, each variable-cycle of a positive (resp. negative) literal of $C_j$ has an undefined or negative (resp. undefined or positive) correction, then at least 5 arcs incident to $c_j$ are removed.
\end{lemma}
\begin{proof}
Without loss of generality, and by symmetry of the arc construction for negative literals, we assume that $C_j = (x_1 \vee x_2 \vee x_3)$. It is established that in $H$, for all $i \in \{1, 2, 3\}$, either $(c_j, x_{ij}^1)$ or $(c_j, x_{ij}^3)$ is removed because otherwise, if the variable-cycle of $x_i$ shows a negative correction, then $H$ contains $Z^f[x_{ij}^2, x_{ij}^1, c_j, x_{ij}^3]$ and, if it shows an undefined correction, then $H$ contains $Z^f[x_{ij}^2, x_{ij}^3, c_j, x_{ij}^1]$.

For all $i \neq i' \in \{1, 2, 3\}$, at least one of the two arcs $(c_j, x_{ij}^1), (c_j, x_{i'j}^1)$ is removed. Indeed, otherwise, since the correction of $x_i$ is not positive, $H$ contains $Z^f[x_{ij}^0, x_{ij}^1, c_j, x_{i'j}^1]$. A similar argument proves that $H$ cannot contain $(c_j, x_{ij}^1)$ and $(c_j, x_{i'j}^3)$, nor $(c_j, x_{ij}^3)$ and $(c_j, x_{i'j}^3)$. 
 
 Consequently, at most one arc incident to $c_j$ is not removed in $H$.
\end{proof}

\begin{lemma}
\label{lem:deletion:edition:desfree:npc:backward}
If there exists a feasible correction $H$ of $G$ with respect to \ProblemNameDeletion where, for each clause $C_j$, at least 4 arcs incident to $c_j$ are removed and such that the distance between $G$ and $H$ is at most $K$, then $F$ is satisfiable.
\end{lemma}
\begin{proof}
By Lemma~\ref{lem:deletion:edition:desfree:npc:clausecorrection_valide}, each variable-cycle is corrected with a normal correction. We observe that, since $K = 2nm + 4m$, exactly 4 arcs incident to $c_j$ are removed for each clause $C_j$. By Lemma~\ref{lem:deletion:edition:desfree:npc:clausecorrection_invalide}, for each clause $C_j$, at least one positive (resp. negative) literal of the clause possesses a positive (resp. negative) correction. A truth assignment is thus defined: variable $x_i$ is set to true if the variable-cycle of $x_i$ has a positive correction, and to false in the case of a negative or undefined correction. This assignment satisfies $C_j$ for all $j$, and therefore $F$ is satisfied.
\end{proof}

The rest of this section is dedicated to proving that, firstly, no arc addition is useful in a feasible correction at distance $K$ to solve \ProblemNameEdition and, secondly, that in a feasible correction at distance $K$, at least 4 arcs incident to each clause vertex are removed. The $NP$-completeness of \ProblemNameEdition and \ProblemNameDeletion is thus established.

\begin{figure}[ht!]
    \centering
     \stackinset{c}{0\textwidth}{t}{0.02\textwidth}{\text{\scriptsize $x_{i}$}}{
     \stackinset{l}{0.06\textwidth}{t}{0.06\textwidth}{\text{\scriptsize $x_{ik}^0$}}{
     \stackinset{l}{0.15\textwidth}{t}{0.06\textwidth}{\text{\scriptsize $x_{ik}^1$}}{
     \stackinset{l}{0.245\textwidth}{t}{0.06\textwidth}{\text{\scriptsize $x_{ik}^2$}}{
     \stackinset{c}{0\textwidth}{t}{0.06\textwidth}{\text{\scriptsize $x_{ik}^3$}}{
     \stackinset{r}{0.245\textwidth}{t}{0.06\textwidth}{\text{\scriptsize $x_{ik}^4$}}{
     \stackinset{r}{0.15\textwidth}{t}{0.06\textwidth}{\text{\scriptsize $x_{ik}^5$}}{
     \stackinset{r}{0.06\textwidth}{t}{0.06\textwidth}{\text{\scriptsize $x_{ik}^6$}}{
     \stackinset{c}{0\textwidth}{c}{0\textwidth}{\text{\scriptsize $c_{k}$}}{
     \stackinset{l}{0.06\textwidth}{b}{0.06\textwidth}{\text{\scriptsize $x_{jk}^0$}}{
     \stackinset{l}{0.15\textwidth}{b}{0.06\textwidth}{\text{\scriptsize $x_{jk}^1$}}{
     \stackinset{l}{0.245\textwidth}{b}{0.06\textwidth}{\text{\scriptsize $x_{jk}^2$}}{
     \stackinset{c}{0\textwidth}{b}{0.06\textwidth}{\text{\scriptsize $x_{jk}^3$}}{
     \stackinset{r}{0.245\textwidth}{b}{0.06\textwidth}{\text{\scriptsize $x_{jk}^4$}}{
     \stackinset{r}{0.15\textwidth}{b}{0.06\textwidth}{\text{\scriptsize $x_{jk}^5$}}{
     \stackinset{r}{0.06\textwidth}{b}{0.06\textwidth}{\text{\scriptsize $x_{jk}^6$}}{
     \stackinset{c}{0\textwidth}{b}{0.02\textwidth}{\text{\scriptsize $x_{j}$}}{
     \stackinset{l}{0.2\textwidth}{t}{0.016\textwidth}{\text{\small $A$}}{
     \stackinset{l}{0.245\textwidth}{c}{-0.046\textwidth}{\text{\small $B$}}{
     \stackinset{c}{-0.04\textwidth}{c}{0.040\textwidth}{\text{\small $C_1$}}{
     \stackinset{l}{0.2\textwidth}{c}{0\textwidth}{\text{\small $C_2$}}{
     \stackinset{r}{0.2\textwidth}{c}{0\textwidth}{\text{\small $C_3$}}{
     \stackinset{c}{0.04\textwidth}{c}{-0.048\textwidth}{\text{\small $D$}}{
     \includegraphics[width=0.7\textwidth]{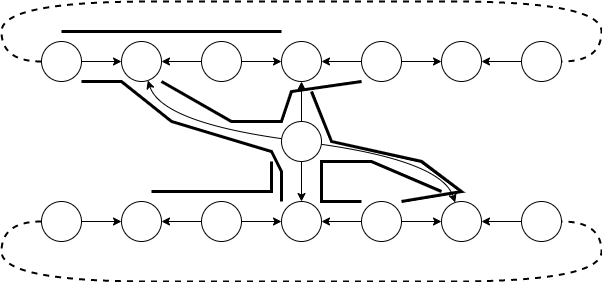}
     }}}}}}}}}}}}}}}}}}}}}}}
    \caption{Illustration of the types of $Z$}
    \label{fig:deletion:edition:desfree:npc:reductionto3sat:Z}
\end{figure}

\paragraph{Irrelevance of arc addition}
The digraph $G$ contains several $K_{2, 2}$ as shown in Figure~\ref{fig:deletion:edition:desfree:npc:reductionto3sat:Z}. Each sub-digraph of this type in $G$ is either the set of four vertices $\{c_j, x_{ij}^1, x_{ij}^2, x_{ij}^3\}$ if $x_i$ is a literal of $C_j$, or $\{c_j, x_{ij}^3, x_{ij}^4, x_{ij}^5\}$ if $\bar{x_i}$ is a literal of $C_j$.

The $Z$ in $G$ are here partitioned according to the following categories:
\begin{itemize}
    \item Type $A$: the $Z$ contains four consecutive vertices of a variable-cycle. 
    \item Type $B$: the $Z$ contains two arcs of a variable-cycle not included in a $K_{2, 2}$ and one arc connecting a clause vertex $c_j$ to this same variable-cycle.
    \item Type $C_1$: the $Z$ contains one arc of a variable-cycle not included in a $K_{2, 2}$ and the two arcs connecting a clause vertex $c_j$ to this same variable-cycle. 
    \item Type $C_2$: the $Z$ contains one arc of a variable-cycle $x_i$ not included in a $K_{2, 2}$ and two arcs incident to a clause vertex $c_j$, only one of which is incident to a vertex of the variable-cycle $x_i$.
    \item Type $C_3$: the $Z$ contains one arc of a variable-cycle $x_i$ included in a $K_{2, 2}$ and two arcs incident to a clause vertex $c_j$, only one of which is incident to a vertex of the variable-cycle $x_i$.
    \item Type $D$: the $Z$ is included in a $K_{2, 2}$. 
\end{itemize}

It is observed that in a type $A$ $Z$, at least one arc does not belong to any $K_{2, 2}$ in $G$, and that in a type $C_3$ $Z$, each arc belongs to a $K_{2, 2}$ but two $K_{2, 2}$ are involved. Finally, all $Z$ of this type are forbidden, except for the type $D$ $Z$.

\begin{lemma}
\label{lem:deletion:edition:desfree:npc:irrelevantaddition}
Let $G' = (V, E')$ be a feasible correction of $G =(V, E)$ to solve \ProblemNameEdition where at least one arc is added; then there exists a feasible correction $G'' = (V, E'')$ with respect to \ProblemNameDeletion such that the Hamming distance between $G$ and $G''$ is less than or equal to that between $G$ and $G'$.
\end{lemma}
\begin{proof}
Algorithm~\ref{alg:deletion:edition:desfree:npc:irrelevantaddition} constructs $G''$ from $G'$ and $G$, which proves the lemma.

 \begin{algorithm}[ht!]
 \caption{Construction of $G''$ in Lemma~\ref{lem:deletion:edition:desfree:npc:irrelevantaddition}.}
  \label{alg:deletion:edition:desfree:npc:irrelevantaddition}
 \begin{algorithmic}[1]
 \State $G'' \leftarrow (V, E \cap E')$ \label{algoline:deletion:edition:desfree:npc:irrelevantaddition:1}
 \For{each $Z^f[x, y, z, t]$ of $G$} \label{algoline:deletion:edition:desfree:npc:irrelevantaddition:2}
    \If{$Z[x, y, z, t]$ is a sub-digraph of $G'$ and $(x, t) \in E'$} \label{algoline:deletion:edition:desfree:npc:irrelevantaddition:3}
        \If{at least one arc of the $Z^f$ is not in any $K_{2, 2}$ of $G$} \label{algine:deletion:edition:desfree:npc:irrelevantaddition:4}
            \State Remove this arc from $E''$ \label{algoline:deletion:edition:desfree:npc:irrelevantaddition:5}
        \Else \Comment{The type of the $Z^f$ is $C_3$ and $z = c_j$ for some $j$} \label{algoline:deletion:edition:desfree:npc:irrelevantaddition:6}
            \State Remove $(z, t)$ from $E''$ \label{algoline:deletion:edition:desfree:npc:irrelevantaddition:7}
        \EndIf
    \EndIf
 \EndFor
 \end{algorithmic}
 \end{algorithm}
 
No type $D$ $Z$ is considered by the loop at Line~\ref{algoline:deletion:edition:desfree:npc:irrelevantaddition:2} because only forbidden $Z$ are enumerated. Consequently, the arc $(x, t)$ mentioned at Line~\ref{algoline:deletion:edition:desfree:npc:irrelevantaddition:3} is necessarily added to $G'$.

The Hamming distance between $G$ and $G''$ is then evaluated. It is first observed that every arc removed in $G'$ is also removed in $G''$. The set of arcs removed at Lines~\ref{algoline:deletion:edition:desfree:npc:irrelevantaddition:5} and \ref{algoline:deletion:edition:desfree:npc:irrelevantaddition:7} of Algorithm~\ref{alg:deletion:edition:desfree:npc:irrelevantaddition} is denoted $r(a)$ with $a$ being the arc $(x, t)$ at Line~\ref{algoline:deletion:edition:desfree:npc:irrelevantaddition:3}. If $|r(a)| \leq 1$ for each arc, then the number of arcs removed in $G''$ is less than or equal to the distance between $G$ and $G'$. If $|r(a)| \geq 2$, then there exists an arc $(x, t)$ that is considered at least twice at Line~\ref{algoline:deletion:edition:desfree:npc:irrelevantaddition:3} by the loop of Line~\ref{algoline:deletion:edition:desfree:npc:irrelevantaddition:2}. The two $Z^f$ involved necessarily have the same origin and destination. Considering the 5 types of $Z^f$ in $G$, there are two possibilities:
\begin{itemize}
    \item either the two $Z^f$ are respectively of type $A$ and $C_1$ (for example $Z^f[x_{ij}^0, x_{ij}^1, x_{ij}^2, x_{ij}^3]$ and $Z^f[x_{ij}^0, x_{ij}^1, c_j, x_{ij}^3]$ for some clause $C_j$ containing the literal $x_i$). In this case, the two $Z^f$ share an arc and this same arc is the only one not belonging to a $K_{2, 2}$. Thus, it is removed at Line~\ref{algoline:deletion:edition:desfree:npc:irrelevantaddition:5} in both cases and $r(a)$ contains this single arc. 
    \item or the two $Z^f$ are of type $C_3$ (for example $Z^f[x_{i_1j}^2, x_{i_1j}^1, c_j, x_{i_2j}^3]$ and $Z^f[x_{i_1j}^2, x_{i_1j}^3, c_j, x_{i_2j}^3]$ for some clause $C_j$ containing the literals $x_{i_1}$ and $x_{i_2}$). Since the destinations $t$ of the two $Z^f$ are identical, the clause vertices involved in both $Z^f$ are the same and the same arc $(c_j, t)$ is removed at Line~\ref{algoline:deletion:edition:desfree:npc:irrelevantaddition:7} for some clause $C_j$. Here again, $r(a)$ contains this single arc. 
\end{itemize}

Consequently, $|r(a)|\leq 1$ and the distance between $G$ and $G''$ is less than or equal to the distance between $G$ and $G'$.

Finally, it is proven that $G''$ is a feasible correction with respect to \ProblemNameDeletion. Since $G''$ is a sub-digraph of $G$, it contains no Deviation, nor Eight or Shortcut patterns. Any forbidden sub-digraph appearing in $G''$ would then be either an existing $Z^f$ in $G$, or a $Z^f$ obtained by removing an arc from a $K_{2, 2}$.

Consider a $Z^f[x, y, z, t]$ existing in $G$. On the one hand, if $Z[x, y, z, t]$ is in $G'$, since $G'$ is a feasible correction, the arc $(x, t)$ belongs to $E'$. In this case, an arc of $Z^f[x, y, z, t]$ is removed from $E''$ at Line~\ref{algoline:deletion:edition:desfree:npc:irrelevantaddition:5} or \ref{algoline:deletion:edition:desfree:npc:irrelevantaddition:7}. On the other hand, if $Z[x, y, z, t]$ is not a sub-digraph of $G'$ and since $E'' \subset E'$, then $Z^f[x, y, z, t]$ cannot be a sub-digraph of $G''$. In both cases, such a $Z^f$ cannot appear in $G''$.

Now, we assume the existence of a $Z^f$ in $G''$ obtained by removing an arc from a $K_{2, 2}$ of $G$. Without loss of generality, we consider a $K_{2, 2}$ containing the four vertices $\{c_j, x_{1j}^1, x_{1j}^2, x_{1j}^3\}$ where $C_j$ is the clause $(x_1 \vee x_2 \vee x_3)$ (see Figure~\ref{fig:deletion:edition:desfree:npc:reductionto3sat:voisinage}). One arc among $(c_j, x_{1j}^1)$, $(c_j, x_{1j}^3)$, $(x_{1j}^2, x_{1j}^1)$, $(x_{1j}^2, x_{1j}^3)$ is removed in $G''$. Since $G''$ is a sub-digraph of $G'$, then $G'$ contains the three remaining arcs in $E''$ and it also contains the removed arc since $G'$ is a feasible correction. Consequently, such an arc is removed from $G''$ if and only if it was removed from $E''$ at Line~\ref{algoline:deletion:edition:desfree:npc:irrelevantaddition:5} or \ref{algoline:deletion:edition:desfree:npc:irrelevantaddition:7}. None of the four arcs can be removed at Line~\ref{algoline:deletion:edition:desfree:npc:irrelevantaddition:5} because they belong to a $K_{2, 2}$. The only arcs that could be removed at Line~\ref{algoline:deletion:edition:desfree:npc:irrelevantaddition:7} are $(c_j, x_{1j}^1)$ and $(c_j, x_{1j}^3)$.

\begin{figure}[ht!]
    \centering
     \stackinset{l}{0.015\textwidth}{t}{0.018\textwidth}{\text{\scriptsize $x_{1j}^0$}}{
     \stackinset{l}{0.12\textwidth}{t}{0.018\textwidth}{\text{\scriptsize $x_{1j}^1$}}{
     \stackinset{l}{0.23\textwidth}{t}{0.018\textwidth}{\text{\scriptsize $x_{1j}^2$}}{
     \stackinset{c}{0\textwidth}{t}{0.018\textwidth}{\text{\scriptsize $x_{1j}^3$}}{
     \stackinset{r}{0.23\textwidth}{t}{0.018\textwidth}{\text{\scriptsize $x_{1j}^4$}}{
     \stackinset{r}{0.12\textwidth}{t}{0.018\textwidth}{\text{\scriptsize $x_{3j}^0$}}{
     \stackinset{r}{0.015\textwidth}{t}{0.018\textwidth}{\text{\scriptsize $x_{3j}^1$}}{
     \stackinset{c}{0\textwidth}{c}{0\textwidth}{\text{\scriptsize $c_{j}$}}{
     \stackinset{r}{0.015\textwidth}{c}{0\textwidth}{\text{\scriptsize $x_{3j}^2$}}{
     \stackinset{l}{0.015\textwidth}{b}{0.018\textwidth}{\text{\scriptsize $x_{2j}^4$}}{
     \stackinset{l}{0.12\textwidth}{b}{0.018\textwidth}{\text{\scriptsize $x_{2j}^3$}}{
     \stackinset{l}{0.23\textwidth}{b}{0.018\textwidth}{\text{\scriptsize $x_{2j}^2$}}{
     \stackinset{c}{0\textwidth}{b}{0.018\textwidth}{\text{\scriptsize $x_{2j}^1$}}{
     \stackinset{r}{0.23\textwidth}{b}{0.018\textwidth}{\text{\scriptsize $x_{2j}^0$}}{
     \stackinset{r}{0.12\textwidth}{b}{0.018\textwidth}{\text{\scriptsize $x_{3j}^4$}}{
     \stackinset{r}{0.015\textwidth}{b}{0.018\textwidth}{\text{\scriptsize $x_{3j}^3$}}{
     \includegraphics[width=0.7\textwidth]{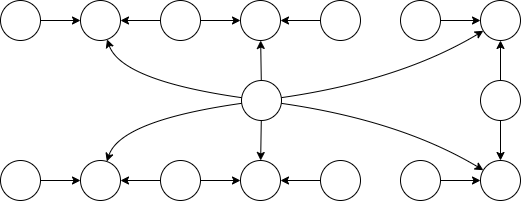}
     }}}}}}}}}}}}}}}}
    \caption{Neighborhood of $c_j$ in $G$ where $C_j$ is the clause $(x_1 \vee x_2 \vee x_3)$.}
    \label{fig:deletion:edition:desfree:npc:reductionto3sat:voisinage}
\end{figure}

Again, removing $(c_j, x_{1j}^1)$ or $(c_j, x_{1j}^3)$ results in two symmetric cases. We can assume without loss of generality that the removed arc is $(c_j, x_{1j}^1)$. In this case, $G''$ contains $Z^f[c_j, x_{1j}^3, x_{1j}^2, x_{1j}^1]$. It is important to note that $G'$ contains the four arcs of the $K_{2, 2}$ considered in the previous paragraph, specifically $(c_j, x_{1j}^3)$. Furthermore, if $(c_j, x_{1j}^1)$ was removed from $E''$ at Line~\ref{algoline:deletion:edition:desfree:npc:irrelevantaddition:7}, there exists a $Z^f[x, y, c_j, x_{1j}^1]$ of type $C_3$ in $G$. Each arc of this $Z^f$ belongs to some $K_{2, 2}$ containing $c_j$, and assuming that $x = x_{2j}^2$ and $y = x_{2j}^1$ (any other case is symmetric), the \textbf{If} instruction confirms that the three arcs $(x_{2j}^2, x_{2j}^1)$, $(c_j, x_{2j}^1)$ and $(x_{2j}^2, x_{1j}^1)$ are in $G'$. As previously stated, since $G'$ contains the arc $(c_j, x_{1j}^3)$, the pattern $Z[x_{2j}^2, x_{2j}^1, c_j, x_{1j}^3]$ is present in $G'$, and the arc $(x_{2j}^2, x_{1j}^3)$ is also present there because $G'$ is a feasible correction. However, the presence of this $Z$ and this arc in $G'$ implies the removal of $(c_j, x_{1j}^3)$ from $E''$ at Line~\ref{algoline:deletion:edition:desfree:npc:irrelevantaddition:7}, which contradicts the presence of the pattern $Z^f[c_j, x_{1j}^3, x_{1j}^2, x_{1j}^1]$ in $G''$.\\
It follows that such a $Z^f$ does not exist and that $G''$ is a feasible correction.
\end{proof}

\paragraph{Number of removed arcs incident to a clause}

\begin{figure}[ht!]
    \centering
    \begin{subfigure}[b]{\textwidth}
        \centering
        \stackinset{l}{0.01\textwidth}{c}{0\textwidth}{x_{ij}^0}{
        \stackinset{l}{0.17\textwidth}{c}{0\textwidth}{x_{ij}^1}{
        \stackinset{c}{-0.156\textwidth}{c}{0\textwidth}{x_{ij}^2}{
        \stackinset{c}{0\textwidth}{c}{0\textwidth}{x_{ij}^3}{
        \stackinset{c}{0.157\textwidth}{c}{0\textwidth}{x_{ij}^4}{
        \stackinset{r}{0.17\textwidth}{c}{0\textwidth}{x_{ij}^5}{
        \stackinset{r}{0.011\textwidth}{c}{0\textwidth}{x_{ij}^6}{
            \includegraphics[width=\textwidth]{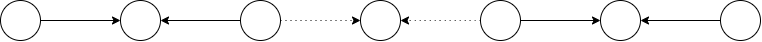}
        }}}}}}}
        \caption{Example of a central modification}
        \label{fig:correction_tronçon_1}
    \end{subfigure}
    \begin{subfigure}[b]{\textwidth}
        \centering
        \stackinset{l}{0.01\textwidth}{c}{0\textwidth}{x_{ij}^0}{
        \stackinset{l}{0.17\textwidth}{c}{0\textwidth}{x_{ij}^1}{
        \stackinset{c}{-0.156\textwidth}{c}{0\textwidth}{x_{ij}^2}{
        \stackinset{c}{0\textwidth}{c}{0\textwidth}{x_{ij}^3}{
        \stackinset{c}{0.157\textwidth}{c}{0\textwidth}{x_{ij}^4}{
        \stackinset{r}{0.17\textwidth}{c}{0\textwidth}{x_{ij}^5}{
        \stackinset{r}{0.011\textwidth}{c}{0\textwidth}{x_{ij}^6}{
            \includegraphics[width=\textwidth]{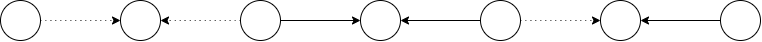}
        }}}}}}}
        \caption{Example of a left-lateral modification. The removal of the arc $(x_{ij}^4, x_{ij}^5)$ is one way to avoid having a $Z^f$.}
        \label{fig:correction_tronçon_2}
    \end{subfigure}
    \begin{subfigure}[b]{\textwidth}
        \centering
        \stackinset{l}{0.01\textwidth}{c}{0\textwidth}{x_{ij}^0}{
        \stackinset{l}{0.17\textwidth}{c}{0\textwidth}{x_{ij}^1}{
        \stackinset{c}{-0.156\textwidth}{c}{0\textwidth}{x_{ij}^2}{
        \stackinset{c}{0\textwidth}{c}{0\textwidth}{x_{ij}^3}{
        \stackinset{c}{0.157\textwidth}{c}{0\textwidth}{x_{ij}^4}{
        \stackinset{r}{0.17\textwidth}{c}{0\textwidth}{x_{ij}^5}{
        \stackinset{r}{0.011\textwidth}{c}{0\textwidth}{x_{ij}^6}{
            \includegraphics[width=\textwidth]{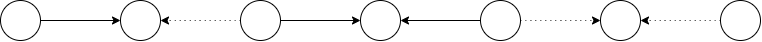}
        }}}}}}}
        \caption{Example of a right-lateral modification. The removal of the arc $(x_{ij}^2, x_{ij}^1)$ is one way to avoid having a $Z^f$.}
        \label{fig:correction_tronçon_3}
    \end{subfigure}
    \captionsetup{justification=centering}
    \caption{Example of a segment modification. Grey dotted lines: removed arcs.}
    \label{fig:correction_tronçon}
\end{figure}

This part considers a feasible correction $H$ of $G$ with respect to \ProblemNameDeletion. Given a clause $C_j$, the degree of $c_j$ in $H$ is denoted $d_{c_j}$. The goal is to prove that if there exists a clause with $d_{c_j} \geq 3$, then the distance between $G$ and $H$ is at least $K + 1$. For a segment of a variable-cycle, three types of segment modification are defined, illustrated in Figure~\ref{fig:correction_tronçon}:
\begin{itemize}
    \item a modification is \emph{central} if the two arcs $(x_{ij}^2, x_{ij}^3)$ and $(x_{ij}^4, x_{ij}^3)$ are removed, 
    \item a modification is \emph{left-lateral} if the two arcs $(x_{ij}^0, x_{ij}^1)$ and $(x_{ij}^2, x_{ij}^1)$ are removed,
    \item a modification is \emph{right-lateral} if the two arcs $(x_{ij}^4, x_{ij}^5)$ and $(x_{ij}^6, x_{ij}^5)$ are removed.
\end{itemize}

\begin{figure}[ht!]
    \centering
     \stackinset{l}{0.015\textwidth}{t}{0.018\textwidth}{\text{\scriptsize $x_{1j}^0$}}{
     \stackinset{l}{0.12\textwidth}{t}{0.018\textwidth}{\text{\scriptsize $x_{1j}^1$}}{
     \stackinset{l}{0.23\textwidth}{t}{0.018\textwidth}{\text{\scriptsize $x_{1j}^2$}}{
     \stackinset{c}{0\textwidth}{t}{0.018\textwidth}{\text{\scriptsize $x_{1j}^3$}}{
     \stackinset{r}{0.23\textwidth}{t}{0.018\textwidth}{\text{\scriptsize $x_{1j}^4$}}{
     \stackinset{r}{0.12\textwidth}{t}{0.018\textwidth}{\text{\scriptsize $x_{3j}^0$}}{
     \stackinset{r}{0.015\textwidth}{t}{0.018\textwidth}{\text{\scriptsize $x_{3j}^1$}}{
     \stackinset{c}{0\textwidth}{c}{0\textwidth}{\text{\scriptsize $c_{k}$}}{
     \stackinset{r}{0.015\textwidth}{c}{0\textwidth}{\text{\scriptsize $x_{3j}^2$}}{
     \stackinset{l}{0.015\textwidth}{b}{0.018\textwidth}{\text{\scriptsize $x_{2j}^4$}}{
     \stackinset{l}{0.12\textwidth}{b}{0.018\textwidth}{\text{\scriptsize $x_{2j}^3$}}{
     \stackinset{l}{0.23\textwidth}{b}{0.018\textwidth}{\text{\scriptsize $x_{2j}^2$}}{
     \stackinset{c}{0\textwidth}{b}{0.018\textwidth}{\text{\scriptsize $x_{2j}^1$}}{
     \stackinset{r}{0.23\textwidth}{b}{0.018\textwidth}{\text{\scriptsize $x_{2j}^0$}}{
     \stackinset{r}{0.12\textwidth}{b}{0.018\textwidth}{\text{\scriptsize $x_{3j}^4$}}{
     \stackinset{r}{0.015\textwidth}{b}{0.018\textwidth}{\text{\scriptsize $x_{3j}^3$}}{
     \includegraphics[width=0.7\textwidth]{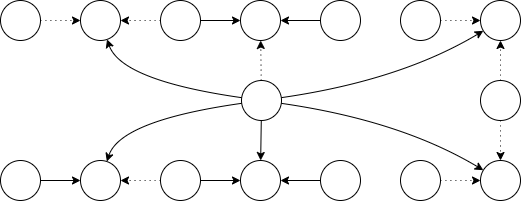}
     }}}}}}}}}}}}}}}}
    \caption{Neighborhood of $c_j$ in $G$ where $C_j$ is the clause $(x_1 \vee x_2 \vee x_3)$. The vertices $x_{1j}^1$, $x_{3j}^1$ and $x_{3j}^3$ are solitary odd vertices.}
    \label{fig:deletion:edition:desfree:npc:reductionto3sat:voisinage:correction}
\end{figure}

It should be noted that if all arcs of a segment are removed, the modification is by definition left-lateral, central, and right-lateral. It can be noted that, if $d_{c_j} \geq 3$, then at least two segments adjacent to $c_j$ possess a left-lateral, central, or right-lateral modification. Indeed, in $H$, there are at least two arcs $a$ and $b$ connecting $c_j$ to two distinct segments, and the four arcs adjacent to arc $a$ or $b$ in these segments must be removed to eliminate a $Z^f$. 
Finally, a vertex $x_{ij}^1$, $x_{ij}^3$ or $x_{ij}^5$ in a segment for which the two incoming arcs are removed (that is, a vertex at the center of a left-lateral, central or right-lateral modification) is called a \emph{solitary odd vertex}. It should be noted that the vertex is not necessarily isolated in $H$ since it can be connected to $c_j$ as shown in Figure~\ref{fig:deletion:edition:desfree:npc:reductionto3sat:voisinage:correction}.

Let $\delta_i$ be the number of solitary odd vertices in the variable-cycle of $x_i$. Lemmas~\ref{lem:deletion:edition:desfree:npc:troncon:unique}, \ref{lem:deletion:edition:desfree:npc:troncon:multiple} and \ref{lem:deletion:edition:desfree:npc:troncon:cycle} establish that at least $2m + \frac{2}{3} \delta_i$ arcs of the variable-cycle from $G$ are removed to obtain $H$.

\begin{figure}[ht!]
    \centering
     \stackinset{l}{0.075\textwidth}{t}{0.062\textwidth}{\text{\scriptsize $x_{i4}^0$}}{
     \stackinset{l}{0.16\textwidth}{t}{0.062\textwidth}{\text{\scriptsize $x_{i4}^1$}}{
     \stackinset{l}{0.25\textwidth}{t}{0.062\textwidth}{\text{\scriptsize $x_{i4}^2$}}{
     \stackinset{c}{0\textwidth}{t}{0.062\textwidth}{\text{\scriptsize $x_{i4}^3$}}{
     \stackinset{r}{0.25\textwidth}{t}{0.062\textwidth}{\text{\scriptsize $x_{i4}^4$}}{
     \stackinset{r}{0.16\textwidth}{t}{0.062\textwidth}{\text{\scriptsize $x_{i4}^5$}}{
     \stackinset{r}{0.075\textwidth}{t}{0.062\textwidth}{\text{\scriptsize $x_{i4}^6$}}{
     \stackinset{c}{0\textwidth}{c}{-0.015\textwidth}{\text{\scriptsize order}}{
     \stackinset{l}{0.075\textwidth}{b}{0.036\textwidth}{\text{\scriptsize $x_{i8}^6$}}{
     \stackinset{l}{0.16\textwidth}{b}{0.036\textwidth}{\text{\scriptsize $x_{i8}^5$}}{
     \stackinset{l}{0.25\textwidth}{b}{0.036\textwidth}{\text{\scriptsize $x_{i8}^4$}}{
     \stackinset{c}{0\textwidth}{b}{0.036\textwidth}{\text{\scriptsize $x_{i8}^3$}}{
     \stackinset{r}{0.25\textwidth}{b}{0.036\textwidth}{\text{\scriptsize $x_{i8}^2$}}{
     \stackinset{r}{0.16\textwidth}{b}{0.036\textwidth}{\text{\scriptsize $x_{i8}^1$}}{
     \stackinset{r}{0.075\textwidth}{b}{0.036\textwidth}{\text{\scriptsize $x_{i8}^0$}}{
     \stackinset{c}{0\textwidth}{t}{0\textwidth}{\text{\scriptsize $P_{x_{i4}^1}$}}{
     \stackinset{l}{0.08\textwidth}{t}{0\textwidth}{\text{\small $P_{x_{i8}^1}$}}{
     \stackinset{r}{0.08\textwidth}{t}{-0.03\textwidth}{\text{\small $P_{x_{i4}^5}$}}{
        \includegraphics[width=0.7\textwidth]{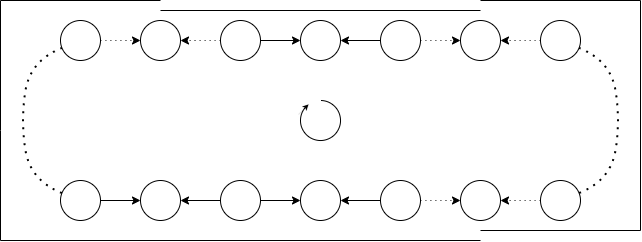}
     }}}}}}}}}}}}}}}}}}
    \caption{Illustration of parts}
    \label{fig:deletion:edition:desfree:npc:reductionto3sat:partie}
\end{figure}

To achieve this, a new partition of the arcs of the variable-cycle of $G$ into a chain called a \emph{part} is introduced. A part $P_u$ is a chain whose two ends are solitary odd vertices of $H$. This chain contains all the arcs and vertices between these two vertices considering the increasing order induced by the vertex numbers. Let $u$ and $v$ be the two ends of a part. This part will be denoted $P_u$. The vertex $v$ is not mentioned in this notation because $u$ alone is sufficient to identify the part between $u$ and $v$. Thus, in the example of Figure~\ref{fig:deletion:edition:desfree:npc:reductionto3sat:partie}:
\begin{itemize}
    \item the part $P_{x_{i4}^1}$ from vertex $x_{i4}^1$ to vertex $x_{i4}^5$ includes the vertices $\{x_{i4}\}^k$ for $k$ ranging from $1$ to $5$, as well as all arcs between these vertices,
    \item the part $P_{x_{i4}^5}$ from vertex $x_{i4}^5$ to vertex $x_{i8}^1$ includes the vertex $x_{i4}^5$, the vertices of the segments associated with clauses $C_l$ for $l \in \llbracket 5; 7\rrbracket$ and the vertex $x_{i8}^1$ as well as all arcs between these vertices,
    \item the part $P_{x_{i8}^1}$ from vertex $x_{i8}^1$ to vertex $x_{i4}^1$ includes the vertices $\{x_{i8}\}^k$ for $k$ ranging from $1$ to $5$, the vertices of the segments associated with clauses $C_l$ for $l \in \llbracket 9; m\rrbracket \cup \llbracket 1; 3\rrbracket$, and the vertex $x_{i4}^1$ as well as all arcs between these vertices.
\end{itemize}

It should be noted that if there is only one solitary odd vertex, there is only one part comprising all the arcs and vertices of the variable-cycle.

Let $k_{u}$ be the number of segments in the variable-cycle from the segment containing $u$ to the segment preceding the one containing $v$ in the numbering order (in this way, if $u = x_{i,j}^k$ and $v = x_{i,j}^l$ with $l \leq k$, then $k_{u} = m$ and if $u = x_{i,j}^k$ and $v = x_{i,j}^l$ with $l > k$, then $k_{u} = 0$)\footnote{$v$ is not mentioned in the notation $k_u$ because $u$ alone is sufficient to identify the part between $u$ and $v$.}. The number of removals in $H$ restricted to the part $P_u$ is denoted by $D_{u}$.

According to the number (in their respective segments) of the vertices at the ends of a part, the following nine sets of parts are defined: $CC$, $CL$, $CR$, $LC$, $LL$, $LR$, $RC$, $RL$, $RR$. Each part belongs to one of these sets depending on its ends. If $u$ is vertex number 3 of a segment, which corresponds to a central correction (resp. 1 or 5), $P_u$ belongs to a set starting with a $C$ (resp. $L$ or $R$). If $v$ is vertex number 3 of a segment (resp. 1 or 5), $P_u$ belongs to a set ending with a $C$ (resp. $L$ or $R$).

\begin{lemma}
\label{lem:deletion:edition:desfree:npc:troncon:unique}
Let $H$ be a feasible correction of $G$. Let $u$ be a solitary odd vertex. Then:
\begin{itemize}
    \item if $P_u \in CL \cup RL \cup RC$, then $D_u \geq 2k_{u}$
    \item if $P_u \in CC \cup LL \cup RR$, then $D_u \geq 2k_{u} + 1$
    \item if $P_u \in LC \cup CR \cup LR$, then $D_u \geq 2k_{u} + 2$
\end{itemize}
\end{lemma}
\begin{proof}
Depending on the set to which $P_u$ belongs :
\begin{itemize}
    \item If $P_u \in CC \cup LL \cup RR$, the outgoing arc from $u$ and the incoming arc to $v$ are removed. Not counting these two arcs, there are $6 \cdot (k_{u} - 1) + 4$ arcs in the part. In order to correct all $Z^f$, at least $\lfloor (6 \cdot (k_{u} - 1) + 4) / 3 \rfloor$ arcs must be removed. Consequently, $D_{u} \geq 2 + 2k_{u} - 1 = 2k_{u} + 1$.
    
    It should be noted that if $u$ and $v$ are on the same segment, then $k_u = m$ and $D_u \geq 2m + 1$.
    
    \item If $P_u \in LC \cup CR$. Not counting the arc from $u$ and the arc to $v$, there are $6 \cdot k_{u}$ arcs in the part. In this case $D_{u} \geq 2k_{u} + 2$.
    
    It should be noted that if $u$ and $v$ are on the same segment, then $k_u = 0$ and $D_u = 2$.
    
    \item If $P_u \in LR$. Not counting the arc from $u$ and the arc to $v$, there are $6 \cdot k_{u} + 2$ arcs in the part. In this case $D_{u} \geq 2k_{u} + 2$.
    
    It should be noted that if $u$ and $v$ are on the same segment, then $k_u = 0$ and $D_u \geq 2$.
    
    \item If $P_u \in CL \cup RC$. Not counting the arc from $u$ and the arc to $v$, there are $6 \cdot (k_{u} - 1) + 2$ arcs in the part. In this case $D_{u} \geq 2k_{u}$.
    
    It should be noted that if $u$ and $v$ are on the same segment, then $k_u = m$ and $D_u \geq 2m$.

    \item If $P_u \in RL$. Not counting the arc from $u$ and the arc to $v$, there are $6 \cdot (k_{u} - 1)$ arcs in the part. In this case $D_{u} \geq 2k_{u}$.
    
    It should be noted that if $u$ and $v$ are on the same segment, then $k_u = m$ and $D_u \geq 2m$.\qedhere
\end{itemize}
\end{proof}

These bounds are now used to calculate a lower bound on the number of removals between two (possibly non-consecutive) solitary odd vertices. Let $D_{ab}$ be the number of removals between $a$ and $b$. It should be noted that $a$ can be equal to $b$, in which case $D_{ab}$ is the number of removals in the variable-cycle.

\begin{lemma}
\label{lem:deletion:edition:desfree:npc:troncon:multiple}
Let $H$ be a feasible correction of $G$. Let $p > 1$ consecutive solitary odd vertices $a = a_1$ and $a_2, \dots, a_{p-1}, b$ be each a vertex number $1$ or $5$ of their respective segment (i.e., for all $i \in \llbracket 1; p-1 \rrbracket$, $P_{a_i} \in LL \cup LR \cup RL \cup RR$). Then $D_{ab} \geq 2 \sum\limits_{i = 1}^{p-1} k_{a_i} + p-1 + (|\{i | P_{a_i} \in LR\}| - |\{i | P_{a_i} \in RL\}|)$.
\end{lemma}
\begin{proof}
This lower bound for $D_{ab}$ follows from Lemma~\ref{lem:deletion:edition:desfree:npc:troncon:unique}:
\begin{align*}
    D_{ab} = \sum\limits_{i = 1}^{p-1} D_{a_i} &\geq \sum\limits_{P_{a_i} \in LR} (2k_{a_i} + 2) + \sum\limits_{P_{a_i} \in RL} 2k_{a_i} + \sum\limits_{P_{a_i} \in RR \cup LL} (2k_{a_i} + 1) \\
    &\geq 2 \sum\limits_{i = 1}^{p-1} k_{a_i} + 2 |\{i | P_{a_i} \in LR\}| + |\{i | P_{a_i} \in RR \cup LL\}|\\
    &\geq 2 \sum\limits_{i = 1}^{p-1} k_{a_i} + p-1 + (|\{i | P_{a_i} \in LR\}| - |\{i | P_{a_i} \in RL\}|)\qedhere
\end{align*}
\end{proof}

\begin{remark}
The difference $|\{i | P_{a_i} \in LR\}| - |\{i | P_{a_i} \in RL\}|$ depends on the numbers of $a$ and $b$ in their respective segments. 
\begin{itemize}
    \item If $a$ and $b$ have the same vertex number in their respective segments, then $|\{i | P_{a_i} \in LR\}| = |\{i | P_{a_i} \in RL\}|$ and $D_{ab} \geq 2 \sum\limits_{i = 1}^{p-1} k_{a_i} + p-1$.
    \item If $a$ is a vertex number $1$ and $b$ is a vertex number $5$ in their respective segments, then $|\{i | P_{a_i} \in LR\}| = |\{i | P_{a_i} \in RL\}| + 1$ and $D_{ab} \geq 2 \sum\limits_{i = 1}^{p-1} k_{a_i} + p$.
    \item If $a$ is a vertex number $5$ and $b$ is a vertex number $1$ in their respective segments, then $|\{i | P_{a_i} \in LR\}| = |\{i | P_{a_i} \in RL\}| - 1$ and $D_{ab} \geq 2 \sum\limits_{i = 1}^{p-1} k_{a_i} + p-2$.
\end{itemize}
\end{remark}

\begin{lemma}
\label{lem:deletion:edition:desfree:npc:troncon:cycle}
Let $H$ be a feasible correction of $G$. Let $\delta_j$ be the number of solitary odd vertices in the variable-cycle of $x_j$. Then at least $2m + \frac{2}{3} \delta_j$ arcs of the variable-cycle from $G$ are removed to obtain $H$.
\end{lemma}
\begin{proof}
We assume that the variable-cycle contains only solitary odd vertices, each being a vertex number $1$ or $5$ of its segment. Let $u$ be one of these solitary odd vertices. According to Lemma~\ref{lem:deletion:edition:desfree:npc:troncon:multiple}, the number of removals in the variable-cycle is $D_{uu} \geq 2 \sum\limits_{i = 1}^{\delta_j} k_{a_i} + \delta_j = 2m + \delta_j \geq 2m + 2/3 \cdot \delta_j$.

We now assume that there exists at least one solitary odd vertex whose vertex number in its segment is $3$. Let $u$ and $v$ be two consecutive vertices of vertex number $3$. If there is only one such vertex, we set $u = v$. Let $u_1, u_2, \dots, u_p$ be the $p$ solitary odd vertices between $u$ and $v$ in the variable-cycle ($u \neq u_1$ and $v \neq u_p$). By hypothesis, these vertices are each a vertex number $1$ or $5$ of their respective segment.

Let $k_{uv} = k_u + \sum_{i = 1}^p k_{u_i}$ be the number of segments in the variable-cycle from the segment containing $u$ to the segment preceding the one containing $v$.

The rest of the proof shows that $D_{uv} \geq 2k_{uv} + 2/3 \cdot (p + 1)$. By summing $D_{uv}$ for each pair of consecutive solitary odd vertices with vertex number $3$, the number of removals in the variable-cycle is at least $2m + 2/3 \cdot \delta_j$ as required by the lemma.

According to Lemmas~\ref{lem:deletion:edition:desfree:npc:troncon:unique} and \ref{lem:deletion:edition:desfree:npc:troncon:multiple}, we have:

\begin{itemize}
    \item If $p = 0$, then $P_u \in CC$ and $D_{uv} = D_{u} \geq 2k_{u} + 1 = 2k_{uv} + 1 \geq 2k_{uv} + 2/3 \cdot (p + 1)$.
    \item If $p = 1$, then $D_{uv} = D_u + D_{u_p} \geq 2k_{u} + 2k_{u_1} + 2 \geq 2k_{uv} + p + 1$, regardless of whether $(P_u, P_{u_p})$ belongs to $(CL, LC)$ or $(CR, RC)$.
    \item If $p > 1$, $D_{uv} = D_u + D_{u_1 u_p} + D_{u_p}$ and we have $D_{u_1 u_p} \geq 2 \sum_{i = 1}^{p-1} k_{u_i} + p-1 + (|\{i | P_{u_i} \in LR\}| - |\{i | P_{u_i} \in RL\}|)$. The value of $D_{uv}$ depends on the vertex number of $u_1$ and $u_p$ in their respective segments.
    
    Four cases are considered:
    \begin{enumerate}
        \item \label{enumeitem:CaseCLLC} $P_u \in CL$ and $P_{u_p} \in LC$. Then $D_u \geq 2k_u$ and $D_{u_p} \geq 2k_{u_p} + 2$.\\
        Since $u_1$ and $u_p$ have the same vertex number in their respective segments, $D_{u_1 u_p} \geq 2 \sum\limits_{i = 1}^{p-1} k_{u_i} + p-1$.\\
        Thus, $D_{uv} \geq 2k_{uv} + p + 1 \geq 2k_{uv} + 2/3 \cdot (p + 1)$ for any value of~$p$.
        \item \label{enumeitem:CaseCRRC} $P_u \in CR$ and $P_{u_p} \in RC$. Then $D_u \geq 2k_u + 2$ and $D_{u_p} \geq 2k_{u_p}$.\\
        Since $u_1$ and $u_p$ have the same vertex number in their respective segments, $D_{u_1 u_p} \geq 2 \sum\limits_{i = 1}^{p-1} k_{u_i} + p-1$.\\
        Thus, $D_{uv} \geq 2k_{uv} + p + 1 \geq 2k_{uv} + 2/3 \cdot (p + 1)$ for any value of~$p$.
        \item \label{enumeitem:CaseCLRC} $P_u \in CL$ and $P_{u_p} \in RC$. Then $D_u \geq 2k_u$ and $D_{u_p} \geq 2k_{u_p}$.\\
        Since $u_1$ is a vertex number $1$ and $u_p$ is a vertex number $5$ in their respective segments, $D_{u_1 u_p} \geq 2 \sum\limits_{i = 1}^{p-1} k_{u_i} + p$.\\
        Thus, $D_{uv} \geq 2k_{uv} + p$. Since $p \geq 2$, it follows that $D_{uv} \geq 2k_{uv} + 2/3 \cdot (p + 1)$.
        \item \label{enumeitem:CaseCRLC} $P_u \in CR$ and $P_{u_p} \in LC$. Then $D_u \geq 2k_u + 2$ and $D_{u_p} \geq 2k_{u_p} + 2$.\\
        Since $u_1$ is a vertex number $5$ and $u_p$ is a vertex number $1$ in their respective segments, $D_{u_1 u_p} \geq 2 \sum\limits_{i = 1}^{p-1} k_{u_i} + p - 2$.\\
        Thus, $D_{uv} \geq 2k_{uv} + p + 2\geq 2k_{uv} + 2/3 \cdot (p + 1)$.\qedhere
    \end{enumerate}
\end{itemize}
\end{proof}
 
\begin{lemma}
\label{lem:deletion:edition:desfree:npc:atleast4deletions:2}
Let $H$ be a feasible correction of $G$. If there exists a clause $C_j$ with $d_{c_j} \geq 3$, then the distance between $H$ and $G$ is at least $K + 1$. 
\end{lemma}
\begin{proof}
Let $m_r$ be the number of clauses $C_j$ for which $d_{c_j} = r$, for $r \in \llbracket 0 ; 6 \rrbracket$. Since the degree of $c_j$ is at most $6$, then $m = \sum_{r = 0}^6 m_r$. Furthermore, let $\delta_i$ be the number of solitary odd vertices in the variable-cycle of $x_i$ and let $\delta = \sum_{i = 1}^n \delta_i$. 
Considering a clause vertex $c_j$ where $d_{c_j} \geq 3$, every neighbor $x_{ij}^p$ of $c_j$ in $H$ is a solitary odd vertex of the variable-cycle of $x_i$. Indeed, at least one arc exists between the vertex $c_j$ and the vertex $x_{i'j}^q$ of another variable-cycle (otherwise $d_{c_j}$ would be less than or equal to 2). Thus $\delta$ is at least $\sum_{r = 3}^6 r \cdot m_r$. 
Let $L$ be the distance between $G$ and $H$. According to Lemma~\ref{lem:deletion:edition:desfree:npc:troncon:cycle}, 
\begin{align*}
L &\geq \sum\limits_{i=1}^n (2m + \frac{2}{3}\delta_i) + \sum\limits_{r=0}^6 (6-r) \cdot m_r\\
&= 2nm + \frac{2}{3}\delta + \sum\limits_{r=0}^6 (6-r) \cdot m_r\\
\intertext{Next, since $K = 2nm + 4m$,}
    L - K &\geq \frac{2}{3} \delta + \sum\limits_{r=0}^6 (6-r) \cdot m_r - 4\sum\limits_{r=0}^6 m_r\\
    &= \frac{2}{3}\delta + 2m_0 + m_1 - m_3 - 2m_4 - 3m_5 - 4m_6\\
    &\geq 2m_0 + m_1 + m_3 + \frac{2}{3}m_4 + \frac{1}{3}m_5
\end{align*}
Consequently, if $L \leq K$, we necessarily have $m_0 = m_1 = m_3 = m_4 = m_5 = 0$. This means that $d_{c_j} \in \{2, 6\}$ for each clause. Since every neighbor of a clause vertex $c_j$ for which $d_{c_j} = 6$ is a solitary odd vertex, in each of the three segments adjacent to $c_j$, at least four arcs are removed in $H$. In any other segment, at least two arcs are removed to correct the $Z^f$ of the segment. Furthermore, for each clause $c_j$ where $d_{c_j} = 2$, four incident arcs to $c_j$ are removed by definition. Thus, $L \geq 2 \cdot (nm - 3m_6) + 12 m_6 + 4m_2 = 2nm + 4 \cdot (m_2 + m_6) + 2 m_6 = K + 2m_6$. If at least one clause has $d_{c_j} \geq 3$, we deduce that $m_6 > 0$ and $L > K$.
\end{proof}

All these results allow for the proof of the following theorem:

\begin{theorem}
\label{the:deletion:desfree:npc}
The decision version of the \ProblemNameDeletion and \ProblemNameEdition problems is $NP$-complete, even in the case of digraphs without $(D, E, S)$.
\end{theorem}

\begin{proof}
Determining whether a digraph is a line-digraph (and thus whether a correction is feasible with respect to \ProblemNameDeletion or \ProblemNameEdition) can be performed in polynomial time. The problem therefore belongs to $NP$.
The described reduction is feasible in polynomial time, so the theorem follows from Lemmas~\ref{lem:deletion:edition:desfree:npc:direct}, \ref{lem:deletion:edition:desfree:npc:backward}, \ref{lem:deletion:edition:desfree:npc:irrelevantaddition} and \ref{lem:deletion:edition:desfree:npc:atleast4deletions:2}.
\end{proof}


\section{Correction of line-digraphs with a bounded number of $Z$}
\label{sec:edition:deletion:fptZ}

The previous sections have demonstrated that the \ProblemNameDeletion and \ProblemNameEdition problems are NP-complete, even if the digraph contains no Deviation, Shortcut, or Eight patterns, that is, when the only forbidden sub-digraphs are $Z^f$. Furthermore, it has been proven that when the digraph contains $Z$ and Deviations but no $Z^f$, Eight, or Shortcut, the problem remains NP-complete. These two results highlight that the complexity of both problems may be due to the potentially arbitrarily large number of $Z$ in the input digraph. This hypothesis is confirmed in this section by demonstrating that both problems are FPT with respect to the number $k$ of $Z$.

It should be noted that we count each $Z$, particularly those $Z$ already included in a $K_{2, 2}$. Consequently, for each $K_{2, 2}$, four $Z$ are counted.

\begin{figure}[ht!]
    \centering
    \begin{subfigure}[b]{0.25\textwidth}
            \includegraphics[width=\textwidth]{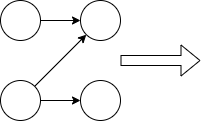}
        \caption{Z[a,b,c,d]~~~~~~~~~~~~~~~~\\~}
        \label{fig:ZFPT1}
    \end{subfigure}
    \hfill
    \begin{subfigure}[b]{0.15\textwidth}
            \includegraphics[width=\textwidth]{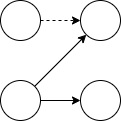}
        \caption{Deletion of $(a,b)$}
        \label{fig:ZFPT2}
    \end{subfigure}
    \hfill
    \begin{subfigure}[b]{0.15\textwidth}
            \includegraphics[width=\textwidth]{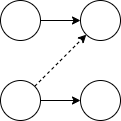}
        \caption{Deletion of $(c,b)$}
        \label{fig:ZFPT3}
    \end{subfigure}
    \hfill
    \begin{subfigure}[b]{0.15\textwidth}
            \includegraphics[width=\textwidth]{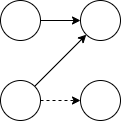}
        \caption{Deletion of $(c,d)$}
        \label{fig:ZFPT4}
    \end{subfigure}
    \hfill
    \begin{subfigure}[b]{0.15\textwidth}
            \includegraphics[width=\textwidth]{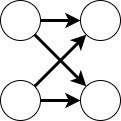}
        \caption{Blocked arcs}
        \label{fig:ZFPT5}
    \end{subfigure}
    \captionsetup{justification=centering}
    \caption{Exploration of the search tree on $Z$}
    \label{fig:ZFPT}
\end{figure}

In the case of a digraph with a bounded number of $Z$, a bounded search tree \cite{Cygan2015} on the $Z$ is constructed. Each node of the tree corresponds to an action on a new $Z$. There are up to four ways to proceed to correct the $Z$ corresponding to the node of the tree, as illustrated in Figure~\ref{fig:ZFPT}, the four cases being groupable into three points:

\begin{itemize}
    \item In the case of the \ProblemNameEdition and \ProblemNameDeletion problems, if the $Z$ is already included in a $K_{2,2}$, the four arcs are blocked. The blocked arcs cannot be removed in the remainder of this branch.
    \item Deleting one of the three arcs, where the deleted arc is then blocked for the remainder of the branch and cannot be re-added.
    \item In the case of the \ProblemNameEdition problem, if the fourth arc necessary to form a $K_{2,2}$ is absent, adding it results in all four arcs being blocked. The blocked arcs cannot be removed in the remainder of this branch.
\end{itemize}

If no correction is possible (that is, if the missing arc is an arc previously deleted and the three arcs of the $Z$ are blocked), the branch is pruned. It should be noted that if, when observing a $Z$ contained in a $K_{2,2}$, all arcs of the $K_{2,2}$ are already blocked, no choice is made for this $Z$ and the algorithm proceeds. Furthermore, deleting an arc of a $Z$ that is already in a $K_{2,2}$ creates a new $Z^f$, which will be considered later in the search tree. Finally, new $Z$ can be created during these operations by adding new arcs, and they can also be the subject of a dedicated node in the tree. The following lemma demonstrates that the number of $Z$ considered in the search tree cannot grow arbitrarily.

\begin{lemma}
    \label{lem:edition:deletion:fptZ:nocombinatorialexplosionofz}
    The addition of arcs during the tree construction process cannot increase the total number of $Z$ beyond $(4k)^4$.
\end{lemma}
\begin{proof}
    Let $G$ be an instance of \ProblemNameEdition and, given a current node of the tree, let $H$ be the digraph obtained after executing all chosen operations from the root to the current node. Let $Z[a, b, c, d]$ be the $Z$ found in $H$ considered at this stage of the algorithm, and assume that adding the arc $(a, d)$ creates a new $Z$, denoted $Z[u, v, w, x]$. The following shows that each of the four vertices of this $Z$ belongs to an existing $Z$ in $H$. 
    
    There are three possibilities: the arc $(a, d)$ coincides with one of the arcs among $\{(u, v)$, $(w, v)$, $(w, x)\}$. In each case, the two vertices $a$ and $d$ already belong to $Z[a, b, c, d]$. 
    \begin{itemize}
        \item If $(a, d) = (u, v)$, then $Z[c, d, w, x]$ is contained in $H$ (see Figure~\ref{fig:nbZ1}).
        \item If $(a, d) = (w, v)$, then $Z[u, d, c, b]$ and $Z[c, b, a, x]$ are contained in $H$ (see Figure~\ref{fig:nbZ2}).
        \item If $(a, d) = (w, x)$, then $Z[u, v, a, b]$ is contained in $H$ (see Figure~\ref{fig:nbZ3}).
    \end{itemize}

\begin{figure}[ht!]
    \centering
    \hfill
    \begin{subfigure}[b]{0.20\textwidth}
            \includegraphics[height=\textwidth]{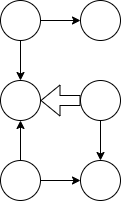}
        \caption{New $Z[a, d, w, x]$}
        \label{fig:nbZ1}
    \end{subfigure}
    \hfill
    \begin{subfigure}[b]{0.20\textwidth}
            \includegraphics[height=\textwidth]{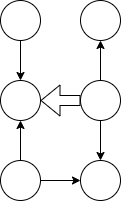}
        \caption{New $Z[u, d, a, x]$}
        \label{fig:nbZ2}
    \end{subfigure}
    \hfill
    \begin{subfigure}[b]{0.20\textwidth}
            \includegraphics[height=\textwidth]{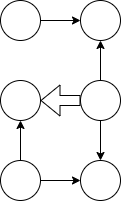}
        \caption{New $Z[u, v, a, d]$}
        \label{fig:nbZ3}
    \end{subfigure}
    \hfill
    \captionsetup{justification=centering}
    \caption{New $Z$ at branches}
    \label{fig:nbZ}
\end{figure}

    By induction on the depth of the tree, each of the four vertices of the $Z$ created during this process belongs to a $Z$ in $G$. Since there are at most $4k$ such vertices, the number of $Z$ cannot exceed $(4k)^4$.
\end{proof}

The depth of the tree is therefore bounded by $(4k)^4$. For each leaf reached (that is, a leaf for which the branch has not been pruned), a correction where each $Z^f$ is deleted is proposed. It remains to delete all Deviations, Shortcuts, and Eights without deleting the blocked arcs. Thus, the following auxiliary problems must be solved:\\

\noindent\emph{Problem: \ProblemNameZlockEd}\\
\emph{Instance}: A $Z^f$-free digraph $G = (V,E)$.\\
\emph{Question}: Does there exist a digraph $G' = (V,E')$ such that all arcs appearing in a $K_{2,2}$ of $G$ belong to $G'$, $G'$ is a line-digraph, and the Hamming distance between $G$ and $G'$ is minimized?\\

\noindent\emph{Problem: \ProblemNameZlockDe}\\
\emph{Instance}: A $Z^f$-free digraph $G = (V,E)$.\\
\emph{Question}: Does there exist a digraph $G' = (V,E')$ such that all arcs appearing in a $K_{2,2}$ of $G$ belong to $G'$, $G'$ is a sub-digraph of $G$, $G'$ is a line-digraph, and the Hamming distance between $G$ and $G'$ is minimized?\\

\begin{lemma}
    \label{lem:edition:deletion:fptZ:deletionprovesedition}
    For any feasible correction $G' = (V,E')$ of an instance $G = (V, E)$ of \ProblemNameZlockEd, the digraph $G'' = (V,E' \cap E)$ is a feasible correction of $G$ for the \ProblemNameZlockDe problem.
\end{lemma}

\begin{proof}
    Deleting an arc cannot create a new Deviation, Shortcut, or Eight pattern. Since $E' \cap E \subset E'$ and $G'$ is $\{D, S, E\}$-free, then $G''$ is as well. If $Z[u, v, w, x]$ is a sub-digraph of $G''$, the three arcs of this $Z$ belong to $E' \cap E$. Since $G$ is without $Z^f$, the fourth arc $(u, x)$ also belongs to $E$. Since each arc appearing in a $K_{2, 2}$ must remain in a feasible correction, $(u, x) \in E'$. Consequently, this $K_{2, 2}$ is contained in $G''$ and $G''$ is a feasible correction for the \ProblemNameZlockDe problem.
\end{proof}

This lemma proves that an optimal correction for the \ProblemNameZlockDe problem is also optimal for the \ProblemNameZlockEd problem: it suffices to solve the deletion version of the problem. As the number of nodes in the tree is FPT with respect to $k$, it remains to prove that \ProblemNameZlockDe is also FPT with respect to $k$.

\subsection{Correction without deleting arcs belonging to a $K_{2,2}$}

At a leaf node of the tree, all $Z$ belong to a $K_{2,2}$ and each arc of such a $Z$ is blocked and cannot be deleted. The following part of this section concerns patterns (Deviation, Shortcut, and Eight) sharing arcs as well as the consequences for corrections of blocked arcs, taking into account properties resulting from the sharing of a common arc between two patterns and the absence of $Z^f$. Two lemmas, whose proofs follow from the definitions, are presented below.

\begin{lemma}
\label{lem:edition:deletion:fptZ:noredcombination}
Let $G = (V, E)$ be an instance of \ProblemNameZlockDe in which all arcs of a pattern are blocked. Then there exists no feasible correction of $G$.
\end{lemma}

\begin{lemma}
\label{lem:edition:deletion:fptZ:isolatedpattern}
Let $G = (V, E)$ be an instance of \ProblemNameZlockDe possessing at least one feasible correction. If $G$ contains a pattern $P$ having no arc in common with another pattern, then for any arc $a$ not blocked by a $Z$ of $P$, there exists a feasible correction of $G$ where $a$ is the only arc of $P$ deleted.
\end{lemma}

Keeping in mind Lemmas~\ref{lem:edition:deletion:fptZ:noredcombination} and \ref{lem:edition:deletion:fptZ:isolatedpattern}, it appears that the only important cases are patterns having common arcs with other patterns. We call a \emph{combination} of two patterns $M_1$ and $M_2$ sharing at least one arc, the minimal covering digraph containing these two patterns and no $Z^f$. Although the number of possible combinations is large, they can be classified into five categories, all of which are described exhaustively in \ref{app:monster_appendix}.

In the remainder of this section, we consider an instance $G$ not satisfying the hypotheses of Lemma~\ref{lem:edition:deletion:fptZ:noredcombination}. The definition of these categories is presented below, before studying how to correct them using a pattern graph representing the relations between them.

\subsubsection{Pattern combinations}
Combinations are grouped into five categories, each associated with a color. Depending on the combination, two types of deductions can occur:
\begin{enumerate}
    \item The combination may contain a $K_{2,2}$. All its arcs are then blocked.\label{item:prop_1}
    \item The combination may contain a $Z$. It is then possible to deduce the presence of an arc in $G$ that does not belong to the two patterns and which completes the $Z$ into a $K_{2, 2}$. This arc, as well as all arcs of the $Z$, is blocked.\label{item:prop_2}
\end{enumerate}

\begin{figure}[ht!]
    \centering
    \captionsetup{justification=centering}
    \hfill
    \begin{subfigure}[b]{\fpeval{5*\widthBlock} pt}
        \centering
        \stackinset{l}{\fpeval{4+0*\widthBlock} pt}{t}{\fpeval{4+0*\widthBlock} pt}{a}{
        \stackinset{r}{\fpeval{4+0*\widthBlock} pt}{t}{\fpeval{2+0*\widthBlock} pt}{b}{
        \stackinset{l}{\fpeval{4+0*\widthBlock} pt}{b}{\fpeval{4+0*\widthBlock} pt}{c}{
            \includegraphics[width=\textwidth]{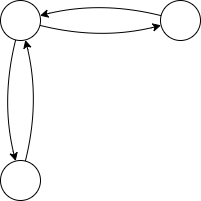}
        }}}
        \caption{}
        \label{fig:red spark dem 1}
    \end{subfigure}
    \hfill
    \begin{subfigure}[b]{\fpeval{5*\widthBlock} pt}
        \centering
        \stackinset{l}{\fpeval{4+0*\widthBlock} pt}{t}{\fpeval{4+0*\widthBlock} pt}{a}{
        \stackinset{r}{\fpeval{4+0*\widthBlock} pt}{t}{\fpeval{2+0*\widthBlock} pt}{b}{
        \stackinset{r}{\fpeval{4+0*\widthBlock} pt}{b}{\fpeval{4+0*\widthBlock} pt}{d}{
            \includegraphics[width=\textwidth]{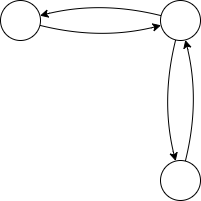}
        }}}
        \caption{}
        \label{fig:red spark dem 2}
    \end{subfigure}
    \hfill
    \begin{subfigure}[b]{\fpeval{5*\widthBlock} pt}
        \centering
        \stackinset{l}{\fpeval{4+0*\widthBlock} pt}{t}{\fpeval{4+0*\widthBlock} pt}{a}{
        \stackinset{r}{\fpeval{4+0*\widthBlock} pt}{t}{\fpeval{2+0*\widthBlock} pt}{b}{
        \stackinset{l}{\fpeval{4+0*\widthBlock} pt}{b}{\fpeval{4+0*\widthBlock} pt}{c}{
        \stackinset{r}{\fpeval{4+0*\widthBlock} pt}{b}{\fpeval{4+0*\widthBlock} pt}{d}{
            \includegraphics[width=\textwidth]{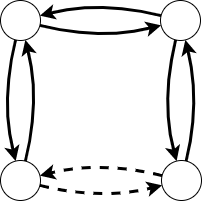}
        }}}}
        \caption{}
        \label{fig:red spark dem 3}
    \end{subfigure}
    \hfill
    \begin{subfigure}[b]{1 pt}
    \end{subfigure}
    \caption{Red Combination. Figure~\ref{fig:red spark dem 3} is the combination of Figures~\ref{fig:red spark dem 1} and \ref{fig:red spark dem 2}. It can be observed first that, since each $Z$ belongs to a $K_{2,2}$, the dashed arc, which does not belong to the two patterns considered, must be present in $G$. Furthermore, all arcs of the patterns belong to a $K_{2,2}$ and are blocked.}
    \label{fig:red spark dem}
\end{figure}

\paragraph{Red Combination}
A combination is said to be red if deductions \ref{item:prop_1} and \ref{item:prop_2} defined above imply that all arcs of one of the two patterns are blocked. Since the hypotheses of Lemma~\ref{lem:edition:deletion:fptZ:noredcombination} are not met, such a combination cannot occur. Figure~\ref{fig:red spark dem} shows a red case where each arc of the combination is blocked.

\begin{figure}[ht!]
    \centering
    \captionsetup{justification=centering}
    \hfill
    \begin{subfigure}[b]{\fpeval{5*\widthBlock} pt}
        \centering
        \stackinset{c}{\fpeval{0*\widthBlock} pt}{t}{\fpeval{4+0*\widthBlock} pt}{a}{
        \stackinset{l}{\fpeval{4+0*\widthBlock} pt}{c}{\fpeval{0*\widthBlock} pt}{b}{
        \stackinset{c}{\fpeval{0*\widthBlock} pt}{c}{\fpeval{0*\widthBlock} pt}{c}{
        \stackinset{l}{\fpeval{4+0*\widthBlock} pt}{b}{\fpeval{4+0*\widthBlock} pt}{e}{
            \includegraphics[width=\textwidth]{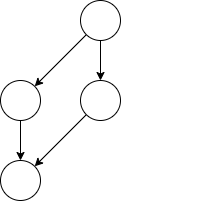}
        }}}}
        \caption{}
        \label{fig:blue spark dem 1}
    \end{subfigure}
    \hfill
    \begin{subfigure}[b]{\fpeval{5*\widthBlock} pt}
        \centering
        \stackinset{c}{\fpeval{0*\widthBlock} pt}{t}{\fpeval{4+0*\widthBlock} pt}{a}{
        \stackinset{c}{\fpeval{0*\widthBlock} pt}{c}{\fpeval{0*\widthBlock} pt}{c}{
        \stackinset{r}{\fpeval{4+0*\widthBlock} pt}{c}{\fpeval{0*\widthBlock} pt}{d}{
        \stackinset{r}{\fpeval{4+0*\widthBlock} pt}{b}{\fpeval{2+0*\widthBlock} pt}{f}{
            \includegraphics[width=\textwidth]{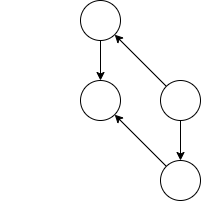}
        }}}}
        \caption{}
        \label{fig:blue spark dem 2}
    \end{subfigure}
    \hfill
    \begin{subfigure}[b]{\fpeval{5*\widthBlock} pt}
        \centering
        \stackinset{c}{\fpeval{0*\widthBlock} pt}{t}{\fpeval{4+0*\widthBlock} pt}{a}{
        \stackinset{l}{\fpeval{4+0*\widthBlock} pt}{c}{\fpeval{0*\widthBlock} pt}{b}{
        \stackinset{c}{\fpeval{0*\widthBlock} pt}{c}{\fpeval{0*\widthBlock} pt}{c}{
        \stackinset{r}{\fpeval{4+0*\widthBlock} pt}{c}{\fpeval{0*\widthBlock} pt}{d}{
        \stackinset{l}{\fpeval{4+0*\widthBlock} pt}{b}{\fpeval{4+0*\widthBlock} pt}{e}{
        \stackinset{r}{\fpeval{4+0*\widthBlock} pt}{b}{\fpeval{2+0*\widthBlock} pt}{f}{
            \includegraphics[width=\textwidth]{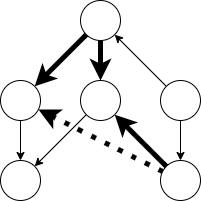}
        }}}}}}
        \caption{}
        \label{fig:blue spark dem 3}
    \end{subfigure}
    \hfill
    \captionsetup{justification=centering}
    \caption{Example of a blue combination. Figure~\ref{fig:blue spark dem 3} is a combination of Figures~\ref{fig:blue spark dem 1} and \ref{fig:blue spark dem 2}. In Figure~\ref{fig:blue spark dem 3}, each blocked arc is drawn with a thin or dashed line.}
    \label{fig:blue spark dem}
\end{figure}

\FloatBarrier
\paragraph{Blue Combination}
A combination is said to be blue if each common arc between the two patterns is blocked. In this way, the two patterns require independent corrections. Since these patterns can belong to other combinations, a blue combination does not mean that there is no constraint on choosing which arcs of the two patterns must be deleted. Figure~\ref{fig:blue spark dem} gives an example of such a combination.

\begin{figure}[ht!]
    \centering
    \captionsetup{justification=centering}
    \hfill
    \begin{subfigure}[b]{\fpeval{5*\widthBlock} pt}
        \centering
        \stackinset{l}{\fpeval{4+0*\widthBlock} pt}{t}{\fpeval{4+0*\widthBlock} pt}{a}{
        \stackinset{r}{\fpeval{4+0*\widthBlock} pt}{t}{\fpeval{2+0*\widthBlock} pt}{b}{
        \stackinset{r}{\fpeval{4+0*\widthBlock} pt}{b}{\fpeval{4+0*\widthBlock} pt}{d}{
            \includegraphics[width=\textwidth]{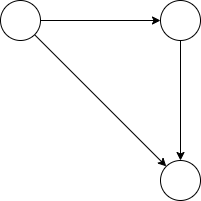}
        }}}
        \caption{}
        \label{fig:green spark dem 1}
    \end{subfigure}
    \hfill
    \begin{subfigure}[b]{\fpeval{5*\widthBlock} pt}
        \centering
        \stackinset{r}{\fpeval{4+0*\widthBlock} pt}{t}{\fpeval{2+0*\widthBlock} pt}{b}{
        \stackinset{l}{\fpeval{4+0*\widthBlock} pt}{b}{\fpeval{4+0*\widthBlock} pt}{c}{
        \stackinset{r}{\fpeval{4+0*\widthBlock} pt}{b}{\fpeval{4+0*\widthBlock} pt}{d}{
            \includegraphics[width=\textwidth]{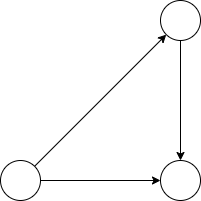}
        }}}
        \caption{}
        \label{fig:green spark dem 2}
    \end{subfigure}
    \hfill
    \begin{subfigure}[b]{\fpeval{5*\widthBlock} pt}
        \centering
        \stackinset{l}{\fpeval{4+0*\widthBlock} pt}{t}{\fpeval{4+0*\widthBlock} pt}{a}{
        \stackinset{r}{\fpeval{4+0*\widthBlock} pt}{t}{\fpeval{2+0*\widthBlock} pt}{b}{
        \stackinset{l}{\fpeval{4+0*\widthBlock} pt}{b}{\fpeval{4+0*\widthBlock} pt}{c}{
        \stackinset{r}{\fpeval{4+0*\widthBlock} pt}{b}{\fpeval{4+0*\widthBlock} pt}{d}{
            \includegraphics[width=\textwidth]{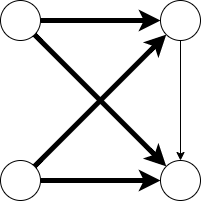}
        }}}}
        \caption{}
        \label{fig:green spark dem 3}
    \end{subfigure}
    \hfill
    \captionsetup{justification=centering}
    \caption{Green Combination. Figure~\ref{fig:green spark dem 3} is the combination of Figures~\ref{fig:green spark dem 1} and \ref{fig:green spark dem 2}.}
    \label{fig:green spark dem}
\end{figure}

\FloatBarrier
\paragraph{Green Combination}
A combination is said to be green if every unblocked arc is located in the intersection of the two patterns. In this way, any correction of one of the two patterns necessarily corrects the other. Figure~\ref{fig:green spark dem} shows a green case.

\begin{figure}[ht!]
    \centering
    \captionsetup{justification=centering}
    \hfill
    \begin{subfigure}[b]{\fpeval{5*\widthBlock} pt}
        \centering
        \stackinset{l}{\fpeval{4+0*\widthBlock} pt}{t}{\fpeval{4+0*\widthBlock} pt}{a}{
        \stackinset{r}{\fpeval{4+0*\widthBlock} pt}{t}{\fpeval{2+0*\widthBlock} pt}{b}{
        \stackinset{r}{\fpeval{4+0*\widthBlock} pt}{b}{\fpeval{4+0*\widthBlock} pt}{c}{
            \includegraphics[width=\textwidth]{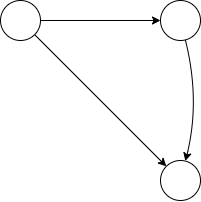}
        }}}
        \caption{}
        \label{fig:black spark dem 1}
    \end{subfigure}
    \hfill
    \begin{subfigure}[b]{\fpeval{5*\widthBlock} pt}
        \centering
        \stackinset{l}{\fpeval{4+0*\widthBlock} pt}{t}{\fpeval{4+0*\widthBlock} pt}{a}{
        \stackinset{r}{\fpeval{4+0*\widthBlock} pt}{t}{\fpeval{2+0*\widthBlock} pt}{b}{
        \stackinset{r}{\fpeval{4+0*\widthBlock} pt}{b}{\fpeval{4+0*\widthBlock} pt}{c}{
            \includegraphics[width=\textwidth]{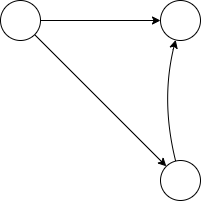}
        }}}
        \caption{}
        \label{fig:black spark dem 2}
    \end{subfigure}
    \hfill
    \begin{subfigure}[b]{\fpeval{5*\widthBlock} pt}
        \centering
        \stackinset{l}{\fpeval{4+0*\widthBlock} pt}{t}{\fpeval{4+0*\widthBlock} pt}{a}{
        \stackinset{r}{\fpeval{4+0*\widthBlock} pt}{t}{\fpeval{2+0*\widthBlock} pt}{b}{
        \stackinset{r}{\fpeval{4+0*\widthBlock} pt}{b}{\fpeval{4+0*\widthBlock} pt}{c}{
            \includegraphics[width=\textwidth]{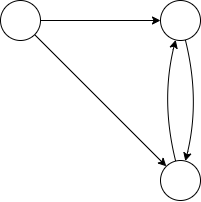}
        }}}
        \caption{}
        \label{fig:black spark dem 3}
    \end{subfigure}
    \hfill
    \captionsetup{justification=centering}
    \caption{Black Combination. Figure~\ref{fig:black spark dem 3} is the combination of Figures~\ref{fig:black spark dem 1} and \ref{fig:black spark dem 2}.}
    \label{fig:black spark dem}
\end{figure}

\FloatBarrier
\paragraph{Black Combination}
A combination is considered black if it contains a Shortcut and is neither green nor blue. Figure~\ref{fig:black spark dem} shows a black case. It should be noted that the Shortcut does not necessarily have to be one of the two patterns involved in the combination, it can be composed of arcs belonging to both patterns. An example is given in Figure~\ref{fig:black_spark_D} where a combination of two Eights contains Shortcuts.

\begin{figure}[ht!]
    \centering
    \captionsetup{justification=centering}
    \hfill
    \begin{subfigure}[b]{\fpeval{5*\widthBlock} pt}
        \centering
        \stackinset{l}{\fpeval{4+0*\widthBlock} pt}{t}{\fpeval{4+0*\widthBlock} pt}{a}{
        \stackinset{l}{\fpeval{4+0*\widthBlock} pt}{b}{\fpeval{4+0*\widthBlock} pt}{c}{
        \stackinset{r}{\fpeval{4+1*\widthBlock} pt}{b}{\fpeval{4+1*\widthBlock} pt}{d}{
            \includegraphics[width=\textwidth]{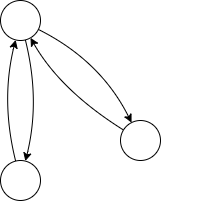}
        }}}
        \caption{}
        \label{fig:white spark dem 1}
    \end{subfigure}
    \hfill
    \begin{subfigure}[b]{\fpeval{5*\widthBlock} pt}
        \centering
        \stackinset{l}{\fpeval{4+0*\widthBlock} pt}{t}{\fpeval{4+0*\widthBlock} pt}{a}{
        \stackinset{r}{\fpeval{4+0*\widthBlock} pt}{t}{\fpeval{2+0*\widthBlock} pt}{b}{
        \stackinset{r}{\fpeval{4+1*\widthBlock} pt}{b}{\fpeval{4+1*\widthBlock} pt}{d}{
            \includegraphics[width=\textwidth]{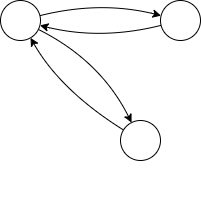}
        }}}
        \caption{}
        \label{fig:white spark dem 2}
    \end{subfigure}
    \hfill
    \begin{subfigure}[b]{\fpeval{5*\widthBlock} pt}
        \centering
        \stackinset{l}{\fpeval{4+0*\widthBlock} pt}{t}{\fpeval{4+0*\widthBlock} pt}{a}{
        \stackinset{r}{\fpeval{4+0*\widthBlock} pt}{t}{\fpeval{2+0*\widthBlock} pt}{b}{
        \stackinset{l}{\fpeval{4+0*\widthBlock} pt}{b}{\fpeval{4+0*\widthBlock} pt}{c}{
        \stackinset{r}{\fpeval{4+1*\widthBlock} pt}{b}{\fpeval{4+1*\widthBlock} pt}{d}{
            \includegraphics[width=\textwidth]{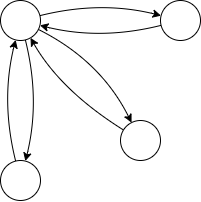}
        }}}}
        \caption{}
        \label{fig:white spark dem 3}
    \end{subfigure}
    \hfill
    \captionsetup{justification=centering}
    \caption{White Combination. Figure~\ref{fig:white spark dem 3} is the combination of Figures~\ref{fig:white spark dem 1} and \ref{fig:white spark dem 2}.}
    \label{fig:white spark dem}
\end{figure}

\FloatBarrier
\paragraph{White Combination}
All other combinations are considered white. Figure~\ref{fig:white spark dem} shows a white case.

\FloatBarrier
\subsubsection{Correction of combinations}
According to \ref{app:monster_appendix}, depending on the two patterns, certain combination colors are not possible. For example, there is no blue combination with two Shortcuts. Table~\ref{tab:intersection} presents the possible combination colors between two patterns. Red combinations are omitted.

\begin{table}[ht!]
    \centering
\begin{NiceTabular}{cccccccc}[hvlines,cell-space-limits=3pt,color-inside]
        & \Block[]{1-2}{S} && \Block[]{1-3}{D} &&& \Block[]{1-2}{E} & \\
        S & \Block[tikz={pattern = north west lines,pattern color=green}]{}{G} & \cellcolor{black} \textcolor{white}{B} & \Block[tikz={pattern = grid, pattern color=blue}]{1-3}{U} &&& \Block[tikz={pattern = grid, pattern color=blue}]{}{U} & \cellcolor{black} \textcolor{white}{B} \\
        D & \Block[fill=gray]{1-2}{} && W & \Block[tikz={pattern = north west lines,pattern color=green}]{}{G} & \Block[tikz={pattern = grid, pattern color=blue}]{}{U} & W & \Block[tikz={pattern = north west lines,pattern color=green}]{}{G} \\
        E & \Block[fill=gray]{1-2}{} && \Block[fill=gray]{1-3}{} &&& W & \cellcolor{black} \textcolor{white}{B}
    \end{NiceTabular}
    \captionsetup{justification=centering}
    \caption{Combination of colors for two patterns\\U: Blue | G: Green | B: Black | W: White}
    \label{tab:intersection}
\end{table}

From all the pattern combinations in the digraph $G$, an undirected pattern graph $G_M = (V_M, E_M)$ is constructed. Each pattern $M$ in $G$ is associated with a vertex $v_M$ in $G_M$, and two vertices $v_{M_1}$ and $v_{M_2}$ are linked by an edge of color $c$ if and only if:
\begin{itemize}
    \item $M_1$ and $M_2$ have common arcs,
    \item the resulting combination has color $c$,
    \item $M_1$ and $M_2$ can be corrected together by a single arc deletion (which excludes blue combinations).
\end{itemize}

\begin{lemma}
\label{lem:edition:deletion:fptZ:blueedges}
Let $C_1, C_2, \dots, C_p$ be the $p$ connected components of $G_M$ and let $G_i$ be a sub-digraph of $G$ containing the union $\cup_{v_M \in C_i} M$. An optimal correction of $G$ consists of correcting each sub-digraph $G_i$ without consideration for the others: given any optimal correction $G_i'$ of $G_i$, let $G'$ be the sub-digraph of $G$ obtained by deleting from $G$ every arc present in $G_i$ but not in $G_i'$, then $G'$ is an optimal correction of $G$.
\end{lemma}

\begin{proof}
Given a digraph $G$, each pattern belongs to a certain sub-digraph $G_i$ and does not appear in $G_i'$. Consequently, $G'$ contains none of the patterns from $G$. Since arc deletion cannot introduce a Shortcut, an Eight, or a Deviation, and since $G$ is free of $Z^f$ and each $K_{2,2}$ is blocked, $G'$ is feasible. Let $m_i'$ be the number of arcs deleted in $G_i'$. An arc deleted in $G'_i$ cannot break a pattern in another $G'_j$, thus, the total number of deletions in $G'$ is $\sum_{i = 1}^p m_i'$.

Let $G''$ be an optimal correction of $G$. For every arc deleted from $G$, it cannot be blocked and must be part of a pattern in $G$. Consequently, this arc belongs to a certain sub-digraph $G_i$. Let $G_i'' = G_i \cap G''$ and let $m_i''$ be the number of arcs deleted in $G_i''$. This sub-digraph is a feasible correction of $G_i$, otherwise a pattern of $G_i$ would appear in $G''$. Since $G_i'$ is an optimal correction of $G_i$, it follows that $m_i'' \geq m_i'$. Finally, since each deletion in $G''$ occurs within a certain sub-digraph $G_i''$, the number of deletions in $G''$ is $\sum_{i = 1}^p m_i'' \geq \sum_{i = 1}^p m_i'$, which shows that $G'$ is also an optimal correction.
\end{proof}

\paragraph{Structure of $G_M$}
The structure of $G_M$ is studied hereafter, in order to deduce how to optimally correct the sub-digraph corresponding to the connected components of $G_M$. The following lemma follows directly from the hypothesis that $G$ possesses no red combination and that, by definition of $G_M$, there are no blue edges.

\begin{lemma}
\label{lem:GM}
    The pattern graph $G_M$ contains only green, black, and white edges.
\end{lemma}

\begin{lemma}
\label{lem:clique_verte}
    Green edges in $G_M$ form disjoint cliques.
\end{lemma}
\begin{proof}
    Given a digraph $G$, let $M_1, M_2,$ and $M_3$ be three patterns such that $G_M$ contains a green path passing successively through $v_{M_1}, v_{M_2},$ and $v_{M_3}$. By the definition of a green combination, any correction of $M_1$ is also a correction of $M_2$, which is also a correction of $M_3$. Consequently, $M_1$ and $M_3$ intersect and form a green combination. 
\end{proof}

\begin{figure}[ht!]
    \centering
    \captionsetup{justification=centering}
    \hfill
    \begin{subfigure}[b]{\fpeval{4*\widthBlock} pt}
        \centering
        \includegraphics[width=\textwidth]{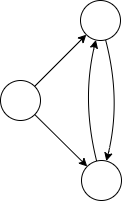}
        \caption{}
        \label{fig:black_spark_A}
    \end{subfigure}
    \hfill
    \begin{subfigure}[b]{\fpeval{4*\widthBlock} pt}
        \centering
        \includegraphics[width=\textwidth]{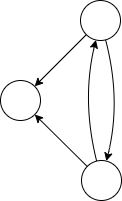}
        \caption{}
        \label{fig:black_spark_B}
    \end{subfigure}
    \hfill
    \begin{subfigure}[b]{\fpeval{4*\widthBlock} pt}
        \centering
        \includegraphics[width=\textwidth]{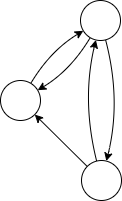}
        \caption{}
        \label{fig:black_spark_C}
    \end{subfigure}
    \hfill
    \begin{subfigure}[b]{\fpeval{4*\widthBlock} pt}
        \centering
        \includegraphics[width=\textwidth]{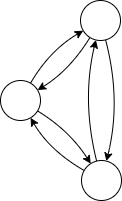}
        \caption{}
        \label{fig:black_spark_D}
    \end{subfigure}
    \hfill
    \captionsetup{justification=centering}
    \caption{Black Combinations}
    \label{fig:black spark 0}
\end{figure}

There are four digraphs $M_1 \cup M_2$ in $G$ corresponding to a black combination containing $M_1$ and $M_2$, as illustrated in Figure~\ref{fig:black spark 0}.

\begin{lemma}
\label{lem:noir_ajout_d_arc}
    If a digraph from Figure~\ref{fig:black spark 0} is an induced sub-digraph of $G$, there can be no outgoing arc from the vertices of the sub-digraphs of Figures~\ref{fig:black_spark_A}, \ref{fig:black_spark_C}, and \ref{fig:black_spark_D}, nor any incoming arcs towards the sub-digraphs of Figures~\ref{fig:black_spark_B}, \ref{fig:black_spark_C}, and \ref{fig:black_spark_D}.
\end{lemma}
\begin{proof}
    Assuming that $G$ contains both Shortcuts $S[u, v, w]$ and $S[u,w,v]$ involved in the combination of Figure~\ref{fig:black_spark_A}, the existence of a vertex $x$ such that $(u, x) \in G$ is examined. In this case, $G$ would contain $Z[v, w, u, x]$ and $Z[w, v, u, x]$. Since each arc of a $Z$ in $G$ is blocked, the combination would be red, contradicting the initial hypothesis. Similar results occur if $(v, x) \in E$ or if $(w, x) \in E$. The proof is similar for the absence of incoming arcs for the combination of Figure~\ref{fig:black_spark_B}, and similar arguments allow proving the lemma for the combinations of Figures~\ref{fig:black_spark_C} and \ref{fig:black_spark_D}.
\end{proof}

\begin{lemma}
\label{lem:arêtes noire blanche}
    In $G_M$, a black edge and a white edge cannot be adjacent.
\end{lemma}
\begin{proof}
Given a digraph $G$, assume there exist three patterns $M_1, M_2,$ and $M_3$ such that there is a black edge $(v_{M_1}, v_{M_2})$ and a white edge $(v_{M_2}, v_{M_3})$ in $G_M$. According to Table~\ref{tab:intersection}, an Eight is the only pattern that can be contained in both black and white combinations. Thus, $M_2$ is an Eight (similarly, $M_1$ is a Shortcut or an Eight, and $M_3$ is an Eight or a Deviation). Black combinations with an Eight correspond to Figures~\ref{fig:black_spark_C} or \ref{fig:black_spark_D}. By Lemma~\ref{lem:noir_ajout_d_arc}, these combinations have neither incoming nor outgoing arcs. Consequently, the connected component of $G$ containing $M_1, M_2,$ and $M_3$ has three vertices and is restricted to the vertices of $M_1 \cup M_2$, which are the vertices of Figures~\ref{fig:black_spark_C} or \ref{fig:black_spark_D} depending on the combination of $M_1$ and $M_2$. Thus, on the one hand, $M_3$ cannot be a Deviation, and on the other hand, if $M_3$ is an Eight, the resulting combination is necessarily black, which constitutes a contradiction.
\end{proof}

\begin{lemma}
\label{lem:arêtes noire blanche 2}
    In $G_M$, there is no path containing successively a black edge, a green edge, and a white edge.
\end{lemma}
\begin{proof}
According to Table~\ref{tab:intersection}, the patterns that can be contained in both black and green combinations are a Shortcut or an Eight. Given a digraph $G$, there are therefore three patterns $M_1, M_2,$ and $M_3$ such that $M_1$ is linked to $M_2$ by a white edge, and $M_2$ is linked to $M_3$ by a green edge.
If $M_3$ is a Shortcut, $M_2$ is necessarily a Shortcut (Table~\ref{tab:intersection}). However, we see in this same table that no Shortcut can appear in a white combination. This is a contradiction.
If $M_3$ is an Eight, its black combination corresponds to either Figures~\ref{fig:black_spark_C} or \ref{fig:black_spark_D}, which, by Lemma~\ref{lem:arêtes noire blanche} is a connected component of $G$ with three vertices. Furthermore, $M_2$ is necessarily a Deviation (Table~\ref{tab:intersection}), which has four vertices. This is a contradiction.
\end{proof}

\begin{lemma}
\label{lem:structure GM}
A connected component of $G_M$ contains only green edges, or black and green edges, or white and green edges. 
\end{lemma}
\begin{proof}
Given a digraph $G$ and by Lemma~\ref{lem:GM}, $G_M$ possesses only green, black, and white edges. By Lemma~\ref{lem:arêtes noire blanche}, if a white edge and a black edge are in the same connected component, there is a green path connecting them. However, by Lemma~\ref{lem:clique_verte}, green edges are organized into cliques in the graph. Thus, there is a green edge connecting the two ends of the green path, which would create a green edge connecting a black edge and a white edge. This is impossible according to Lemma~\ref{lem:arêtes noire blanche 2}. 
\end{proof}

\paragraph{Correction of a $G_M$ component containing only green edges}
\begin{lemma}
\label{lem:correction GM vert}
    The problem of finding a minimal correction for a connected component of $G_M$ containing only green edges is polynomial.
\end{lemma}
\begin{proof}
Given a digraph $G$, we consider a connected component of $G_M$ containing only green edges. By Lemma~\ref{lem:clique_verte}, these edges form a clique in $G_M$. By the definition of a green edge, deleting any unblocked arc of a pattern $M$ in the clique corrects all patterns in the clique. Searching for such an arc can be performed in linear time. 
\end{proof}

\paragraph{Correction of a $G_M$ component containing black edges}
The study now focuses on the connected components of $G_M$ containing black edges (and possibly green edges).

\begin{lemma}
\label{lem:composantes noires}
    Let $\{v_{M_i}, i \in \llbracket 1; p \rrbracket\}$ be a connected component of the subgraph of $G_M$ restricted to black edges. The digraph $\cup_{i = 1}^p M_i$ contains 3 vertices in $G$ and, if $p \geq 3$ or if one of the black edges connects two vertices whose combination of patterns corresponds to the digraphs of Figures~\ref{fig:black_spark_C} or \ref{fig:black_spark_D}, $\cup_{i = 1}^p M_i$ is a connected component of $G$.
\end{lemma}

\begin{proof}
Given a digraph $G$, if $p = 2$, the combination of $M_1$ and $M_2$ corresponds to one of the configurations in Figure~\ref{fig:black spark 0}, which are all of order 3. We consider the case $p \geq 3$. Two patterns among $\{M_i, i \in \llbracket 1; p \rrbracket\}$ linked by a black edge corresponding to the configurations of Figures~\ref{fig:black_spark_C} or \ref{fig:black_spark_D} are examined. Without loss of generality, let $M_1$ and $M_2$ be these patterns. By Lemma~\ref{lem:noir_ajout_d_arc}, $M_1 \cup M_2$ has no incident arc in $G$ and is therefore a connected component of $G$ with 3 vertices. Any other pattern among $M_3, M_4, \dots, M_p$ is contained in this component, otherwise, there could be no common arc with $M_1$ or $M_2$. 
We now assume that each black edge corresponds either to the configuration of Figure~\ref{fig:black_spark_A} or to Figure~\ref{fig:black_spark_B}. Since $p \geq 3$, there are at least two incident black edges. Without loss of generality, let $M_1, M_2,$ and $M_3$ be the patterns involved and assume that $M_1 \cup M_2$ is the digraph of Figure~\ref{fig:black_spark_A}, i.e., there are three vertices $u, v, w$ such that $M_1 = S[u, v, w]$ and $M_2 = S[u, w, v]$. If $M_2 \cup M_3$ is the digraph of Figure~\ref{fig:black_spark_A}, then $M_1 = M_3$, which is a contradiction. Thus, $M_2 \cup M_3$ is the digraph of Figure~\ref{fig:black_spark_B} and $M_3 = S[w, u, v]$. Consequently, there is an arc connecting $w$ to $u$ and $M_1 \cup M_2 \cup M_3$ is the digraph of Figure~\ref{fig:black_spark_C}, implying that $M_1$ and $M_3$ are linked by a black edge corresponding to this configuration, contradicting the initial hypothesis.
\end{proof}

\begin{lemma}
\label{lem:structure GM:vertnoir}
Let $\{v_{M_i}, i \in \llbracket 1; p \rrbracket\}$ be a connected component of the subgraph of $G_M$ containing only black and green edges. Either the component contains two green cliques linked by a black perfect matching (Figure~\ref{fig:green_black_spark_GM}), or the digraph $\cup_{i = 1}^p M_i$ contains 3 vertices in $G$.
\end{lemma}

\begin{proof}
Given a digraph $G$, if the black edges of the connected component of $G_M$ do not form a matching, then there are at least three patterns linked by black edges. By Lemma~\ref{lem:composantes noires}, the union of these patterns is a connected component of $G$ containing 3 vertices and any pattern linked to them is included in this component. For the same reason, this is true if one of the black edges corresponds to the digraphs of Figures~\ref{fig:black_spark_C} or \ref{fig:black_spark_D}.

\begin{figure}[ht!]
    \centering
     \stackinset{l}{0.015\textwidth}{t}{0.085\textwidth}{v_{M_1}}{
     \stackinset{c}{-0.07\textwidth}{t}{0.085\textwidth}{v_{M_3}}{
     \stackinset{c}{0.07\textwidth}{t}{0.085\textwidth}{v_{M_5}}{
     \stackinset{r}{0.015\textwidth}{t}{0.085\textwidth}{v_{M_7}}{
     \stackinset{l}{0.015\textwidth}{b}{0.085\textwidth}{v_{M_2}}{
     \stackinset{c}{-0.07\textwidth}{b}{0.085\textwidth}{v_{M_4}}{
     \stackinset{c}{0.07\textwidth}{b}{0.085\textwidth}{v_{M_6}}{
     \stackinset{r}{0.015\textwidth}{b}{0.085\textwidth}{v_{M_8}}{
        \includegraphics[width=0.5\textwidth]{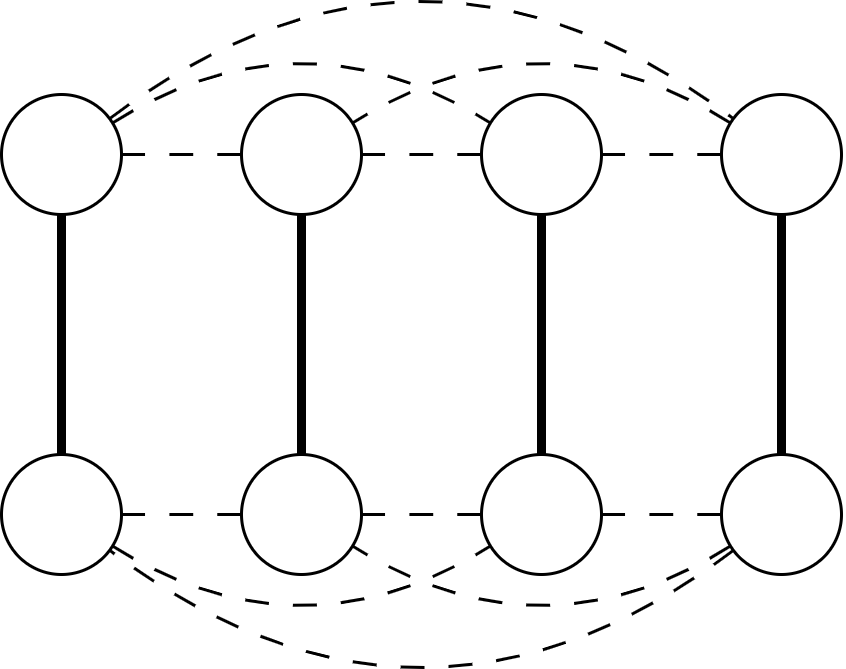}
     }}}}}}}}
     \caption{Example of two green cliques linked by a black perfect matching in $G_M$. Green edges are dashed, black edges are bold.}
    \label{fig:green_black_spark_GM}
\end{figure}

We now assume that the black edges form a matching\\$\{(v_{M_1}, v_{M_2}), (v_{M_3}, v_{M_4}), \dots, (v_{M_{2q-1}}, v_{M_{2q}})\}$ with $2q \leq p$, where each edge corresponds to the digraphs of Figures~\ref{fig:black_spark_A} or \ref{fig:black_spark_B}. Consequently, each pattern $M_i$ with $i \leq 2q$ is a Shortcut. According to Table~\ref{tab:intersection}, any other pattern is also a Shortcut, as this type of pattern is the only one linked to a Shortcut by a green edge. Without loss of generality, let $M_1 = S[u, v, w]$ and $M_2 = S[u, w, v]$ be patterns corresponding to the digraphs of Figure~\ref{fig:black_spark_A}. There is at least one green edge connected to $M_1$ or $M_2$, for example $(M_1, M_\alpha)$.

As, by Lemma~\ref{lem:noir_ajout_d_arc}, there are no outgoing arcs from $M_1 \cup M_2$, there are three possible ways to place $M_\alpha$ as illustrated in Figure~\ref{fig:green black spark try}:
\begin{itemize}
    \item $M_{\alpha} = S[x, v, u]$ (or symmetrically $M_{\alpha} = S[x, w, u]$): in this case, there is a contradiction because $M_1$ and $M_\alpha$ have no common arc.
    \item $M_{\alpha} = S[x, u, v]$ (or symmetrically $M_{\alpha} = S[x, u, w]$): $M_1 \cup M_\alpha$ contains $Z[x, v, u, w]$, so $G$ contains the arc $(x, w)$ and all involved arcs are blocked. Furthermore, $G$ also contains $Z[w, v, x, u]$ and consequently, all arcs of $S[x, u, v]$ are blocked, contradicting the fact that $G$ does not satisfy the conditions of Lemma~\ref{lem:edition:deletion:fptZ:noredcombination}.
    \item $M_{\alpha} = S[x, v, w]$ (or symmetrically $M_{\alpha} = S[x, w, v]$). In this case,
    \begin{itemize}
        \item the arcs $(u, v), (u, w), (x, v)$ and $(x, w)$ form a $K_{2,2}$ and are blocked,
        \item $M_{\alpha}$ is linked by a black edge to $M_\beta = S[x, w, v]$ and belongs to the endpoints of the matching. Thus, $2q = p$ and $\{(v_{M_1}$, $v_{M_2}), (v_{M_3}$, $v_{M_4}), \dots, (v_{M_{2q-1}}, v_{M_{2q}})\}$ is a black perfect matching,
        \item $M_2$ is linked to $M_\beta$ by a green edge, $M_\alpha$ is not linked to $M_2$ and $M_\beta$ is not linked to $M_1$,
        \item $M_1, M_2, M_\alpha$ and $M_\beta$ contain either $(v, w)$ or $(w, v)$. 
    \end{itemize}
\end{itemize}

\begin{figure}[ht!]
    \centering
    \captionsetup{justification=centering}
    \hfill
    \begin{subfigure}[b]{\fpeval{8*\widthBlock} pt}
    \centering
        \stackinset{l}{0.07\textwidth}{t}{0.085\textwidth}{u}{
        \stackinset{l}{0.07\textwidth}{b}{0.085\textwidth}{x}{
        \stackinset{r}{0.075\textwidth}{t}{0.085\textwidth}{v}{
        \stackinset{r}{0.07\textwidth}{b}{0.085\textwidth}{w}{
            \includegraphics[width=\textwidth]{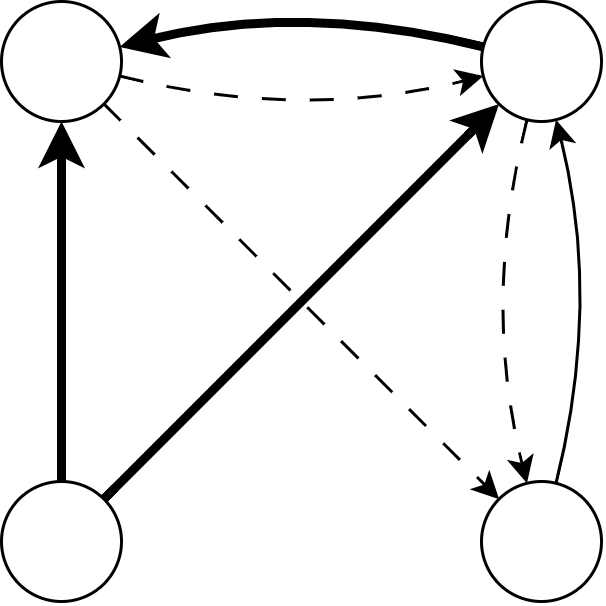}
        }}}}
        \caption{$M_{\alpha} = S[x, v, u]$.\\Bold: $M_{\alpha}$.\\Dashed: $M_{1}$.}
        \label{fig:green_black_spark_try_a}
    \end{subfigure}
    \hfill
    \begin{subfigure}[b]{\fpeval{8*\widthBlock} pt}
    \centering
        \stackinset{l}{0.07\textwidth}{t}{0.085\textwidth}{u}{
        \stackinset{l}{0.07\textwidth}{b}{0.085\textwidth}{x}{
        \stackinset{r}{0.075\textwidth}{t}{0.085\textwidth}{v}{
        \stackinset{r}{0.07\textwidth}{b}{0.085\textwidth}{w}{
            \includegraphics[width=\textwidth]{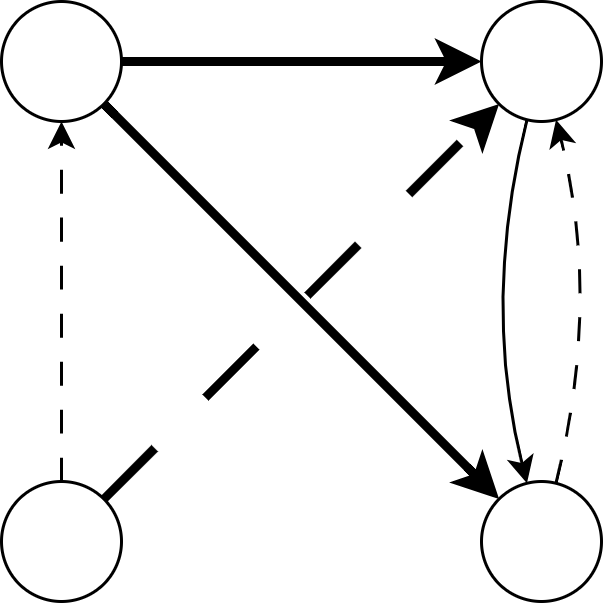}
        }}}}
        \caption{$M_{\alpha} = S[x, u, v]$.\\Bold: $Z[x, v, u, w]$.\\Dashed: $Z[w, v, x, u]$.}
        \label{fig:green_black_spark_try_b}
    \end{subfigure}
    \hfill
    \begin{subfigure}[b]{\fpeval{8*\widthBlock} pt}
    \centering
        \stackinset{l}{0.07\textwidth}{t}{0.085\textwidth}{u}{
        \stackinset{l}{0.07\textwidth}{b}{0.085\textwidth}{x}{
        \stackinset{r}{0.075\textwidth}{t}{0.085\textwidth}{v}{
        \stackinset{r}{0.07\textwidth}{b}{0.085\textwidth}{w}{
            \includegraphics[width=\textwidth]{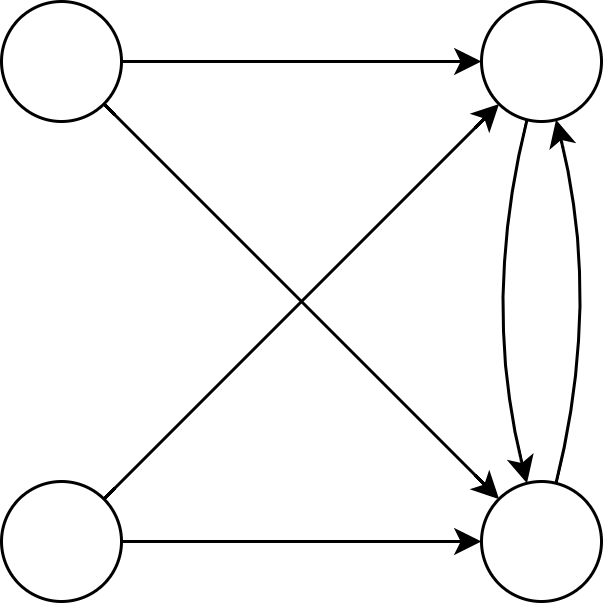}
        }}}}
        \caption{$M_{\alpha} = S[x, v, w]$.\\~\\~}
        \label{fig:green_black_spark_try_c}
    \end{subfigure}
    \hfill
    \captionsetup{justification=centering}
    \caption{The three possible ways to place $M_\alpha$}
    \label{fig:green black spark try}
\end{figure}

Thus, if there is a black-green-black chain of length 3 between two vertices, then these two vertices are directly linked by a green edge.

The rest of the lemma demonstrates that the component contains either two green cliques or a single one. Let $(M_{\gamma - 1}, M_\gamma)$ with $\gamma = 2k$ and $(M_{\lambda - 1}, M_\lambda)$ with $\lambda = 2l$ be two black edges. There is a shortest path, using only green or black edges, linking $M_\lambda$ to $M_\gamma$.
Depending on the number of black edges in this shortest path:

\begin{itemize}
    \item If this path contains at least two black edges. Examining the first two black edges along the path, these are linked by green edges. Since green edges induce cliques, there is a unique green edge because the path is assumed to be the shortest. However, if a path of length 3 starting and ending with a black edge appears, then there is a green path of length 1 between the endpoints. Consequently, the shortest path contains at most one black edge.
    \item If there are no black edges in the shortest path, then $M_\lambda$ is linked to $M_\gamma$ by a green edge, as green edges form cliques.
    \item If the shortest path from $M_\lambda$ to $M_\gamma$ contains a black edge, its length is either 2 (a black edge and a green edge), or 3 (green–black–green).
    
    If its length is 2, the black edge must be either $(M_{\gamma - 1}, M_\gamma)$ or $(M_{\lambda - 1}, M_\lambda)$. In this case, $M_{\lambda}$ is linked to $M_{\gamma - 1}$ by a green edge or $M_{\lambda}$ is linked to $M_{\gamma - 1}$ by a green edge.
    
    The path cannot have a length of 3, otherwise, there would be a path $M_\lambda \dots M_\omega \dots M_{\omega'} \dots M_\gamma$ where $(M_\omega, M_{\omega'})$ is a black edge and $(M_{\omega'}, M_\gamma)$ is a green edge. Thus, $(M_\omega, M_{\gamma - 1})$ is a green edge, and $M_\lambda$ is also linked to $M_{\gamma - 1}$ by a green edge, since $(M_\lambda, M_\omega)$ is also green. This provides a path of length 2 from $M_\lambda$ to $M_\gamma$, contradicting minimality.
\end{itemize}
Thus, each vertex of the component is an endpoint of exactly one black edge and is linked by a green edge to an endpoint vertex of another black edge. The two endpoints of a black edge cannot both be linked to the same vertex by green edges, as green edges form a clique. Two green cliques linked by a black perfect matching are thus obtained.
Figure~\ref{fig:green_black_spark_a} illustrates this result, where the vertices $\{v_{M_1}, v_{M_2}, \dots, v_{M_{2q}}\}$ are partitioned into two green cliques of size $q$. Similarly, if $M_1$ and $M_2$ correspond to the digraphs of Figure~\ref{fig:black_spark_B}, it results in Figure~\ref{fig:green_black_spark_b}.
\end{proof}

\begin{figure}[ht!]
    \centering
    \captionsetup{justification=centering}
    \hfill
    \begin{subfigure}[b]{\fpeval{4*\widthBlock} pt}
        \centering
        \includegraphics[width=\textwidth]{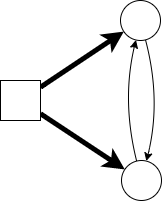}
        \caption{}
        \label{fig:green_black_spark_a}
    \end{subfigure}
    \hfill
    \begin{subfigure}[b]{\fpeval{4*\widthBlock} pt}
        \centering
        \includegraphics[width=\textwidth]{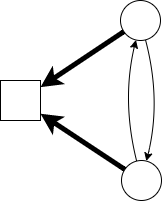}
        \caption{}
        \label{fig:green_black_spark_b}
    \end{subfigure}
    \hfill
    \captionsetup{justification=centering}
    \caption{Green and Black Combinations\\$n \geq 2$}
    \label{fig:green black spark}
\end{figure}

\begin{lemma}
\label{lem:correction GM noir}
    The problem of finding a minimal correction for a connected component of $G_M$ containing at least one black edge is polynomial.
\end{lemma}

\begin{proof}
By Lemma~\ref{lem:structure GM:vertnoir}, the component contains either two green cliques linked by a black perfect matching, or the digraph obtained with the union of the patterns in the component contains 3 vertices in $G$. In the second case, the component has a fixed size and can be corrected in polynomial time. In the first case, let $M_1, M_2, \dots, M_{2p}$ be the patterns of the component. Without loss of generality, the edges of the black matching are $\{(M_{2i-1}, M_{2i})\}$ and the green edges are $\{(M_{2i-1}, M_{2j-1})\}, \{(M_{2i}, M_{2j})\}$ for all $i \neq j \leq p$.

Patterns $M_1$ and $M_4$ have no common arc, so at least 2 deletions are required to correct all patterns. Each pattern belongs to one of the two green cliques. Correcting a pattern corrects all patterns linked to it by a green edge. It is therefore possible to correct the digraph by searching for and correcting one pattern per green clique, for example $M_1$ and $M_2$. This can be done in polynomial time. 
\end{proof}

\begin{figure}[ht!]
    \centering
    \captionsetup{justification=centering}
    ~
    \hspace{20pt}
    ~
    \hfill
    \begin{subfigure}[b]{\fpeval{4*\widthBlock} pt}
        \centering
        \stackinset{l}{\fpeval{-25-6*\widthBlock} pt}{t}{4 pt}{~top~vertex~u \rightarrow}{
        \stackinset{l}{\fpeval{-24-6*\widthBlock} pt}{c}{0 pt}{central~vertices~c_i \rightarrow}{
        \stackinset{l}{\fpeval{-24-6*\widthBlock} pt}{b}{0 pt}{bottom~vertices~l_j \rightarrow}{
            \includegraphics[width=0.25\textwidth]{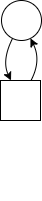}
        }}}
        \caption{ \\$m > 2$\\$n = 0$}
        \label{fig:white_spark_resume_1}
    \end{subfigure}
    \hfill
    \begin{subfigure}[b]{\fpeval{4*\widthBlock} pt}
        \centering
        \includegraphics[width=0.25\textwidth]{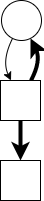}
        \caption{ \\$m > 2$\\$n > 0$}
        \label{fig:white_spark_resume_2}
    \end{subfigure}
    \hfill
    \begin{subfigure}[b]{\fpeval{4*\widthBlock} pt}
        \centering
        \includegraphics[width=0.25\textwidth]{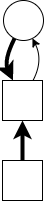}
        \caption{ \\$m > 2$\\$n > 0$}
        \label{fig:white_spark_resume_3}
    \end{subfigure}
    \hfill
    \begin{subfigure}[b]{\fpeval{4*\widthBlock} pt}
        \centering
        \includegraphics[width=0.25\textwidth]{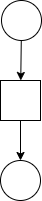}
        \caption{ \\$m > 2$\\$n = 1$}
        \label{fig:white_spark_resume_4}
    \end{subfigure}
    \hfill
    \begin{subfigure}[b]{\fpeval{4*\widthBlock} pt}
        \centering
        \includegraphics[width=0.25\textwidth]{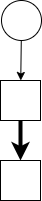}
        \caption{ \\$m > 2$\\$n > 1$}
        \label{fig:white_spark_resume_5}
    \end{subfigure}
    \hfill
    \begin{subfigure}[b]{\fpeval{4*\widthBlock} pt}
        \centering
        \includegraphics[width=0.25\textwidth]{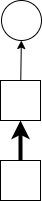}
        \caption{ \\$m > 2$\\$n > 1$}
        \label{fig:white_spark_resume_6}
    \end{subfigure}
    \hfill
    \captionsetup{justification=centering}
    \caption{White Combination Models\\Squares correspond to independent sets of vertices; an arc connected to a square is duplicated for each vertex inside. Bold arcs correspond to blocked arcs.}
    \label{fig:white spark resume}
\end{figure}

\paragraph{Correction of a $G_M$ component containing white edges}
The study now focuses on the connected components of $G_M$ containing white edges (and possibly green edges).
The six digraphs of Figure~\ref{fig:white spark resume} are called \emph{models}.
It will be shown below that
the digraphs corresponding to white combinations are isomorphic to these models. To manipulate them, three types of vertices are used, each model having a \emph{top vertex}, $m$ \emph{central vertices}, and $n$ \emph{bottom vertices} according to the notation in Figure~\ref{fig:white spark resume}. The following notations are used in the subsequent lemmas: $u$ denotes the top vertex of the model, $c_1, c_2, \dots, c_m$ denote the central vertices, and $l_1, l_2, \dots, l_n$ denote the bottom vertices (with $n = 0$ in the case of model~\ref{fig:white_spark_resume_1}).

We will now show that combining a white model with another pattern again results in a white model. This proof involves an exhaustive enumeration of cases, which will be presented here only for one of the models. The other models follow the same line of reasoning and will be presented in the \ref{app:whitecomb}.

\begin{lemma}
\label{lem:arêtes blanche raccourci}
    In $G_M$, a connected component containing a white edge does not contain any Shortcuts.
\end{lemma}
\begin{proof}
According to Table~\ref{tab:intersection}, a Shortcut is either connected to another Shortcut by a green edge or incident to a black edge. Since, according to Lemma~\ref{lem:structure GM}, the connected component contains no black edges, there is no path from a white edge to a Shortcut.
\end{proof}

In Corollary~\ref{corol:arêtes blanche raccourci} and the following lemmas \ref{lem:arêtes blanche forbidden arc} and \ref{lem:GM blanc:auxilliaire}, we assume that we have a connected component $\{v_{M_i}, i \in \llbracket 1; p \rrbracket\}$ of $G_M$ containing a white edge, we denote $G_C = \cup_{i = 1}^p M_i$, and a subset $W$ of vertices of the component such that $G_W = \cup_{v_{M_i} \in W} M_i$ is isomorphic to one of the six models shown in Figure~\ref{fig:white spark resume}, and a pattern $M$ such that $v_M$ is adjacent to at least one vertex in $W$. We want to show that adding $v_M$ to $W$ also yields a white model.

\begin{corollary}
\label{corol:arêtes blanche raccourci}
    $G_C$ does not contain the following arcs:
    \begin{itemize}
        \item $(c_i, c_j)$
        \item $(u, l_i)$ if $G_W$ is the model~\ref{fig:white_spark_resume_2}, \ref{fig:white_spark_resume_3}, \ref{fig:white_spark_resume_4} or \ref{fig:white_spark_resume_5}
        \item $(l_i, u)$ if $G_W$ is the model~\ref{fig:white_spark_resume_2}, \ref{fig:white_spark_resume_3} or \ref{fig:white_spark_resume_6}
        \item $(l_i, l_j)$ if $G_W$ is the model~\ref{fig:white_spark_resume_2}, \ref{fig:white_spark_resume_3}, \ref{fig:white_spark_resume_5} or \ref{fig:white_spark_resume_6}
    \end{itemize}
\end{corollary}
\begin{proof}
    This is a direct consequence of Lemma~\ref{lem:arêtes blanche raccourci}.
\end{proof}

\begin{lemma}
\label{lem:arêtes blanche forbidden arc}
    Depending on the model to which $G_W$ corresponds :
    \begin{itemize}
        \item If $G_W$ is the model~\ref{fig:white_spark_resume_2} or \ref{fig:white_spark_resume_5}, $G_C$ has no arc $(v, c_i)$ for any $v \neq u$.
        \item If $G_W$ is the model~\ref{fig:white_spark_resume_3} or \ref{fig:white_spark_resume_6}, $G_C$ has no arc $(c_i, v)$ for any $v \neq u$.
    \end{itemize}
\end{lemma}

\begin{proof}
    In the first case, $G_C$ contains $Z[v, c_i, u, c_j]$ for all $j \neq i$. By definition of $G$, $(u, c_i)$ and $(u, c_j)$ are blocked. Furthermore, in both models~\ref{fig:white_spark_resume_2} and \ref{fig:white_spark_resume_5}, $(c_i, l_1)$ and $(c_j, l_1)$ are blocked. Thus $G_C$ contains the blocked Deviation $D[u, c_i, c_j, l_1]$, which contradicts Lemma~\ref{lem:edition:deletion:fptZ:noredcombination}. The second case is symmetric.
\end{proof}

We will use Corollary~\ref{corol:arêtes blanche raccourci} and Lemmas~\ref{lem:arêtes blanche raccourci}, \ref{lem:arêtes blanche forbidden arc} and \ref{lem:GM} (no blue or red edges) to efficiently enumerate all possible cases of adding a pattern $M$ to $G_W$. Finally, we will use the fact that $G$ contains no $Z^f$ and that all $K_{2,2}$ in $G$ are blocked to deduce, where applicable, the set of blocked arcs in $G_W \cup M$ and the arcs to be added to complete a $Z$ in $K_{2,2}$.

\begin{figure}[ht!]
    \centering
    \captionsetup{justification=centering}
    \hfill
    \begin{subfigure}[b]{\fpeval{9*\widthBlock} pt}
        \centering
        \includegraphics[width=\textwidth]{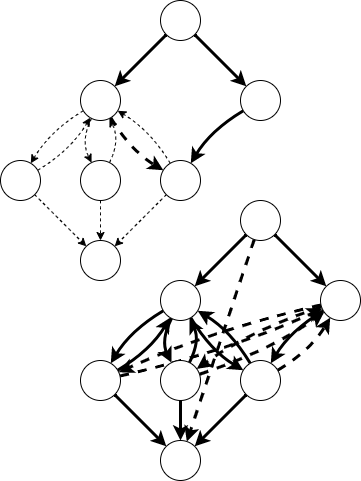}
        \caption{Contains a blocked pattern}
        \label{fig:white spark annexe B 1 0 a}
    \end{subfigure}
    \hfill
    \begin{subfigure}[b]{\fpeval{9*\widthBlock} pt}
        \centering
        \includegraphics[width=\textwidth]{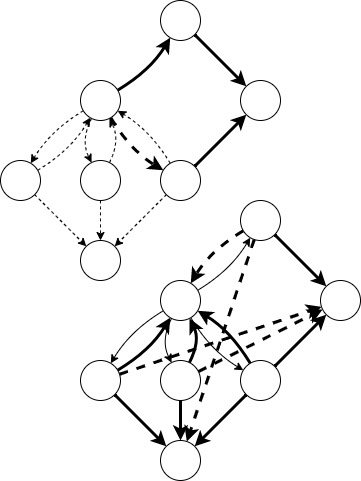}
        \caption{Corresponds to model~\ref{fig:white_spark_resume_2}}
        \label{fig:white spark annexe B 1 0 b}
    \end{subfigure}
    \hfill
    \captionsetup{justification=centering}
    \caption{Cases where $M$ and $G_W$ have one common unblocked arc in the case where $G_W$ corresponds to model~\ref{fig:white_spark_resume_2} in the proof of Lemma~\ref{lem:GM blanc:auxilliaire}. The upper graphs represent $G_W$ (dotted) and $M$ (bold). The lower graphs draw the arcs that must be added (dotted) and blocked (bold) in order to put every $Z$ into a blocked $K_{2, 2}$.}
    \label{fig:white spark B 2}
\end{figure}

\begin{figure}[ht!]
    \centering
    \captionsetup{justification=centering}
    \hfill
    \begin{subfigure}[b]{\fpeval{5*\widthBlock} pt}
        \centering
        \includegraphics[width=\textwidth]{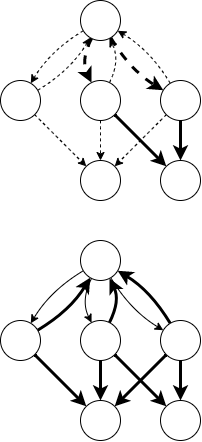}
        \caption{Corresponds to model~\ref{fig:white_spark_resume_2}}
        \label{fig:white spark annexe B 2 0 a}
    \end{subfigure}
    \hfill
    \begin{subfigure}[b]{\fpeval{7*\widthBlock} pt}
        \centering
        \includegraphics[width=\textwidth]{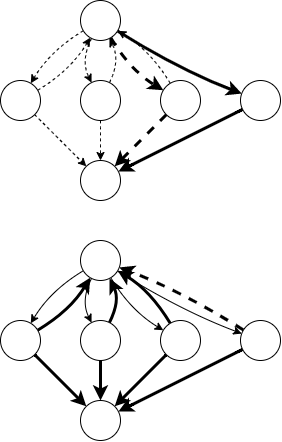}
        \caption{Corresponds to model~\ref{fig:white_spark_resume_2}}
        \label{fig:white spark annexe B 2 0 b}
    \end{subfigure}
    \hfill
    \begin{subfigure}[b]{\fpeval{7*\widthBlock} pt}
        \centering
        \includegraphics[width=\textwidth]{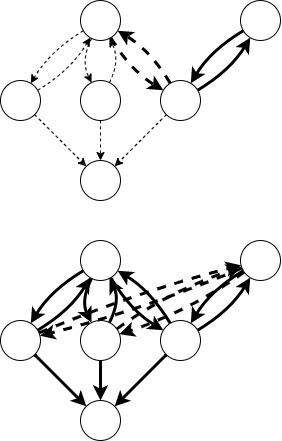}
        \caption{Contains a blocked pattern}
        \label{fig:white spark annexe B 2 0 c}
    \end{subfigure}
    \hfill
    \begin{subfigure}[b]{\fpeval{7*\widthBlock} pt}
        \centering
        \includegraphics[width=\textwidth]{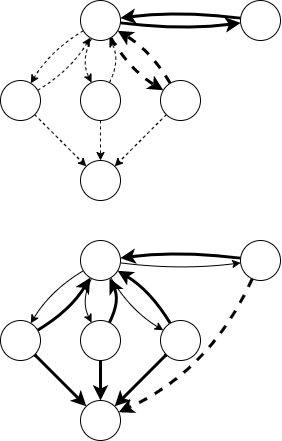}
        \caption{Corresponds to model~\ref{fig:white_spark_resume_2}}
        \label{fig:white spark annexe B 2 0 d}
    \end{subfigure}
    \hfill
    \captionsetup{justification=centering}
    \caption{Cases where $M$ and $G_W$ have two common arcs (at least one unblocked arc) in the case where $G_W$ corresponds to model~\ref{fig:white_spark_resume_2} in the proof of Lemma~\ref{lem:GM blanc:auxilliaire}. The upper graphs represent $G_W$ (dotted) and $M$ (bold). The lower graphs draw the arcs that must be added (dotted) and blocked (bold) in order to put every $Z$ into a blocked $K_{2, 2}$.}
    \label{fig:white spark B 3}
\end{figure}

\begin{lemma}
\label{lem:GM blanc:auxilliaire}
There exists a subset $W' \supset W \cup \{v_M\}$ of $\{v_{M_i}, i \in \llbracket 1; p \rrbracket\}$ such that $\cup_{v_{M_i} \in W'} M_i$ is isomorphic to one of the six models presented in Figure~\ref{fig:white spark resume}.
\end{lemma}
\begin{proof}
    We give the proof when $G_W$ is the model~\ref{fig:white_spark_resume_2} which consists of exhaustively enumerating all the possible cases not eliminated by previous lemmas. In this case either there exists $W'$ such that $G_W \cup M$ is included in a graph $\cup_{v_{M_i} \in W'} M_i$ corresponding to model~\ref{fig:white_spark_resume_2} or we observe a contradiction namely a fully blocked pattern. The proof is similar for the other models and the enumerations can be found in \ref{app:whitecomb}.
    
    Note that, as $G_M$ has no blue edge, $M \cap G_W$ must contain at least one unblocked arc. As a consequence, the arc $(u, c_i)$ must be in $M$ for some $i$. 
    
    \begin{itemize}
        \item If $M$ has exactly one common arc with $G_W$, $M$ cannot be an Eight (as $(u, c_i) \in M$ implies that $(c_i, u) \in M$). Then $M$ is necessarily a Deviation containing exactly one arc $(u, c_i)$ for some $i$. As shown in Figure~\ref{fig:white spark B 2}, we either obtain that $G$ contains blocked patterns or that $G_W \cup M$ is included in a graph corresponding to model~\ref{fig:white_spark_resume_2}. 
        \item If $M$ has exactly two common arcs with $G_W$ and $M$ is an Eight, these two arcs must be $(u, c_i)$ and $(c_i, u)$ for some $i$. As shown in Figures~\ref{fig:white spark annexe B 2 0 c} and \ref{fig:white spark annexe B 2 0 d}, we either obtain that $G$ contains blocked patterns or that $G_W \cup M$ is included in a graph corresponding to model~\ref{fig:white_spark_resume_2}. 
        \item If $M$ has exactly two common arcs with $G_W$ and $M$ is a Deviation, these two arcs are either $(u, c_i)$ and $(u, c_j)$ for some $i \neq j$, as shown in Figures~\ref{fig:white spark annexe B 2 0 a} ; or $(u, c_i)$ and $(c_i, l_j)$ for some $i$ and $j$, as shown in \ref{fig:white spark annexe B 2 0 b}. In two cases, we obtain that $G_W \cup M$ is included in a graph corresponding to model~\ref{fig:white_spark_resume_2}. 
        \item If $M$ has exactly three common arcs with $G_W$ then $M$ is an Eight and these arcs are necessarily $(u, c_i), (c_i, u)$ and $(c_i, l_j)$ for some $i$ and $j$. However, this implies that $G_W \cup M$ contains the arc $(l_j, c_i)$ which contradicts Lemma~\ref{lem:arêtes blanche forbidden arc}.
        \item If $M$ has four common arcs, then $M \subset G_W$ and the result is trivial. \qedhere
    \end{itemize}
\end{proof}

\begin{lemma}
\label{lem:GM blanc}
    Let $\{v_{M_i}, i \in \llbracket 1; p \rrbracket\}$ be a connected component of the subgraph of $G_M$ containing at least one white edge. The digraph $\cup_{i = 1}^p M_i$ is isomorphic to one of the six models presented in Figure~\ref{fig:white spark resume}.
\end{lemma}

\begin{proof}
Using Lemma~\ref{lem:GM blanc:auxilliaire}, we can prove this property by induction, starting with $W$ containing both endpoints of a white edge of the component and adding neighbor patterns to $W$ one by one. 
\end{proof}

\begin{lemma}
\label{lem:correction GM blanc}
    The problem of finding a minimal correction for a connected component of $G_M$ containing at least one white edge is polynomial.
\end{lemma}

\begin{proof}
Given a digraph $G$, by Lemma~\ref{lem:GM blanc}, the union of patterns in the component is isomorphic to one of the six models presented in Figure~\ref{fig:white spark resume}. 
    
Let $G'$ be a feasible correction of the model, at least $m - 1$ arcs are deleted. Indeed, otherwise, there would exist two central vertices $c_i$ and $c_j$ such that no arc incident to $c_i$ or $c_j$ is deleted in $G'$. However, in the case of model~\ref{fig:white_spark_resume_1}, \ref{fig:white_spark_resume_2}, or \ref{fig:white_spark_resume_3}, $G'$ would contain $E[u, c_i, c_j]$, in the case of model~\ref{fig:white_spark_resume_4} or \ref{fig:white_spark_resume_5}, $G'$ would contain $D[u, c_i, c_j, l_1]$, and in the case of model~\ref{fig:white_spark_resume_6}, $G'$ would contain $D[l_1, c_i, c_j, u]$.
    
Assuming that the model is \ref{fig:white_spark_resume_1}, \ref{fig:white_spark_resume_2}, \ref{fig:white_spark_resume_4}, or \ref{fig:white_spark_resume_5} (respectively \ref{fig:white_spark_resume_3} or \ref{fig:white_spark_resume_6}), there exists a feasible correction with $m - 1$ deletions consisting of deleting each arc $(u, c_i)$ (respectively $(c_i, u)$) for $i \in \llbracket 1 ; m - 1 \rrbracket$. This correction is then optimal and can be constructed in polynomial time by detecting the model to which the component corresponds and identifying the top, central, and bottom vertices.
\end{proof}

\begin{lemma}
\label{lem:complexite}
    \ProblemNameZlockDe is polynomial.
\end{lemma}

\begin{proof}
The verification of the hypotheses of Lemma~\ref{lem:edition:deletion:fptZ:noredcombination} can be done in polynomial time. In the case where a feasible solution exists, the minimum number of deletions required is determined in polynomial time according to Lemmas~\ref{lem:edition:deletion:fptZ:blueedges}, \ref{lem:correction GM vert}, \ref{lem:correction GM noir}, and \ref{lem:correction GM blanc}.
\end{proof}

All these results allow proving the following theorem:

\begin{theorem}
    \label{thm:edition:deletion:fptZ}
    \ProblemNameDeletion and \ProblemNameEdition are FPT with respect to $k$ (the number of $Z$).
\end{theorem}
\begin{proof}
By Lemma~\ref{lem:edition:deletion:fptZ:nocombinatorialexplosionofz}, the search tree has a depth of at most $(4k)^4$ and the number of children for each node is at most 4. Thus, the number of nodes in the tree is at most $4^{(4k)^4}$. According to Lemma~\ref{lem:edition:deletion:fptZ:deletionprovesedition}, for each branch of the search tree, it is possible to solve \ProblemNameZlockDe to find an optimal solution (for the current branch). By Lemma~\ref{lem:complexite}, this is achieved in polynomial time. The problem is therefore FPT with respect to $k$.
\end{proof}


\section{conclusion}

In this paper, we have investigated the computational complexity of three graph modification problems (completion, deletion, and editing) aimed at transforming an arbitrary digraph into a line-digraph. Beyond establishing the complexity classes of these problems, our results provide insights into the structural reasons underlying their computational difficulty.

Our findings reveal that the computational hardness of these problems is not distributed across the various forbidden sub-digraphs, but is instead concentrated within a single structural component: the $Z$ pattern. Our results indicate that the computational difficulty of deletion and editing does not primarily arise from the presence of other forbidden configurations, such as $D$, $E$, or $S$ patterns. Rather, it is the potential presence of an arbitrarily large number of $Z$ sub-digraphs that accounts for the hardness of these problems. This observation is further supported by our fixed-parameter tractability results, which show that both deletion and editing are FPT when parameterized by the number of $Z$ patterns.

This behavior highlights a significant distinction between directed and undirected settings. In the case of undirected line-graphs, complexity often arises from a complex interplay between a set of forbidden induced subgraphs. In contrast, we have shown that in the directed setting, the algorithmic challenge is much more localized, allowing for efficient computation once the $Z$ patterns are managed.

Looking forward, several directions for future research emerge from this work. First, a natural question is whether the parameterization by the number of $Z$ patterns can be improved, either through the design of more efficient FPT algorithms or by identifying alternative structural parameters that capture the same source of complexity. Second, given the $NP$-completeness of the general cases, there is significant interest in developing approximation algorithms or heuristic approaches capable of handling large-scale practical instances of these modification problems.


\bibliographystyle{acm}
\bibliography{references}

\begin{thebibliography}{10}

\bibitem{Barth2025correcting}
{\sc Barth, D., Watel, D., and Weisser, M.-A.}
\newblock Correcting a graph into a linegraph minimizing hamming distance edition is np-complete and fpt by treewidth.
\newblock {\em Journal of Graph Algorithms and Applications 29}, 1 (2025), 63--90.

\bibitem{Beineke1968derived}
{\sc Beineke, L.~W.}
\newblock Derived graphs and digraphs.
\newblock {\em Beitr{\"a}ge zur graphentheorie\/} (1968), 17--33.

\bibitem{Cai1996}
{\sc Cai, L.}
\newblock Fixed-parameter tractability of graph modification problems for hereditary properties.
\newblock {\em Information Processing Letters 58}, 4 (1996), 171--176.

\bibitem{Crespelle2020surveyparameterizedalgorithmscomplexity}
{\sc Crespelle, C., Drange, P.~G., Fomin, F.~V., and Golovach, P.~A.}
\newblock A survey of parameterized algorithms and the complexity of edge modification, 2020.

\bibitem{Cygan2015}
{\sc Cygan, M., Fomin, F.~V., Kowalik, {\L}., Lokshtanov, D., Marx, D., Pilipczuk, M., Pilipczuk, M., Saurabh, S., and Cygan, M.}
\newblock {\em Parameterized algorithms}, vol.~5.
\newblock Springer, 2015.

\bibitem{Dalfo2017note}
{\sc Dalf{\'o}, C., and Fiol, M.~A.}
\newblock A note on the order of iterated line digraphs.
\newblock {\em Journal of Graph Theory 85}, 2 (2017), 395--399.

\bibitem{Ehounou2020minimizing}
{\sc Ehounou, W., Barth, D., De~Moissac, A., Watel, D., and Weisser, M.-A.}
\newblock Minimizing the hamming distance between a graph and a line-graph to discover the topology of an electrical network.
\newblock {\em Journal of Graph Algorithms and Applications 24}, 3 (2020), 133--153.

\bibitem{Guo2007}
{\sc Guo, J., and Niedermeier, R.}
\newblock Invitation to data reduction and problem kernelization.
\newblock {\em ACM SIGACT News 38}, 1 (2007), 31--45.

\bibitem{Heuchenne1964}
{\sc Heuchenne, O.}
\newblock Sur une certaine correspondance entre graphes.
\newblock {\em Bulletin de la Société Royale des Sciences de Liège 63\/} (1994), 743 -- 753.

\bibitem{IndependentSet}
{\sc Murphy, O.~J.}
\newblock Computing independent sets in graphs with large girth.
\newblock {\em Discrete Applied Mathematics 35}, 2 (1992), 167--170.

\end{thebibliography}


\appendix

\section{}
\label{app:monster_appendix}

The following figures show minimal line-digraphs containing the combination of two patterns, and consisting only of valid $Z$. In each figure, the upper part depicts the two patterns, where we use dashed lines for one and bold arcs for the other. The lower part illustrates the blocked arcs in bold, after incorporating the arcs that must exist in $G$ to avoid $Z^f$. These arcs are represented by bold dashed lines.

The line-digraphs obtained in this way are divided into 5 categories, each represented by a color.
\begin{itemize}
    \item \textbf{Red} : No correction is possible (all arcs of a pattern are blocked within a $K_{2,2}$).
    \item \textbf{Blue} : No simultaneous correction is possible (the patterns have no unblocked common arcs).
    \item \textbf{Green} : Only a simultaneous correction is possible (the non-common arcs are blocked).
    \item \textbf{Black} : Neither red, blue, nor green, and it contains a Shortcut.
    \item \textbf{White} : None of the four previous cases.
\end{itemize}

 \begin{figure}[ht!]
     \centering
     \stackinset{l}{\fpeval{6+4*\widthBlock} pt}{c}{\fpeval{2+4*\widthBlock} pt}{D^{1}}{
     \stackinset{l}{6 pt}{c}{2 pt}{D^{2}}{
     \stackinset{l}{\fpeval{5+8*\widthBlock} pt}{c}{2 pt}{D^{2\prime}}{
     \stackinset{l}{\fpeval{6+4*\widthBlock} pt}{c}{\fpeval{3-4*\widthBlock} pt}{D^{3}}{
     \stackinset{l}{\fpeval{5+12*\widthBlock} pt}{c}{2 pt}{S^{1}}{
     \stackinset{l}{\fpeval{5+16*\widthBlock} pt}{c}{\fpeval{2+4*\widthBlock} pt}{S^{2}}{
     \stackinset{l}{\fpeval{5+20*\widthBlock} pt}{c}{2 pt}{S^{3}}{
     \stackinset{l}{\fpeval{5+8*\widthBlock} pt}{c}{\fpeval{3-4*\widthBlock} pt}{E^{2}}{
     \stackinset{l}{\fpeval{4+14*\widthBlock} pt}{c}{\fpeval{3-4*\widthBlock} pt}{E^{1}}{
     \stackinset{l}{\fpeval{3+20*\widthBlock} pt}{c}{\fpeval{3-4*\widthBlock} pt}{E^{2\prime}}{
     \stackinset{l}{\fpeval{6+1*\widthBlock} pt}{c}{\fpeval{7+2*\widthBlock} pt}{D^{S}}{
     \stackinset{l}{\fpeval{7*\widthBlock} pt}{c}{\fpeval{7+2*\widthBlock} pt}{D^{S\prime}}{
     \stackinset{l}{\fpeval{6+1*\widthBlock} pt}{c}{\fpeval{-2*\widthBlock} pt}{D^{E}}{
     \stackinset{l}{\fpeval{7*\widthBlock} pt}{c}{\fpeval{-2*\widthBlock} pt}{D^{E\prime}}{
     \stackinset{l}{\fpeval{6+13*\widthBlock} pt}{c}{\fpeval{7+2*\widthBlock} pt}{S^{S}}{
     \stackinset{l}{\fpeval{19*\widthBlock} pt}{c}{\fpeval{7+2*\widthBlock} pt}{S^{E}}{
     \stackinset{l}{\fpeval{16*\widthBlock} pt}{c}{\fpeval{5-1*\widthBlock} pt}{S^{C}}{
     \stackinset{l}{\fpeval{3+11*\widthBlock} pt}{c}{\fpeval{-2.5*\widthBlock} pt}{E^{B}}{
     \stackinset{l}{\fpeval{2+17*\widthBlock} pt}{c}{\fpeval{-2.5*\widthBlock} pt}{E^{C\prime}}{
     \stackinset{l}{\fpeval{3+11*\widthBlock} pt}{b}{\fpeval{0*\widthBlock} pt}{E^{C}}{
     \stackinset{l}{\fpeval{2+17*\widthBlock} pt}{b}{\fpeval{-0.4*\widthBlock} pt}{E^{B\prime}}{
     \includegraphics[width=\fpeval{22*\widthBlock} pt]{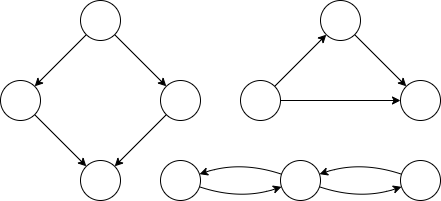}
     }}}}}}}}}}}}}}}}}}}}}
     \caption{Notation}
     \label{fig:notationetendu}
 \end{figure}

In the combinations below, the elements shared by the two patterns are labeled as shown in Figure~\ref{fig:notationetendu}. For example, in the case of a combination between a Deviation and a Shortcut, $D^{S}\cap S^{C}$ \& $D^{3} \cap S^{2}$ means that the arc $D^{S}$ of the Deviation is merged with the arc $S^{C}$ of the Shortcut, and that the vertex $D^{3}$ of the Deviation is merged with the vertex $S^{2}$ of the Shortcut.

\FloatBarrier
\subsection{Combination of two Deviations}

\begin{figure}[ht!]
    \centering
    \captionsetup{justification=centering}
    \hfill
    \begin{subfigure}[b]{\fpeval{5*\widthBlockmotif} pt}
        \centering
        \includegraphics[width=\textwidth]{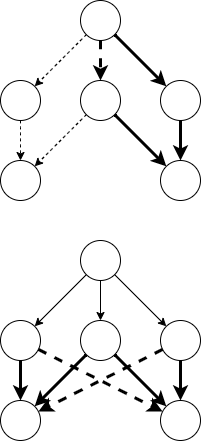}
        \caption{White combination\\$D^{S}\cap D^{S}$}
        \label{fig:D+D_1_0_a}
    \end{subfigure}
    \hfill
    \begin{subfigure}[b]{\fpeval{5*\widthBlockmotif} pt}
        \centering
        \includegraphics[width=\textwidth]{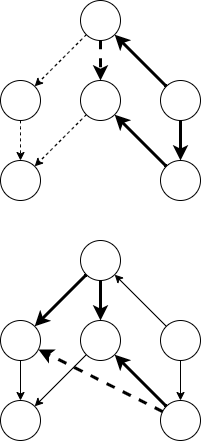}
        \caption{Blue combination\\$D^{S}\cap D^{E}$}
        \label{fig:D+D_1_0_b}
    \end{subfigure}
    \hfill
    \begin{subfigure}[b]{\fpeval{5*\widthBlockmotif} pt}
        \centering
        \includegraphics[width=\textwidth]{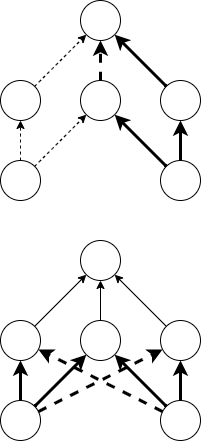}
        \caption{White combination\\$D^{E}\cap D^{E}$}
        \label{fig:D+D_1_0_d}
    \end{subfigure}
    \hfill
    \captionsetup{justification=centering}
    \caption{Combination of two patterns that share a common arc}
    \label{fig:D+D 1 0}
\end{figure}

\begin{figure}[ht!]
    \centering
    \captionsetup{justification=centering}
    \hfill
    \begin{subfigure}[b]{\fpeval{5*\widthBlockmotif} pt}
        \centering
        \includegraphics[width=\textwidth]{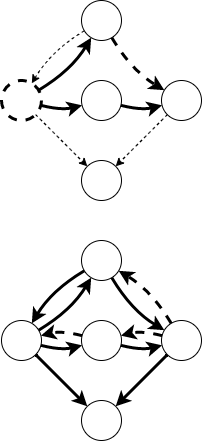}
        \caption{Red combination\\$D^{S}\cap D^{E}$ \& $D^{2\prime} \cap D^{1}$}
        \label{fig:D+D_1_1_a}
    \end{subfigure}
    \hfill
    \begin{subfigure}[b]{\fpeval{5*\widthBlockmotif} pt}
        \centering
        \includegraphics[width=\textwidth]{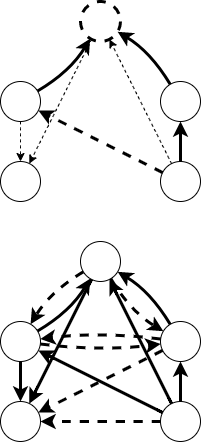}
        \caption{Red combination\\$D^{S}\cap D^{S}$ \& $D^{2\prime} \cap D^{3}$}
        \label{fig:D+D_1_1_b}
    \end{subfigure}
    \hfill
    \begin{subfigure}[b]{\fpeval{5*\widthBlockmotif} pt}
        \centering
        \includegraphics[width=\textwidth]{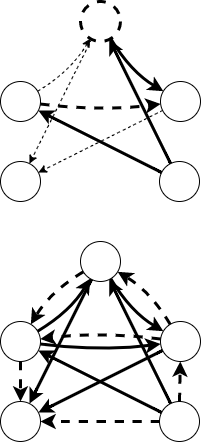}
        \caption{Red combination\\$D^{S}\cap D^{E}$ \& $D^{2\prime} \cap D^{2\prime}$}
        \label{fig:D+D_1_1_c}
    \end{subfigure}
    \hfill
    \begin{subfigure}[b]{\fpeval{5*\widthBlockmotif} pt}
        \centering
        \includegraphics[width=\textwidth]{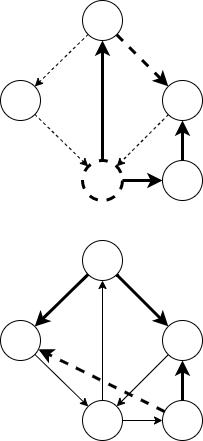}
        \caption{Blue combination\\$D^{S}\cap D^{E}$ \& $D^{3} \cap D^{1}$}
        \label{fig:D+D_1_1_e}
    \end{subfigure}
    \hfill
    \begin{subfigure}[b]{\fpeval{5*\widthBlockmotif} pt}
        \centering
        \includegraphics[width=\textwidth]{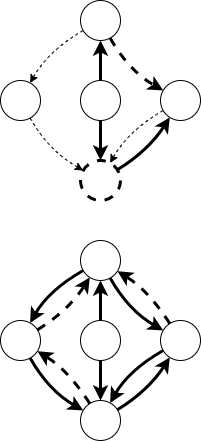}
        \caption{Red combination\\$D^{S}\cap D^{E}$ \& $D^{3} \cap D^{2\prime}$}
        \label{fig:D+D_1_1_f}
    \end{subfigure}
    \hfill
    \begin{subfigure}[b]{\fpeval{5*\widthBlockmotif} pt}
        \centering
        \includegraphics[width=\textwidth]{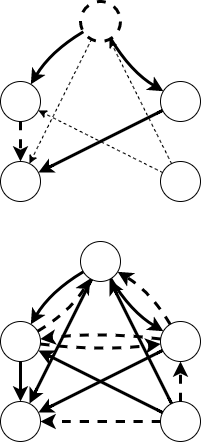}
        \caption{Red combination\\$D^{E}\cap D^{E}$ \& $D^{2\prime} \cap D^{1}$}
        \label{fig:D+D_1_1_h}
    \end{subfigure}
    \hfill
    \captionsetup{justification=centering}
    \caption{Combination of two patterns that share a common arc and a common vertex}
    \label{fig:D+D 1 1}
\end{figure}

\begin{figure}[ht!]
    \centering
    \captionsetup{justification=centering}
    \hfill
    \begin{subfigure}[b]{\fpeval{5*\widthBlockmotif} pt}
        \centering
        \includegraphics[width=\textwidth]{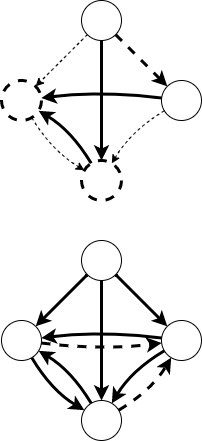}
        \caption{Red combination\\$D^{S}\cap D^{S}$ \& $D^{2} \cap D^{3}$ \& $D^{3}\cap D^{2}$}
        \label{fig:D+D_1_2_a}
    \end{subfigure}
    \hfill
    \begin{subfigure}[b]{\fpeval{5*\widthBlockmotif} pt}
        \centering
        \includegraphics[width=\textwidth]{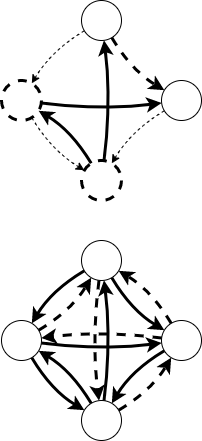}
        \caption{Red combination\\$D^{S}\cap D^{E}$ \& $D^{2} \cap D^{2}$ \& $D^{3}\cap D^{1}$}
        \label{fig:D+D_1_2_b}
    \end{subfigure}
    \hfill
    \begin{subfigure}[b]{\fpeval{5*\widthBlockmotif} pt}
        \centering
        \includegraphics[width=\textwidth]{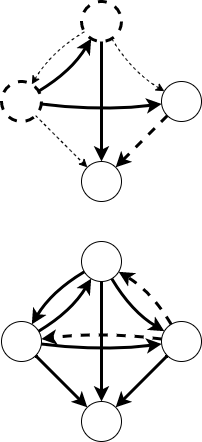}
        \caption{Red combination\\$D^{E}\cap D^{E}$ \& $D^{1} \cap D^{2}$ \& $D^{2}\cap D^{1}$}
        \label{fig:D+D_1_2_d}
    \end{subfigure}
    \hfill
    \captionsetup{justification=centering}
    \caption{Combination of two patterns that share a common arc and two common vertices}
    \label{fig:D+D 1 2}
\end{figure}

\begin{figure}[ht!]
    \centering
    \captionsetup{justification=centering}
    \hfill
    \begin{subfigure}[b]{\fpeval{5*\widthBlockmotif} pt}
        \centering
        \includegraphics[width=\textwidth]{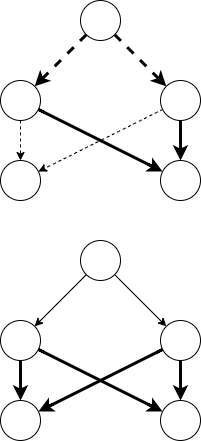}
        \caption{Green combination\\$D^{S}\cap D^{S}$ \& $D^{S\prime} \cap D^{S\prime}$}
        \label{fig:D+D_2_0_a}
    \end{subfigure}
    \hfill
    \begin{subfigure}[b]{\fpeval{5*\widthBlockmotif} pt}
        \centering
        \includegraphics[width=\textwidth]{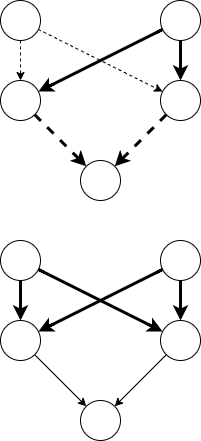}
        \caption{Green combination\\$D^{E}\cap D^{E}$ \& $D^{E\prime} \cap D^{E\prime}$}
        \label{fig:D+D_2_0_b}
    \end{subfigure}
    \hfill
    \begin{subfigure}[b]{\fpeval{5*\widthBlockmotif} pt}
        \centering
        \includegraphics[width=\textwidth]{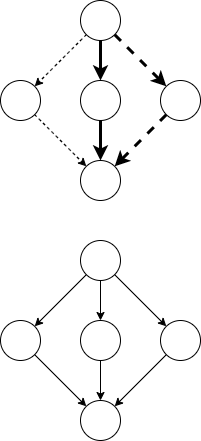}
        \caption{White combination\\$D^{S}\cap D^{S}$ \& $D^{E} \cap D^{E}$}
        \label{fig:D+D_2_0_c}
    \end{subfigure}
    \hfill
    \begin{subfigure}[b]{\fpeval{5*\widthBlockmotif} pt}
        \centering
        \includegraphics[width=\textwidth]{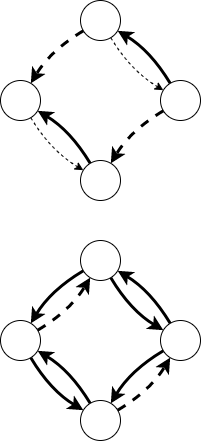}
        \caption{Red combination\\$D^{S}\cap D^{E}$ \& $D^{E} \cap D^{S}$}
        \label{fig:D+D_2_0_d}
    \end{subfigure}
    \hfill
    \captionsetup{justification=centering}
    \caption{Combination of two patterns with two shared arcs}
    \label{fig:D+D 2 0}
\end{figure}


\FloatBarrier
\subsection{Combination of a Deviation and an Eight}

\begin{figure}[ht!]
    \centering
    \captionsetup{justification=centering}
    \hfill
    \begin{subfigure}[b]{\fpeval{5*\widthBlockmotif} pt}
        \centering
        \includegraphics[width=\textwidth]{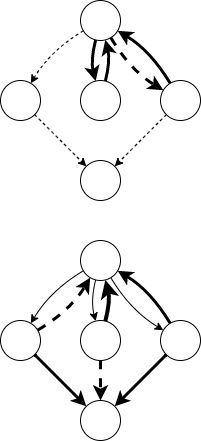}
        \caption{White combination\\$D^{S}\cap E^{B}$}
        \label{fig:D+H_1_0_a}
    \end{subfigure}
    \hfill
    \begin{subfigure}[b]{\fpeval{5*\widthBlockmotif} pt}
        \centering
        \includegraphics[width=\textwidth]{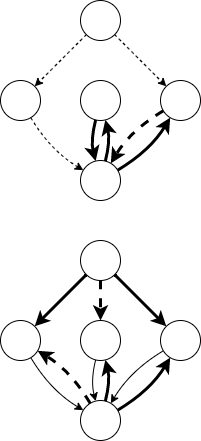}
        \caption{White combination\\$D^{E}\cap E^{C}$}
        \label{fig:D+H_1_0_b}
    \end{subfigure}
    \hfill
    \begin{subfigure}[b]{\fpeval{5*\widthBlockmotif} pt}
        \centering
        \includegraphics[width=\textwidth]{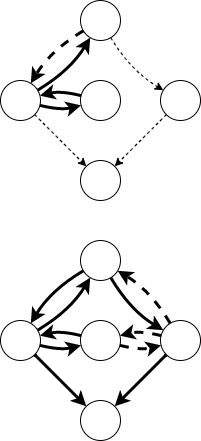}
        \caption{Red combination\\$D^{S}\cap E^{C}$}
        \label{fig:D+H_1_0_c}
    \end{subfigure}
    \hfill
    \begin{subfigure}[b]{\fpeval{5*\widthBlockmotif} pt}
        \centering
        \includegraphics[width=\textwidth]{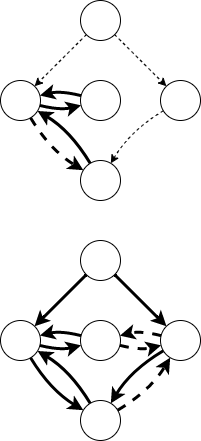}
        \caption{Red combination\\$D^{E}\cap E^{B}$}
        \label{fig:D+H_1_0_d}
    \end{subfigure}
    \hfill
    \captionsetup{justification=centering}
    \caption{Combination of two patterns that share a common arc}
    \label{fig:D+H 1 0}
\end{figure}

\begin{figure}[ht!]
    \centering
    \captionsetup{justification=centering}
    \hfill
    \begin{subfigure}[b]{\fpeval{5*\widthBlockmotif} pt}
        \centering
        \includegraphics[width=\textwidth]{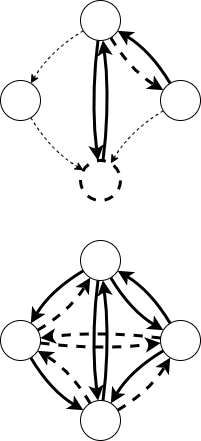}
        \caption{Red combination\\$D^{S}\cap E^{B}$ \& $D^{3} \cap E^{2\prime}$}
        \label{fig:D+H_1_1_a}
    \end{subfigure}
    \hfill
    \begin{subfigure}[b]{\fpeval{5*\widthBlockmotif} pt}
        \centering
        \includegraphics[width=\textwidth]{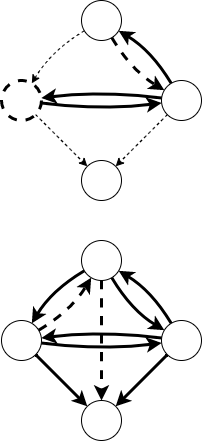}
        \caption{Red combination\\$D^{S}\cap E^{C}$ \& $D^{2} \cap E^{2\prime}$}
        \label{fig:D+H_1_1_b}
    \end{subfigure}
    \hfill
    \begin{subfigure}[b]{\fpeval{5*\widthBlockmotif} pt}
        \centering
        \includegraphics[width=\textwidth]{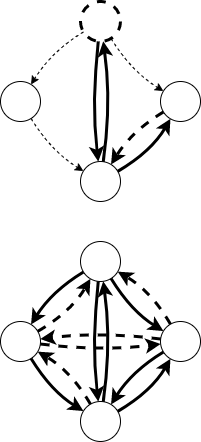}
        \caption{Red combination\\$D^{E}\cap E^{C}$ \& $D^{1} \cap E^{2\prime}$}
        \label{fig:D+H_1_1_c}
    \end{subfigure}
    \hfill
    \begin{subfigure}[b]{\fpeval{5*\widthBlockmotif} pt}
        \centering
        \includegraphics[width=\textwidth]{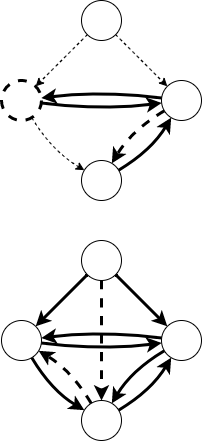}
        \caption{Red combination\\$D^{E}\cap E^{B}$ \& $D^{2} \cap E^{2\prime}$}
        \label{fig:D+H_1_1_d}
    \end{subfigure}
    \hfill
    \captionsetup{justification=centering}
    \caption{Combination of two patterns that share a common arc and a common vertex}
    \label{fig:D+H 1 2}
\end{figure}

\begin{figure}[ht!]
    \centering
    \captionsetup{justification=centering}
    \hfill
    \begin{subfigure}[b]{\fpeval{5*\widthBlockmotif} pt}
        \centering
        \includegraphics[width=\textwidth]{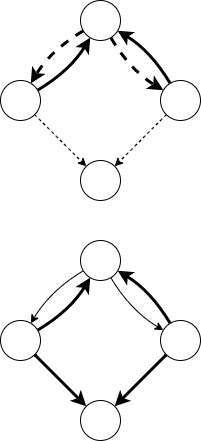}
        \caption{Green combination\\$D^{S}\cap E^{B}$ \& $D^{S\prime} \cap E^{B\prime}$}
        \label{fig:D+H_2_0_a}
    \end{subfigure}
    \hfill
    \begin{subfigure}[b]{\fpeval{5*\widthBlockmotif} pt}
        \centering
        \includegraphics[width=\textwidth]{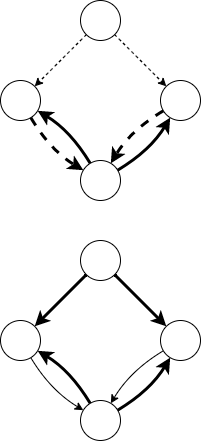}
        \caption{Green combination\\$D^{E}\cap E^{C}$ \& $D^{E\prime} \cap E^{C\prime}$}
        \label{fig:D+H_2_0_b}
    \end{subfigure}
    \hfill
    \begin{subfigure}[b]{\fpeval{5*\widthBlockmotif} pt}
        \centering
        \includegraphics[width=\textwidth]{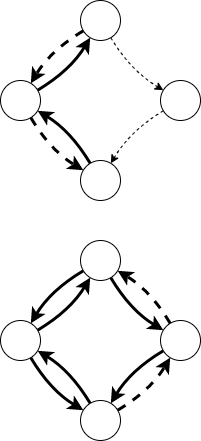}
        \caption{Red combination\\$D^{S}\cap E^{C}$ \& $D^{E} \cap E^{B\prime}$}
        \label{fig:D+H_2_0_c}
    \end{subfigure}
    \hfill
    \captionsetup{justification=centering}
    \caption{Combination of two patterns with two shared arcs}
    \label{fig:D+H 2 0}
\end{figure}


\FloatBarrier
\subsection{Combination of a Deviation and a Shortcut}

\begin{figure}[ht!]
    \centering
    \captionsetup{justification=centering}
    \hfill
    \begin{subfigure}[b]{\fpeval{5*\widthBlockmotif} pt}
        \centering
        \includegraphics[width=\textwidth]{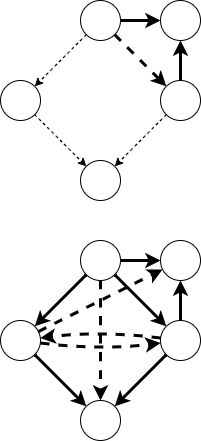}
        \caption{Red combination\\$D^{S}\cap S^{S}$}
        \label{fig:D+R_1_0_a}
    \end{subfigure}
    \hfill
    \begin{subfigure}[b]{\fpeval{5*\widthBlockmotif} pt}
        \centering
        \includegraphics[width=\textwidth]{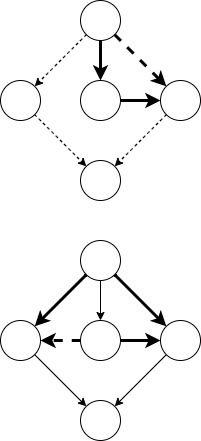}
        \caption{Blue combination\\$D^{S}\cap S^{C}$}
        \label{fig:D+R_1_0_b}
    \end{subfigure}
    \hfill
    \begin{subfigure}[b]{\fpeval{5*\widthBlockmotif} pt}
        \centering
        \includegraphics[width=\textwidth]{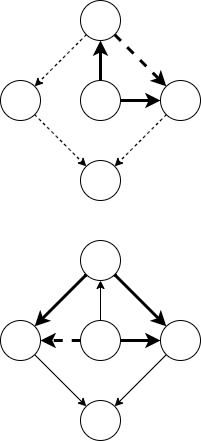}
        \caption{Blue combination\\$D^{S}\cap S^{E}$}
        \label{fig:D+R_1_0_c}
    \end{subfigure}
    \hfill
    \begin{subfigure}[b]{\fpeval{5*\widthBlockmotif} pt}
        \centering
        \includegraphics[width=\textwidth]{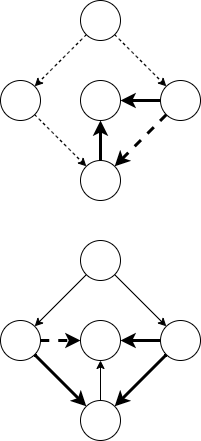}
        \caption{Blue combination\\$D^{E}\cap S^{S}$}
        \label{fig:D+R_1_0_d}
    \end{subfigure}
    \hfill
    \begin{subfigure}[b]{\fpeval{5*\widthBlockmotif} pt}
        \centering
        \includegraphics[width=\textwidth]{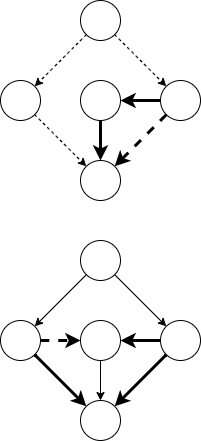}
        \caption{Blue combination\\$D^{E}\cap S^{C}$}
        \label{fig:D+R_1_0_e}
    \end{subfigure}
    \hfill
    \begin{subfigure}[b]{\fpeval{5*\widthBlockmotif} pt}
        \centering
        \includegraphics[width=\textwidth]{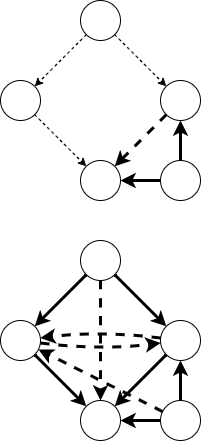}
        \caption{Red combination\\$D^{E}\cap S^{E}$}
        \label{fig:D+R_1_0_f}
    \end{subfigure}
    \hfill
    \captionsetup{justification=centering}
    \caption{Combination of two patterns that share a common arc}
    \label{fig:D+R 1 0}
\end{figure}

\begin{figure}[ht!]
    \centering
    \captionsetup{justification=centering}
    \hfill
    \begin{subfigure}[b]{\fpeval{5*\widthBlockmotif} pt}
        \centering
        \includegraphics[width=\textwidth]{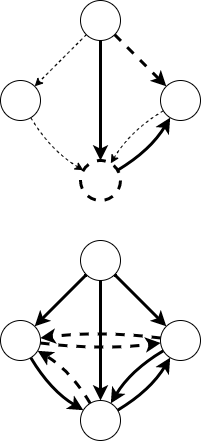}
        \caption{Red combination\\$D^{S}\cap S^{C}$ \& $D^{3} \cap S^{2}$}
        \label{fig:D+R_1_1_a}
    \end{subfigure}
    \hfill
    \begin{subfigure}[b]{\fpeval{5*\widthBlockmotif} pt}
        \centering
        \includegraphics[width=\textwidth]{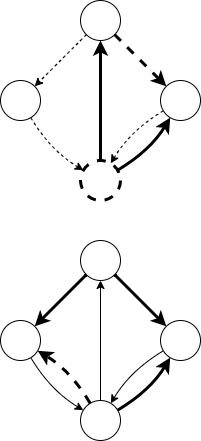}
        \caption{Blue combination\\$D^{S}\cap S^{E}$ \& $D^{3} \cap S^{1}$}
        \label{fig:D+R_1_1_b}
    \end{subfigure}
    \hfill
    \begin{subfigure}[b]{\fpeval{5*\widthBlockmotif} pt}
        \centering
        \includegraphics[width=\textwidth]{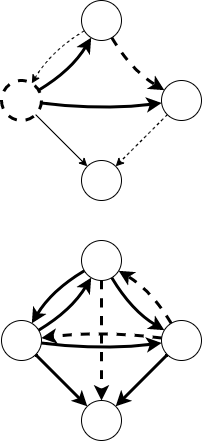}
        \caption{Red combination\\$D^{S}\cap S^{E}$ \& $D^{2\prime} \cap S^{1}$}
        \label{fig:D+R_1_1_c}
    \end{subfigure}
    \hfill
    \begin{subfigure}[b]{\fpeval{5*\widthBlockmotif} pt}
        \centering
        \includegraphics[width=\textwidth]{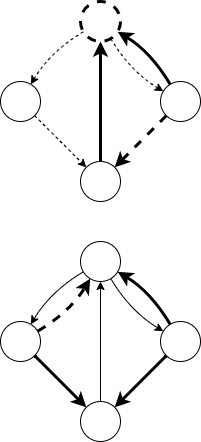}
        \caption{Blue combination\\$D^{E}\cap S^{S}$ \& $D^{1} \cap S^{3}$}
        \label{fig:D+R_1_1_d}
    \end{subfigure}
    \hfill
    \begin{subfigure}[b]{\fpeval{5*\widthBlockmotif} pt}
        \centering
        \includegraphics[width=\textwidth]{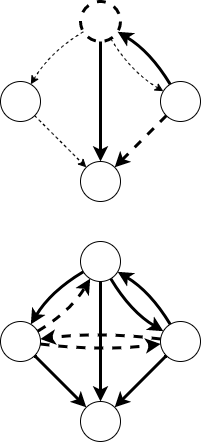}
        \caption{Red combination\\$D^{E}\cap S^{C}$ \& $D^{1} \cap S^{2}$}
        \label{fig:D+R_1_1_e}
    \end{subfigure}
    \hfill
    \begin{subfigure}[b]{\fpeval{5*\widthBlockmotif} pt}
        \centering
        \includegraphics[width=\textwidth]{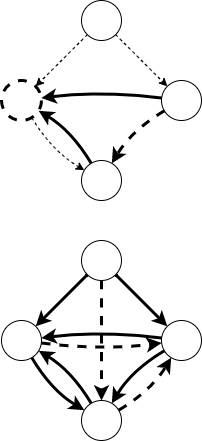}
        \caption{Red combination\\$D^{E}\cap S^{S}$ \& $D^{2\prime} \cap S^{3}$}
        \label{fig:D+R_1_1_f}
    \end{subfigure}
    \hfill
    \captionsetup{justification=centering}
    \caption{Combination of two patterns that share a common arc and a common vertex}
    \label{fig:D+R 1 2}
\end{figure}

\begin{figure}[ht!]
    \centering
    \captionsetup{justification=centering}
    \hfill
    \begin{subfigure}[b]{\fpeval{5*\widthBlockmotif} pt}
        \centering
        \includegraphics[width=\textwidth]{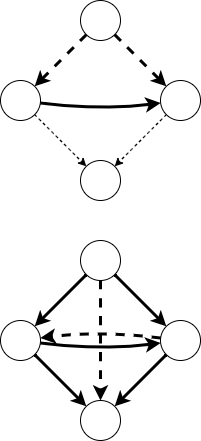}
        \caption{Red combination\\$D^{S}\cap S^{S}$ \& $D^{S\prime} \cap S^{C}$}
        \label{fig:D+R_2_0_a}
    \end{subfigure}
    \hfill
    \begin{subfigure}[b]{\fpeval{5*\widthBlockmotif} pt}
        \centering
        \includegraphics[width=\textwidth]{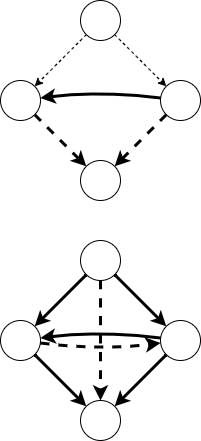}
        \caption{Red combination\\$D^{E}\cap S^{C}$ \& $D^{E\prime} \cap S^{E}$}
        \label{fig:D+R_2_0_b}
    \end{subfigure}
    \hfill
    \begin{subfigure}[b]{\fpeval{5*\widthBlockmotif} pt}
        \centering
        \includegraphics[width=\textwidth]{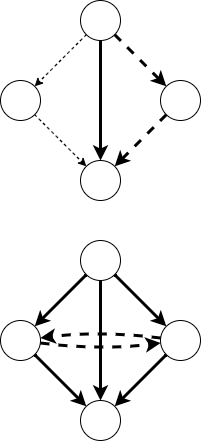}
        \caption{Red combination\\$D^{S}\cap S^{S}$ \& $D^{E} \cap S^{E}$}
        \label{fig:D+R_2_0_c}
    \end{subfigure}
    \hfill
    \captionsetup{justification=centering}
    \caption{Combination of two patterns with two shared arcs}
    \label{fig:D+R 2 0}
\end{figure}


\FloatBarrier
\subsection{Combination of two Eights}

\begin{figure}[ht!]
    \centering
    \captionsetup{justification=centering}
    \hfill
    \begin{subfigure}[b]{\fpeval{5*\widthBlockmotif} pt}
        \centering
        \includegraphics[width=\textwidth]{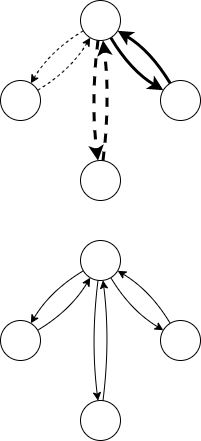}
        \caption{White combination\\$E^{B}\cap E^{B}$ \& $E^{C}\cap E^{C}$}
        \label{fig:H+H_2_0_a}
    \end{subfigure}
    \hfill
    \begin{subfigure}[b]{\fpeval{5*\widthBlockmotif} pt}
        \centering
        \includegraphics[width=\textwidth]{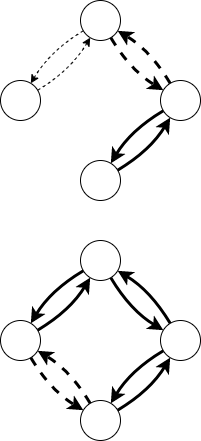}
        \caption{Red combination\\$E^{B}\cap E^{C}$ \& $E^{C}\cap E^{B}$}
        \label{fig:H+H_2_0_b}
    \end{subfigure}
    \hfill
    \captionsetup{justification=centering}
    \caption{Combination of two patterns with two shared arcs}
    \label{fig:H+H 2 0}
\end{figure}

\begin{figure}[ht!]
    \centering
    \captionsetup{justification=centering}
    \hfill
    \begin{subfigure}[b]{\fpeval{5*\widthBlockmotif} pt}
        \centering
        \includegraphics[width=\textwidth]{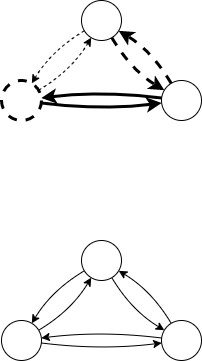}
        \caption{Black combination\\$E^{B}\cap E^{C}$ \& $E^{C}\cap E^{B}$ \& $E^{2\prime}\cap E^{2\prime}$}
        \label{fig:H+H 2 1 a}
    \end{subfigure}
    \hfill
    \captionsetup{justification=centering}
    \caption{Combination of two patterns with two shared arcs and a common vertex}
    \label{fig:H+H 2 1}
\end{figure}


\FloatBarrier
\subsection{Combination of a Shortcut and an Eight}

\begin{figure}[ht!]
    \centering
    \captionsetup{justification=centering}
    \hfill
    \begin{subfigure}[b]{\fpeval{5*\widthBlockmotif} pt}
        \centering
        \includegraphics[width=\textwidth]{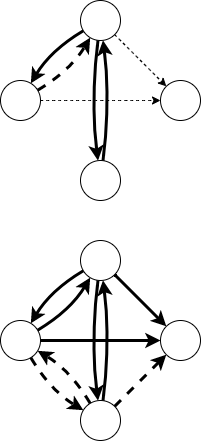}
        \caption{Red combination\\$S^{S}\cap E^{C}$}
        \label{fig:R+H_1_0_a}
    \end{subfigure}
    \hfill
    \begin{subfigure}[b]{\fpeval{5*\widthBlockmotif} pt}
        \centering
        \includegraphics[width=\textwidth]{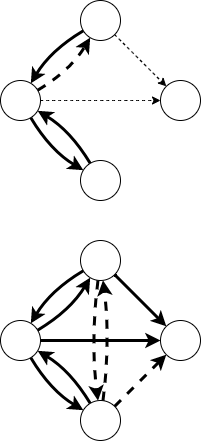}
        \caption{Red combination\\$S^{S}\cap E^{B}$}
        \label{fig:R+H_1_0_b}
    \end{subfigure}
    \hfill
    \begin{subfigure}[b]{\fpeval{5*\widthBlockmotif} pt}
        \centering
        \includegraphics[width=\textwidth]{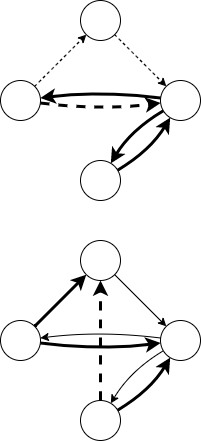}
        \caption{Blue combination\\$S^{C}\cap E^{C}$}
        \label{fig:R+H_1_0_c}
    \end{subfigure}
    \hfill
    \begin{subfigure}[b]{\fpeval{5*\widthBlockmotif} pt}
        \centering
        \includegraphics[width=\textwidth]{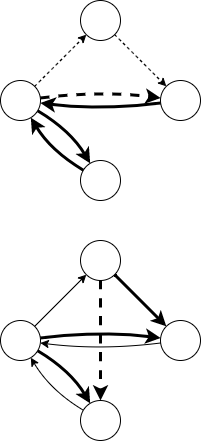}
        \caption{Blue combination\\$S^{C}\cap E^{B}$}
        \label{fig:R+H_1_0_d}
    \end{subfigure}
    \hfill
    \begin{subfigure}[b]{\fpeval{5*\widthBlockmotif} pt}
        \centering
        \includegraphics[width=\textwidth]{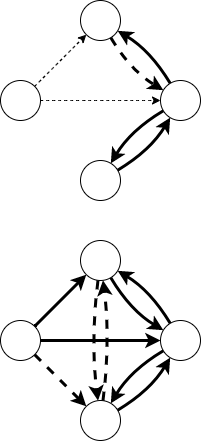}
        \caption{Red combination\\$S^{E}\cap E^{C}$}
        \label{fig:R+H_1_0_e}
    \end{subfigure}
    \hfill
    \begin{subfigure}[b]{\fpeval{5*\widthBlockmotif} pt}
        \centering
        \includegraphics[width=\textwidth]{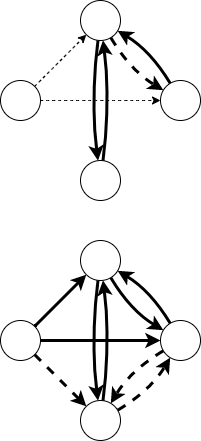}
        \caption{Red combination\\$S^{E}\cap E^{B}$}
        \label{fig:R+H_1_0_f}
    \end{subfigure}
    \hfill
    \captionsetup{justification=centering}
    \caption{Combination of two patterns that share a common arc}
    \label{fig:R+H 1 0}
\end{figure}

\begin{figure}[ht!]
    \centering
    \captionsetup{justification=centering}
    \hfill
    \begin{subfigure}[b]{\fpeval{5*\widthBlockmotif} pt}
        \centering
        \includegraphics[width=\textwidth]{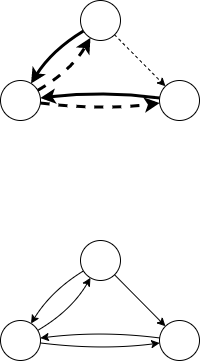}
        \caption{Black combination\\$S^{S}\cap E^{B}$ \& $S^{C} \cap E^{B\prime}$}
        \label{fig:R+H_2_0_a}
    \end{subfigure}
    \hfill
    \begin{subfigure}[b]{\fpeval{5*\widthBlockmotif} pt}
        \centering
        \includegraphics[width=\textwidth]{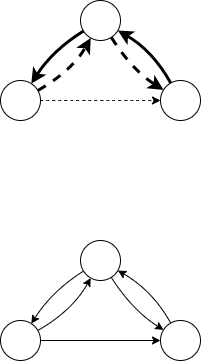}
        \caption{Black combination\\$S^{S}\cap E^{C}$ \& $S^{E} \cap E^{B\prime}$}
        \label{fig:R+H_2_0_b}
    \end{subfigure}
    \hfill
    \begin{subfigure}[b]{\fpeval{5*\widthBlockmotif} pt}
        \centering
        \includegraphics[width=\textwidth]{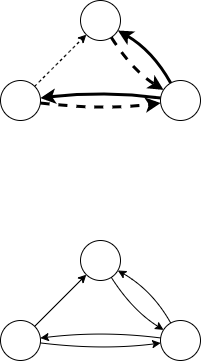}
        \caption{Black combination\\$S^{C}\cap E^{C}$ \& $S^{E} \cap E^{C\prime}$}
        \label{fig:R+H_2_0_c}
    \end{subfigure}
    \hfill
    \captionsetup{justification=centering}
    \caption{Combination of two patterns with two shared arcs}
    \label{fig:R+H 2 0}
\end{figure}


\FloatBarrier
\subsection{Combination of two Shortcuts}

\begin{figure}[ht!]
    \centering
    \captionsetup{justification=centering}
    \hfill
    \begin{subfigure}[b]{\fpeval{5*\widthBlockmotif} pt}
        \centering
        \includegraphics[width=\textwidth]{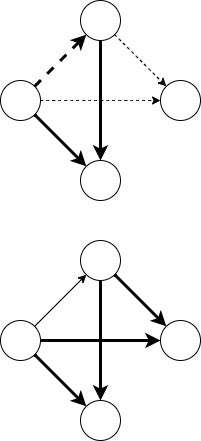}
        \caption{Green combination\\$S^{S}\cap S^{S}$}
        \label{fig:R+R_1_0_a}
    \end{subfigure}
    \hfill
    \begin{subfigure}[b]{\fpeval{5*\widthBlockmotif} pt}
        \centering
        \includegraphics[width=\textwidth]{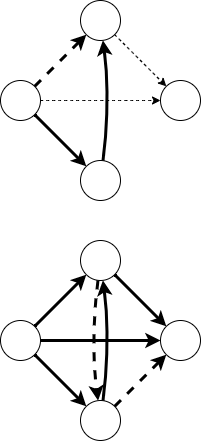}
        \caption{Red combination\\$S^{S}\cap S^{C}$}
        \label{fig:R+R_1_0_b}
    \end{subfigure}
    \hfill
    \begin{subfigure}[b]{\fpeval{5*\widthBlockmotif} pt}
        \centering
        \includegraphics[width=\textwidth]{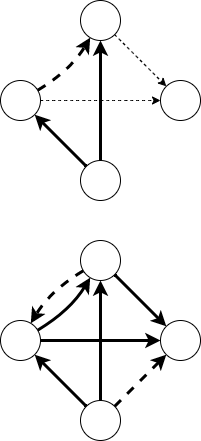}
        \caption{Red combination\\$S^{S}\cap S^{E}$}
        \label{fig:R+R_1_0_c}
    \end{subfigure}
    \hfill
    \begin{subfigure}[b]{\fpeval{5*\widthBlockmotif} pt}
        \centering
        \includegraphics[width=\textwidth]{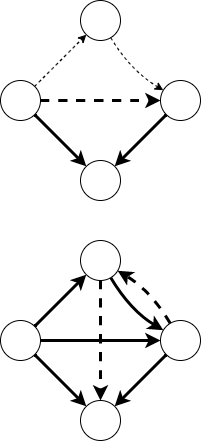}
        \caption{Red combination\\$S^{C}\cap S^{S}$}
        \label{fig:R+R_1_0_d}
    \end{subfigure}
    \hfill
    \begin{subfigure}[b]{\fpeval{5*\widthBlockmotif} pt}
        \centering
        \includegraphics[width=\textwidth]{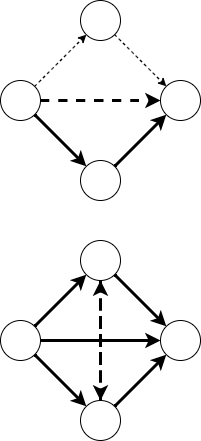}
        \caption{Red combination\\$S^{C}\cap S^{C}$}
        \label{fig:R+R_1_0_e}
    \end{subfigure}
    \hfill
    \\
    \hfill
    \begin{subfigure}[b]{\fpeval{5*\widthBlockmotif} pt}
        \centering
        \includegraphics[width=\textwidth]{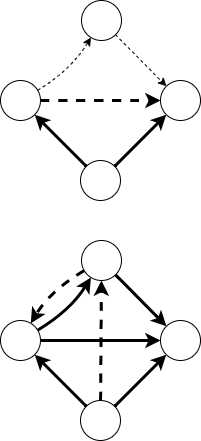}
        \caption{Red combination\\$S^{C}\cap S^{E}$}
        \label{fig:R+R_1_0_f}
    \end{subfigure}
    \hfill
    \begin{subfigure}[b]{\fpeval{5*\widthBlockmotif} pt}
        \centering
        \includegraphics[width=\textwidth]{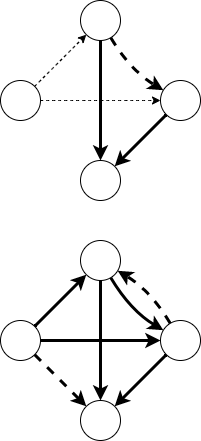}
        \caption{Red combination\\$S^{E}\cap S^{S}$}
        \label{fig:R+R_1_0_g}
    \end{subfigure}
    \hfill
    \begin{subfigure}[b]{\fpeval{5*\widthBlockmotif} pt}
        \centering
        \includegraphics[width=\textwidth]{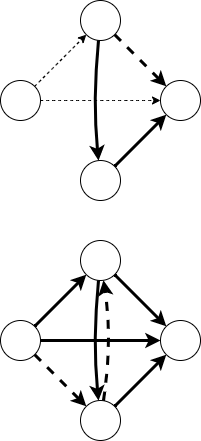}
        \caption{Red combination\\$S^{E}\cap S^{C}$}
        \label{fig:R+R_1_0_h}
    \end{subfigure}
    \hfill
    \begin{subfigure}[b]{\fpeval{5*\widthBlockmotif} pt}
        \centering
        \includegraphics[width=\textwidth]{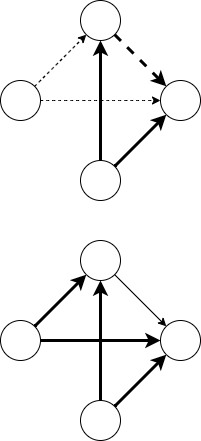}
        \caption{Green combination\\$S^{E}\cap S^{E}$}
        \label{fig:R+R_1_0_i}
    \end{subfigure}
    \hfill
    \captionsetup{justification=centering}
    \caption{Combination of two patterns that share a common arc}
    \label{fig:R+R 1 0}
\end{figure}

\begin{figure}[ht!]
    \centering
    \captionsetup{justification=centering}
    \hfill
    \begin{subfigure}[b]{\fpeval{5*\widthBlockmotif} pt}
        \centering
        \includegraphics[width=\textwidth]{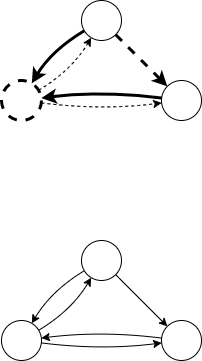}
        \caption{Black combination\\$S^{E}\cap S^{S}$ \& $S^{1} \cap S^{3}$}
        \label{fig:R+R 1 1 a}
    \end{subfigure}
    \hfill
    \captionsetup{justification=centering}
    \caption{Combination of two patterns that share a common arc and a common vertex}
    \label{fig:R+R 1 2}
\end{figure}

\begin{figure}[ht!]
    \centering
    \captionsetup{justification=centering}
    \hfill
    \begin{subfigure}[b]{\fpeval{5*\widthBlockmotif} pt}
        \centering
        \includegraphics[width=\textwidth]{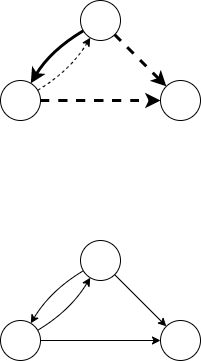}
        \caption{Black combination\\$S^{C}\cap S^{E}$ \& $S^{E} \cap S^{C}$}
        \label{fig:R+R_2_0_a}
    \end{subfigure}
    \hfill
    \begin{subfigure}[b]{\fpeval{5*\widthBlockmotif} pt}
        \centering
        \includegraphics[width=\textwidth]{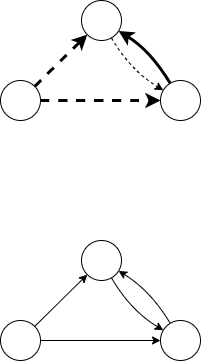}
        \caption{Black combination\\$S^{S}\cap S^{C}$ \& $S^{C} \cap S^{S}$}
        \label{fig:R+R_2_0_b}
    \end{subfigure}
    \hfill
    \captionsetup{justification=centering}
    \caption{Combination of two patterns with two shared arcs}
    \label{fig:R+R 2 0}
\end{figure}

\section{}{}
\label{app:whitecomb}

This appendix is devoted to the proof of the property used in the proof of Lemma~\ref{lem:GM blanc:auxilliaire} in Section~\ref{sec:edition:deletion:fptZ}. The notation will be the same as that used in Section~\ref{sec:edition:deletion:fptZ}. More specifically, $G_M$ is the undirected graph of the patterns of $G$. The graphs in Figure~\ref{fig:white spark resume} are called models with an \emph{upper vertex} $u$, $m$ \emph {central vertices} $c_1, c_2, \dots, c_m$, and $n$ \emph{lower vertices} $l_1, l_2, \dots, l_n$ (the case $n = 0$ corresponds to the model~\ref{fig:white_spark_resume_1}).

In the figures that follow, for each figure, the upper part represents $G_W \cup M$, where $G_W$ is shown as a dotted line and $M$ is shown in bold. The lower part illustrates the blocked arcs in bold, after incorporating the arcs that must exist in $G$ to avoid $Z^f$. These arcs are represented by bold dotted lines.

\section*{Case of model~\ref{fig:white_spark_resume_1}}
\begin{figure}[ht!]
        \centering
        \hfill
        \begin{subfigure}[b]{\fpeval{5*\widthBlockBlanc} pt}
            \centering
            \includegraphics[width=\textwidth]{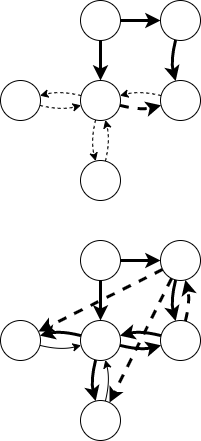}
            \caption{Contains a blocked pattern}
            \label{fig:white spark annexe A 1 a}
        \end{subfigure}
        \hfill
        \begin{subfigure}[b]{\fpeval{5*\widthBlockBlanc} pt}
            \centering
            \includegraphics[width=\textwidth]{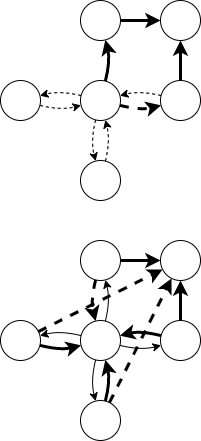}
            \caption{Corresponds to model~\ref{fig:white_spark_resume_2}}
            \label{fig:white spark annexe A 1 b}
        \end{subfigure}
        \hfill
        \begin{subfigure}[b]{\fpeval{5*\widthBlockBlanc} pt}
            \centering
            \includegraphics[width=\textwidth]{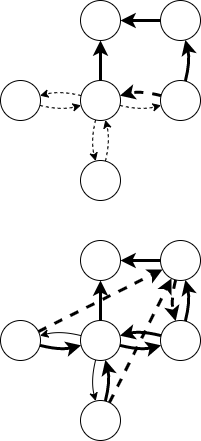}
            \caption{Contains a blocked pattern}
            \label{fig:white spark annexe A 1 c}
        \end{subfigure}
        \hfill
        \begin{subfigure}[b]{\fpeval{5*\widthBlockBlanc} pt}
            \centering
            \includegraphics[width=\textwidth]{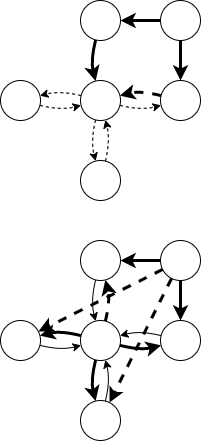}
            \caption{Corresponds to model~\ref{fig:white_spark_resume_3}}
            \label{fig:white spark annexe A 1 d}
        \end{subfigure}
        \hfill
        \captionsetup{justification=centering}
        \caption{Adding a pattern with a common arc}
        \label{fig:white spark A 2}
    \end{figure}

\begin{figure}[ht!]
        \centering
        \captionsetup{justification=centering}
        \hfill
        \begin{subfigure}[b]{\fpeval{5*\widthBlockBlanc} pt}
            \centering
            \includegraphics[width=\textwidth]{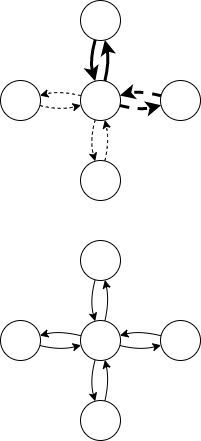}
            \caption{Corresponds to model~\ref{fig:white_spark_resume_1}}
            \label{fig:white spark annexe A 2 a}
        \end{subfigure}
        \hfill
        \begin{subfigure}[b]{\fpeval{5*\widthBlockBlanc} pt}
            \centering
            \includegraphics[width=\textwidth]{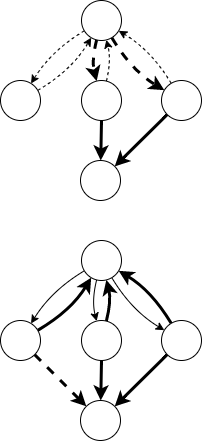}
            \caption{Corresponds to model~\ref{fig:white_spark_resume_2}}
            \label{fig:white spark annexe A 2 b}
        \end{subfigure}
        \hfill
        \begin{subfigure}[b]{\fpeval{5*\widthBlockBlanc} pt}
            \centering
            \includegraphics[width=\textwidth]{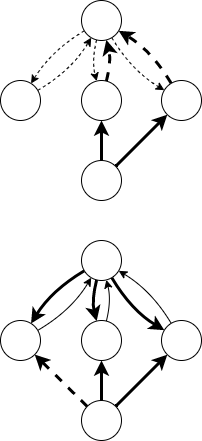}
            \caption{Corresponds to model~\ref{fig:white_spark_resume_3}}
            \label{fig:white spark annexe A 2 c}
        \end{subfigure}
        \hfill
        \begin{subfigure}[b]{\fpeval{5*\widthBlockBlanc} pt}
            \centering
            \includegraphics[width=\textwidth]{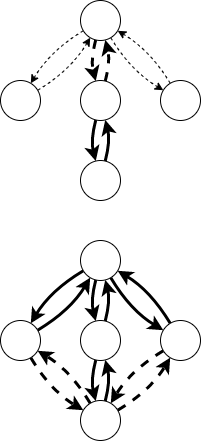}
            \caption{Contains a blocked pattern}
            \label{fig:white spark annexe A 2 d}
        \end{subfigure}
        \hfill
        \captionsetup{justification=centering}
        \caption{Adding a pattern with two common arcs}
        \label{fig:white spark A 3}
    \end{figure}

\FloatBarrier
\section*{Case of model~\ref{fig:white_spark_resume_2}}

This model was shown in the article.

\section*{Case of model~\ref{fig:white_spark_resume_3}}

This model is the transposed version of model~\ref{fig:white_spark_resume_2} and behaves in the same way.

\FloatBarrier
\section*{Case of model~\ref{fig:white_spark_resume_4}}
For this model, cases where $M$ uses an arc $(c_i, u)$ are not shown, since they reduce directly to model~\ref{fig:white_spark_resume_2}, nor are cases where $M$ uses an arc $(l_1, c_i)$, since they reduce directly to model~\ref{fig:white_spark_resume_3}.

\begin{figure}[ht!]
    \centering
    \hfill
    \begin{subfigure}[b]{\fpeval{7*\widthBlockBlanc} pt}
        \centering
        \includegraphics[width=\textwidth]{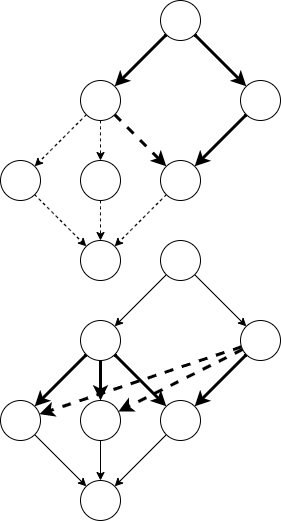}
        \caption{All common arcs are blocked}
        \label{fig:white spark annexe D 1 0 a}
    \end{subfigure}
    \hfill
    \begin{subfigure}[b]{\fpeval{7*\widthBlockBlanc} pt}
        \centering
        \includegraphics[width=\textwidth]{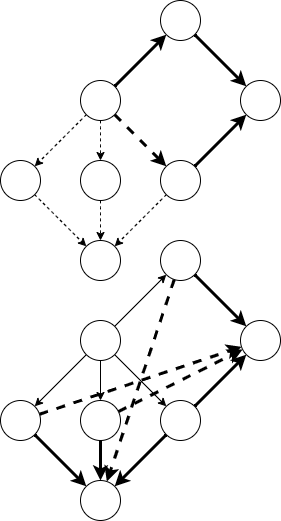}
        \caption{Corresponds to model~\ref{fig:white_spark_resume_5}}
        \label{fig:white spark annexe D 1 0 b}
    \end{subfigure}
    \hfill
    \begin{subfigure}[b]{\fpeval{7*\widthBlockBlanc} pt}
        \centering
        \includegraphics[width=\textwidth]{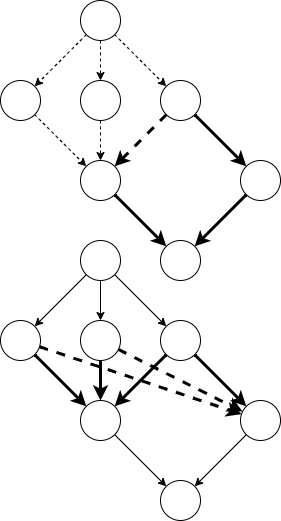}
        \caption{All common arcs are blocked}
        \label{fig:white spark annexe D 1 0 c}
    \end{subfigure}
    \hfill
    \begin{subfigure}[b]{\fpeval{7*\widthBlockBlanc} pt}
        \centering
        \includegraphics[width=\textwidth]{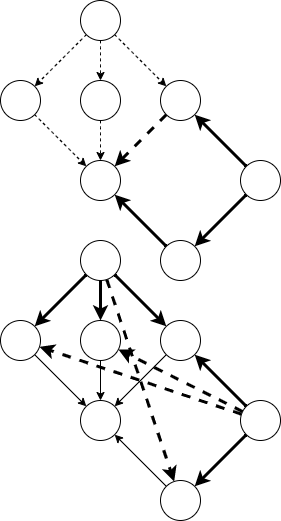}
        \caption{Corresponds to model~\ref{fig:white_spark_resume_6}}
        \label{fig:white spark annexe D 1 0 d}
    \end{subfigure}
    \hfill
    \captionsetup{justification=centering}
    \caption{Adding a pattern with a common arc}
    \label{fig:white spark D 2}
\end{figure}

\begin{figure}[ht!]
    \centering
    \captionsetup{justification=centering}
    \hfill
    \begin{subfigure}[b]{\fpeval{7*\widthBlockBlanc} pt}
        \centering
        \includegraphics[width=\textwidth]{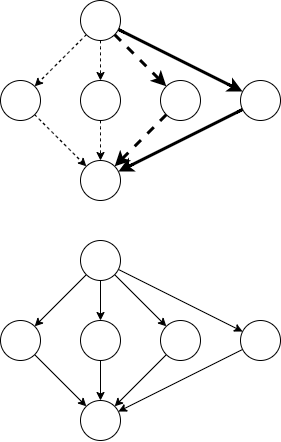}
        \caption{Corresponds to model~\ref{fig:white_spark_resume_4}}
        \label{fig:white spark annexe D 2 0 a}
    \end{subfigure}
    \hfill
    \begin{subfigure}[b]{\fpeval{5*\widthBlockBlanc} pt}
        \centering
        \includegraphics[width=\textwidth]{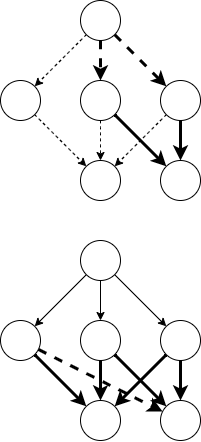}
        \caption{Corresponds to model~\ref{fig:white_spark_resume_5}}
        \label{fig:white spark annexe D 2 0 b}
    \end{subfigure}
    \hfill
    \begin{subfigure}[b]{\fpeval{5*\widthBlockBlanc} pt}
        \centering
        \includegraphics[width=\textwidth]{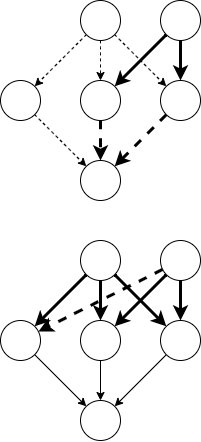}
        \caption{Corresponds to model~\ref{fig:white_spark_resume_6}}
        \label{fig:white spark annexe D 2 0 c}
    \end{subfigure}
    \hfill
    \captionsetup{justification=centering}
    \caption{Adding a pattern with two common arcs}
    \label{fig:white spark D 3}
\end{figure}

\begin{figure}[ht!]
    \centering
    \captionsetup{justification=centering}
    \hfill
    \begin{subfigure}[b]{\fpeval{5.5*\widthBlockBlanc} pt}
        \centering
        \includegraphics[width=\textwidth]{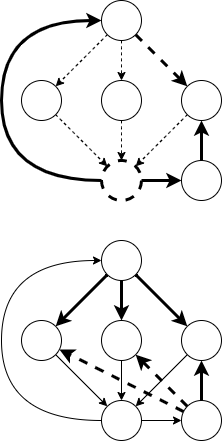}
        \caption{All common arcs are blocked}
        \label{fig:white spark annexe D 1 1 a}
    \end{subfigure}
    \hfill
    \begin{subfigure}[b]{\fpeval{5.5*\widthBlockBlanc} pt}
        \centering
        \includegraphics[width=\textwidth]{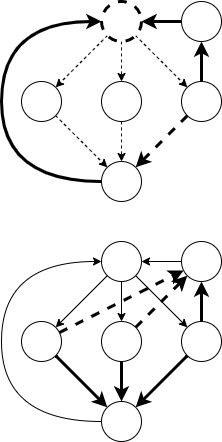}
        \caption{All common arcs are blocked}
        \label{fig:white spark annexe D 1 1 b}
    \end{subfigure}
    \hfill
    \captionsetup{justification=centering}
    \caption{Adding a pattern with a common arc and a common vertex}
    \label{fig:white spark D 4}
\end{figure}

\FloatBarrier
\section*{Case of model~\ref{fig:white_spark_resume_5}}

\begin{figure}[ht!]
    \centering
    \captionsetup{justification=centering}
    \hfill
    \begin{subfigure}[b]{\fpeval{7*\widthBlockBlanc} pt}
        \centering
        \includegraphics[width=\textwidth]{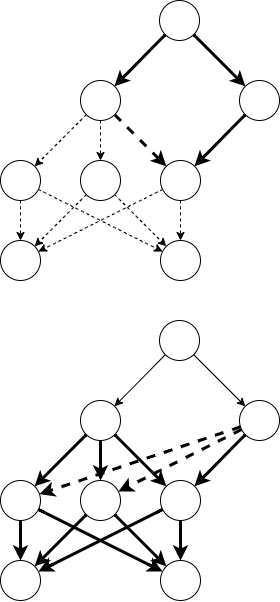}
        \caption{Contains a blocked pattern}
        \label{fig:white spark annexe E 1 0 a}
    \end{subfigure}
    \hfill
    \begin{subfigure}[b]{\fpeval{7*\widthBlockBlanc} pt}
        \centering
        \includegraphics[width=\textwidth]{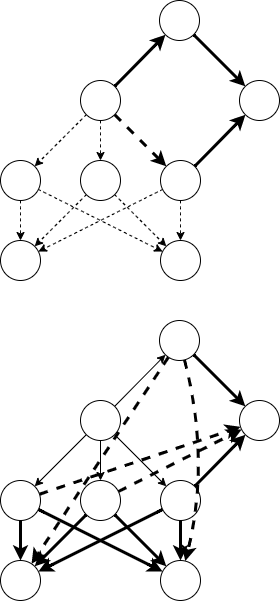}
        \caption{Corresponds to model~\ref{fig:white_spark_resume_5}}
        \label{fig:white spark annexe E 1 0 b}
    \end{subfigure}
    \hfill
    \begin{subfigure}[b]{\fpeval{7*\widthBlockBlanc} pt}
        \centering
        \includegraphics[width=\textwidth]{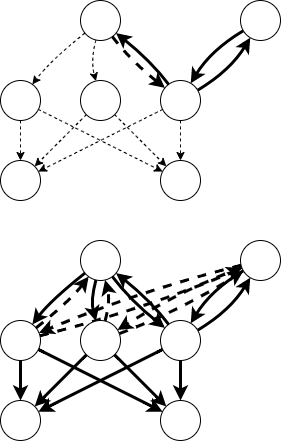}
        \caption{Contains a blocked pattern}
        \label{fig:white spark annexe E 1 0 c}
    \end{subfigure}
    \hfill
    \begin{subfigure}[b]{\fpeval{7*\widthBlockBlanc} pt}
        \centering
        \includegraphics[width=\textwidth]{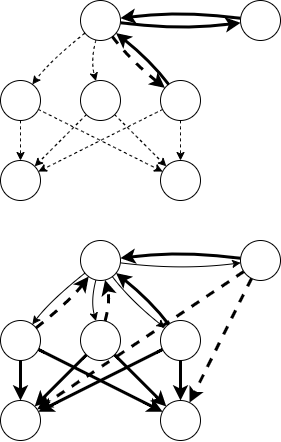}
        \caption{Corresponds to model~\ref{fig:white_spark_resume_2}}
        \label{fig:white spark annexe E 1 0 d}
    \end{subfigure}
    \hfill
    \captionsetup{justification=centering}
    \caption{Adding a pattern with a common arc}
    \label{fig:white spark E 2}
\end{figure}

\begin{figure}[ht!]
    \centering
    \captionsetup{justification=centering}
    \hfill
    \begin{subfigure}[b]{\fpeval{5*\widthBlockBlanc} pt}
        \centering
        \includegraphics[width=\textwidth]{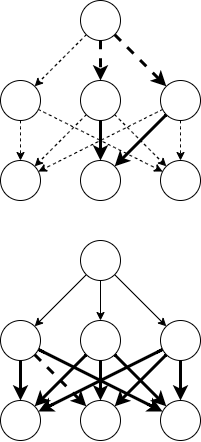}
        \caption{Corresponds to model~\ref{fig:white_spark_resume_5}}
        \label{fig:white spark annexe E 2 0 a}
    \end{subfigure}
    \hfill
    \begin{subfigure}[b]{\fpeval{7*\widthBlockBlanc} pt}
        \centering
        \includegraphics[width=\textwidth]{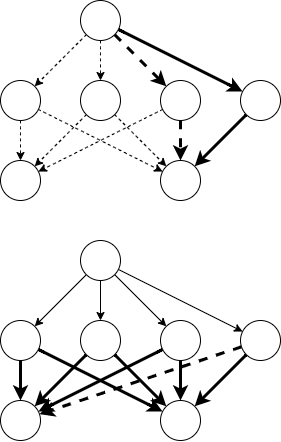}
        \caption{Corresponds to model~\ref{fig:white_spark_resume_5}}
        \label{fig:white spark annexe E 2 0 b}
    \end{subfigure}
    \hfill
    \captionsetup{justification=centering}
    \caption{Adding a pattern with two common arcs}
    \label{fig:white spark E 3}
\end{figure}

\begin{figure}[ht!]
    \centering
    \captionsetup{justification=centering}
    \hfill
    \begin{subfigure}[b]{\fpeval{7*\widthBlockBlanc} pt}
        \centering
        \includegraphics[width=\textwidth]{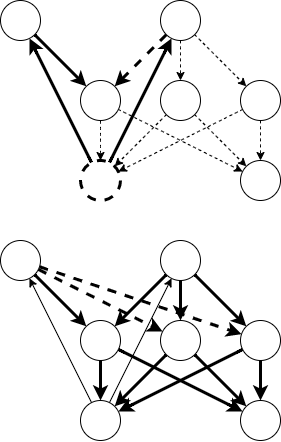}
        \caption{Contains a blocked pattern}
        \label{fig:white spark annexe E 1 1 a}
    \end{subfigure}
    \hfill
    \captionsetup{justification=centering}
    \caption{Adding a pattern with a common arc and a common vertex}
    \label{fig:white spark E 4}
\end{figure}

\FloatBarrier
\section*{Case of model~\ref{fig:white_spark_resume_6}}

This model is the transposed version of model~\ref{fig:white_spark_resume_5} and behaves in the same way.

\end{document}